\documentclass[11pt,a4paper]{article}
\usepackage{jheppub}
\usepackage{mathtools,amssymb,booktabs,microtype}

\title{Moduli-space Laplacians of warped Kaluza--Klein towers}

\author{Ren-Jie Ying}
\affiliation{Peking University, Beijing 100871, China}
\emailAdd{2400018511@stu.pku.edu.cn}

\hypersetup{pdftitle={Moduli-space Laplacians of warped Kaluza--Klein towers}}
\toccontinuoustrue
\abstract{Motivated by the Emergent String Conjecture, we ask whether
	Kaluza--Klein masses are asymptotic eigenfunctions of the moduli-space
	Laplacian in running decompactification limits. In nine-dimensional
	Type~I$'$ supergravity, we evaluate the full moduli-space
	Laplacian and find that the relation fails for both the neutral spin-two
	masses and their asymptotic level spacing $m_{\rm W}$. We find two D8-brane configurations for which the spacing, its exponential
	decay rate and the scalar-charge norm $|\nabla\log m_{\rm W}|$ agree
	along parallel decompactification rays. The normalized Laplacian
	$\Delta_{\mathcal M}m_{\rm W}/m_{\rm W}$ has opposite signs on the two rays.
	At high excitation, the scalar charges approach the Weyl charge,
	while the normalized mass Laplacians retain finite oscillations that
	encode the optical positions of the D8-branes and cancel at leading
	order in smooth spectral counts.
	Even at infinite distance, the scalar response of the tower thus retains
	information about how localized sources warp the emerging dimension.}

\begin{document}
\maketitle
\raggedbottom
\section{Introduction}
\label{sec:intro}

Consider a nine-dimensional observer who measures the masses of
graviton poles on a Type~I$'$ interval. Two $O8^-$ planes bound the
interval, and sixteen D8-branes change the slope of the warp profile
at their respective positions. Weakening the Type~I$'$ coupling at
fixed heterotic circle radius and fixed relative brane positions
makes the interval grow and its Kaluza--Klein (KK) tower become
light. After their overall scales are removed, the warp factor and
ten-dimensional dilaton retain nonconstant profiles on the rescaled
interval. This is a \emph{running decompactification}~\cite{Etheredge}.
Rearranging the branes changes the geometry through which the graviton
propagates. When all physical scalar directions are included, do the
terms sensitive to the source distribution cancel, leaving a universal
asymptotic Laplace eigenvalue equation for the KK masses? If the
dependence survives, which spectral observables retain it?

The Emergent String Conjecture (ESC) classifies infinite-distance
limits as decompactifications or weakly coupled string limits~\cite{ESC}.
Aoufia et al.~\cite{Aoufia} use light towers to probe the asymptotic
geometry of moduli space. For a principal tower of characteristic
mass $m$, they relate $\Delta_{\mathcal M}\log m$ to the rate at which
the volume of the transverse axion fibers contracts. In a decompactification to a
higher-dimensional vacuum, the radion dependence of the axion kinetic
terms quantizes this response and also governs the scaling of the
corresponding instanton actions. Together with a fixed scalar-charge
norm, this yields an asymptotic Laplace eigenfunction equation for $m$.
Their derivation excludes running decompactifications to avoid
\emph{sliding}, the variation of the tower's scalar-charge vector
across the asymptotic region. In section~6 of ref.~\cite{Aoufia}
they ask whether the Type~I$'$ KK mass nevertheless obeys such an
equation on the full scalar manifold.

Etheredge et al.~\cite{Etheredge} found sliding on special Wilson-line
slices of Type~I$'$. The projection of the scalar charge
$-\nabla\log m$ onto the unit tangent to a ray fixes the mass decay
rate, while the transverse component can vary between rays with the
same rate. To see why the eigenfunction question remains open, write
$\Delta_{\mathcal M}=\nabla^i\nabla_i$ in the physical scalar metric
and define
\[
c[m]=\Delta_{\mathcal M}\log m,\qquad
G[m]=\lvert\nabla\log m\rvert^2,\qquad
\mathcal L[m]=\frac{\Delta_{\mathcal M}m}{m}=c[m]+G[m].
\]
The charge norm $\sqrt{G}$ gives the largest local fractional mass change
per unit field distance, and $c$ sums the second derivatives of
$\log m$ along orthonormal geodesic directions. Under the assumptions
of ref.~\cite{Aoufia}, a principal KK tower in a $9\to10$
decompactification has $G=8/7$ and a nonnegative integer $c$.
In a running limit, changes in $G$ could be compensated by changes
in $c$, leaving $\mathcal L$ constant.

We test this possibility for the neutral spin-two tower in
two-derivative supergravity with leading tension and charge sources.
The tensor obeys Neumann conditions at both endpoints, with continuous
profile and flux across each D8-brane (appendix~\ref{app:tt}).
The observer can follow the $n$th positive pole mass $m_n$ in
nine-dimensional Einstein-frame Planck units or infer a scale from
the density of poles. The optical length sets the Weyl spacing
$m_{\rm W}=\lim_{n\to\infty}m_n/n$, whose inverse is the leading
number of poles per unit energy~\cite{Etheredge,planck}.
We denote the corresponding responses by subscripts $n$ and
$\mathrm W$. Derivatives hold the source charges fixed and track
each pole at fixed $n$.

We compute the full eighteen-dimensional Laplacian using the scalar
metric supplied by the heterotic dual. Its coordinates are the
canonically normalized nine-dimensional dilaton $Y$, the circle
radius $r$ in heterotic string units and sixteen Wilson lines $A_i$
specifying the D8 positions~\cite{PW,BGL,CachazoVafa2000}.
As $Y\to+\infty$ at fixed $r$ and $A_i$, all $m_n$ and $m_{\rm W}$
fall as $e^{-5Y/(2\sqrt7)}$. Since the $Y$ direction is a flat
factor of the metric, this exponential contributes to $G$ but
drops out of $c$. The entire logarithmic trace comes from directions
transverse to the ray, including the Wilson-line Hessian and a radial
term from the $r$ dependence of the Wilson-line volume element.

Varying a Wilson line moves a kink in the warp profile and changes
the optical length seen by the graviton. Two derivatives of this
length sample the profile at the moving branes and at both endpoints.
At fixed $Y$ and $r=1.001$,
a continuous rearrangement from evenly spaced branes to a cluster
near one end takes $c_{\rm W}$ from approximately $-7.52$ to $+9.28$
(figure~\ref{fig:weyl-shape}). The normalized mass
Laplacian $\mathcal L_{\rm W}$ also changes sign, ruling out a
common asymptotic eigenvalue. Both quantities are independent of
$Y$. A constant relative shift in $Y$ can thus match the leading
spectral densities along the two rays while preserving the opposite
signs of their responses.

The eigenfunction equation also fails for each individual pole.
For every fixed $n\geq1$, $\mathcal L_n$ varies on every nonempty
open subset of the regular chamber with separated branes.
The squared charge $G_n$ decreases linearly with the weighted fourth
moment of the normalized tensor wavefunction. At finite warping,
both $G_n$ and $G_{\rm W}$ lie strictly below $8/7$.

Both the individual masses and the spacing thus depend on the
interval shape. Can the spacing predict how a highly excited KK
particle responds to a change of vacuum? We differentiate the
relative distortion $D_n=\log[m_n/(n m_{\rm W})]$ at fixed $n$,
then compare levels at the same regular background.
Scattering at the $i$th D8-brane
contributes a term proportional to $n^{-2}\cos(2\pi n\sigma_i)$,
where $\sigma_i$ is the fraction of the optical length from the left
endpoint to the brane. We find $D_n=O(n^{-2})$ and
$\nabla D_n=O(n^{-1})$, so the pole charges approach the Weyl charge.
Two derivatives of the phase supply a factor of $n^2$, leaving
finite oscillations in both $c_n-c_{\rm W}$ and
$\mathcal L_n-\mathcal L_{\rm W}$. Each amplitude depends on the
strength of the jump at the brane and on $|\nabla\sigma_i|^2$,
which measures the sensitivity of its optical position to scalar
displacements.

Averaging $c_n$ over the first $N$ levels gives $c_{\rm W}$ as
$N\to\infty$. At fixed energy the weights themselves vary as poles
move through the observation window. We choose a smooth window $\chi$
containing many levels below the lowest local string threshold and
hold its energy scale $E$ fixed in Einstein-frame units during
differentiation. We find
\[
N_\chi(E)=\sum_{n\geq1}\chi(m_n/E),\qquad
\Delta_{\mathcal M}\log N_\chi(E)
=-c_{\rm W}+O(m_{\rm W}/E).
\]
The oscillations cancel at leading order, and the minus sign reflects
the scaling of the count as $E/m_{\rm W}$. For the two arrangements
above, the leading densities can be matched along the rays, yet
$\Delta_{\mathcal M}\log N_\chi$ has opposite signs.

Two comparisons isolate the effect of mobile sources. The interval
dual to the two-modulus asymmetric orbifold of Type~IIB (AOB) has
only endpoint sources, an $O8^-$ and an $O8^+$. The warp profile
affects the Weyl response, but $c_n$ and $\mathcal L_n$ converge to
their Weyl values at high level. Stacking all sixteen Type~I$'$
D8-branes at one endpoint reproduces the AOB tensor masses and their
derivatives tangent to the two-modulus slice, level by level.
Taking the full trace before stacking leaves a finite shift in the
Weyl response from the Wilson-line Hessian and the radial volume term.
In the universal sector of a Ho\v{r}ava--Witten compactification,
a wrapped M5-brane provides a mobile interior source. At a
reflection-symmetric vacuum, opposite variations of the boundary
volumes displace the brane from the optical midpoint. This gives a
finite even--odd splitting in the logarithmic mass Laplacians of the
four-dimensional spin-two tower at high level.

For decompactification to a vacuum, the ESC argument of
ref.~\cite{Aoufia} relates a quantized logarithmic Laplacian to the
asymptotic geometry of moduli space. In the Type~I$'$ running limit,
the same observable varies continuously with the D8 distribution
at fixed spacetime dimension and mass decay rate. Extending such
geometric constraints to running limits therefore requires accounting
for the higher-dimensional profiles that survive at infinite distance
and for how they vary between neighboring vacua.

How well a single mass scale describes a light tower depends on the
observable. At high excitation, replacing $m_n$ by $n m_{\rm W}$
gives the correct leading behavior of the masses, the scalar charges
and the response of the smooth spectral density. At second order in
scalar variations, resolving individual poles also reveals how
localized sources move in the emerging dimension.

In section~\ref{sec:aob} we derive the AOB spectrum and its response
to changes of the interval shape. In section~\ref{sec:typei} we
compute the Type~I$'$ Laplacians and scalar charges and compare
individual poles with counts at fixed energy.
In section~\ref{sec:discussion} we discuss the implications for
running limits and the regime of validity of the spectral description.
Appendices~\ref{app:aob-spectral} and~\ref{app:typei} give the tensor
reduction, the AOB asymptotics and the Type~I$'$ normalization and
spectral checks. Appendix~\ref{app:hw} treats the Ho\v{r}ava--Witten
tower.

\section{The AOB tensor tower}\label{sec:aob}

\subsection{The warped interval and its spin-two poles}
\label{sec:background}

In the asymmetric orbifold of type IIB on a circle (AOB), a half-period shift is combined with $(-1)^{F_L}$, where $F_L$ is the left-moving spacetime fermion number. Its dual interval has an $O8^-$ plane at one end, an $O8^+$ plane at the other, and no internal D8-branes~\cite{ranktwo,Etheredge}. A nine-dimensional observer can track a pole in the linearized graviton propagator as the two scalar moduli vary, or infer a characteristic mass from the density of highly excited poles. In this theory the two measurements have the same large-level response. We first derive the pole masses, since at finite level their dependence on the interval shape is measurable even in a ratio of masses.

In conformal string-frame coordinates the interval solution is~\cite{walls,Etheredge}
\begin{equation}
 \begin{gathered}
 \mathrm ds_s^2=\Omega^2(u)(\eta_{\mu\nu}\mathrm dX^\mu\mathrm dX^\nu+\mathrm du^2),
 \qquad \Omega=C Z^{-1/6},\qquad e^\Phi=Z^{-5/6},\\
 Z=Z_0C(B+8u),\qquad 0\leq u\leq L=2\pi .
 \end{gathered}
 \label{eq:bg}
\end{equation}
Here $B,C>0$. The source charges fix the slope of the rescaled profile $Z/C$,
with $Z'/C=8Z_0$. The parameter $B$ sets the shape and $C$ the
overall scale. The normalization $Z_0$ is independent of the moduli. The Romans mass $F_0$ is the Ramond--Ramond zero-form field strength
of massive type IIA supergravity. It is constant throughout the
interval in the absence of interior D8-branes~\cite{walls}. In the massive IIA action conventions, the affine profile obeys $Z^{\prime 2}=9F_0^2C^2/4$. The conformal factor $e^{2A}$ in ten-dimensional Einstein frame is obtained from the string-frame metric by multiplication by $e^{-\Phi/2}$. The relative transverse-traceless (TT) perturbation consequently has kinetic weight
\begin{equation}
 A=\log C+\frac1{24}\log Z,\qquad
 \mathcal W=e^{8A}=Z_0^{1/3}C^{25/3}(B+8u)^{1/3}.
 \label{eq:weight}
\end{equation}
Write the external metric as $g_{\mu\nu}=e^{2A}(\eta_{\mu\nu}+h_{\mu\nu})$ with $\partial^\mu h_{\mu\nu}=h^\mu{}_{\mu}=0$. The bulk equation is $\partial_u(\mathcal W\partial_u h_{\mu\nu})+\mathcal W\Box_9 h_{\mu\nu}=0$~\cite{BachasEstes,planck}. At a pure-tension source the part of the linearized junction condition proportional to $h_{\mu\nu}$ cancels against the variation of the induced metric in the source stress tensor. Only the normal derivative remains. Both ends therefore impose $\partial_u h_{\mu\nu}=0$ on the relative tensor. We work with the two-derivative bulk theory and these leading source actions. Appendix~\ref{app:tt} gives the quadratic action and the source variation.

Taking a Laplacian of the pole masses requires the scalar kinetic metric as well as the tensor spectrum. AOB has one scalar in a vector multiplet and one in the gravity multiplet. In nine-dimensional Einstein units with gravitational term $R_9/2$, the local metric on the full continuous scalar manifold is $\mathrm ds_{\mathcal M}^2=\mathrm dx^2+\mathrm dy^2$. The flat coordinates of ref.~\cite[appendix~C.1]{Etheredge} are
\begin{equation}
 \begin{gathered}
 \mathcal D(B)=(B+16\pi)^{4/3}-B^{4/3},\qquad
 x=\frac12\log\frac{(B+16\pi)^{2/3}+B^{2/3}}
                           {(B+16\pi)^{2/3}-B^{2/3}},\\
 y=\frac{10}{3\sqrt7}\log C+\frac5{2\sqrt7}\log\mathcal D(B),
 \qquad x>0,\quad y\in\mathbb R.
 \end{gathered}
 \label{eq:flat}
\end{equation}
Keeping $x$ fixed holds the warp profile fixed up to an overall scale. Varying $x$ at fixed $y$ changes the shape of the warped interval
while adjusting $C$ so that $C\mathcal D(B)^{3/4}$ remains constant.
This correlated variation defines the scalar direction along which
we compute the shape dependence of the KK masses. The endpoint $x=0$ corresponds to $B=0$, where the local coupling diverges. The spectrum is regular on the closed interval for all $x>0$.

For the tensor spectrum set $s=u/L$, $a=B/(16\pi)$, $q=a+s$, and $d(a)=(1+a)^{4/3}-a^{4/3}$. The relation to the scalar coordinate is
\begin{equation}
 \rho\equiv\frac{a}{1+a}=(\tanh x)^{3/2}.
 \label{eq:defs}
\end{equation}
The weight \eqref{eq:weight} and the endpoint conditions give the dimensionless interval problem
\begin{equation}
 -\bigl(q^{1/3}\psi_n'\bigr)'=\lambda_n^2q^{1/3}\psi_n,
 \qquad \psi_n'(0)=\psi_n'(1)=0,
 \label{eq:SL}
\end{equation}
where primes on $\psi_n$ denote $s$ derivatives and $k_n=\lambda_n/L$ is the coordinate mass. For $a>0$, this is a regular Sturm--Liouville problem in the kinetic norm $\int_0^1 q^{1/3}|\psi|^2\mathrm ds$. Its constant zero mode has label $n=0$. The simple positive eigenvalues are ordered by $n=1,2,\ldots$. The two solutions $q^{1/3}J_{1/3}(\lambda q)$ and $q^{1/3}Y_{1/3}(\lambda q)$ give the positive-root equation
\begin{equation}
 \mathfrak F(\lambda,a)=J_{-2/3}(\lambda a)Y_{-2/3}(\lambda(a+1))
  -Y_{-2/3}(\lambda a)J_{-2/3}(\lambda(a+1))=0 .
 \label{eq:characteristic}
\end{equation}
The order $-2/3$ comes from differentiating the two solutions at both ends. A related Bessel problem with a Dirichlet condition at the right endpoint is solved in appendix~C of ref.~\cite{warpland}. Here each root tracks a pole selected by the tensor junction conditions.

The Einstein--Hilbert coefficient before the nine-dimensional Weyl rescaling is proportional to
\begin{equation}
 \mathcal I=\int_0^L\mathcal W(u)\,\mathrm du
     =\frac3{32}Z_0^{1/3}C^{25/3}\mathcal D(B).
 \label{eq:I}
\end{equation}
The nine-dimensional Einstein metric is $\mathcal I^{2/7}\eta_{\mu\nu}$ up to a fixed normalization. A coordinate mass $k_n$ therefore gives a mass proportional to $k_n\mathcal I^{-1/7}$ in Planck units. Eliminating $C$ using \eqref{eq:flat} gives
\begin{equation}
 m_n(x,y)=\mathcal N e^{-5y/(2\sqrt7)}f_n(x),\qquad
 f_n(x)=\lambda_n(x)d(a(x))^{3/4},
 \label{eq:mass}
\end{equation}
where $\mathcal N$ is independent of $x,y,n$. For a short wave with phase $\lambda S(s)$, the leading terms
in~\eqref{eq:SL} give $q^{1/3}(S')^2=q^{1/3}$. The dimensionless
optical length is therefore $\int_0^1 |S'|\,\mathrm ds=1$.
At fixed $x>0$, the $n$th Neumann mode fits $n$ half-wavelengths
across the interval to leading order, so $\lambda_n/n\to\pi$. The Weyl spacing $m_{\rm W}\equiv\lim_{n\to\infty}m_n/n$ is therefore $\mathcal N\pi e^{-5y/(2\sqrt7)}d(a)^{3/4}$, and the distortion relative to this spacing is $D_n\equiv\log[m_n/(n m_{\rm W})]=\log[\lambda_n/(n\pi)]$.


Equation~\eqref{eq:mass} separates the lightening of the KK tower
along a running decompactification ray from its response to changes
in the internal geometry. At fixed $x$, increasing $y$ rescales
every pole mass and the Weyl spacing by the same exponential factor.
The inverse spacing $1/m_{\rm W}$ measures the leading number of
spin-two poles per unit energy in nine-dimensional Planck units,
providing a spectral definition of the characteristic tower mass
used in the ESC analysis~\cite{Etheredge,planck,Aoufia}.
Varying $x$ at fixed $y$ changes both the density of states and
the positions of individual poles relative to this common scale.
Since the $y$ dependence of the logarithmic masses is linear,
their Laplacians probe precisely this transverse shape dependence.
The derivatives of $D_n$ then test how accurately the characteristic
tower mass captures the scalar response of an individual KK particle.

\subsection{Fixed-level and Weyl responses}
\label{sec:finite}

We use $\Delta_{\mathcal M}=\nabla^a\nabla_a$, which here is $\partial_x^2+\partial_y^2$. For a positive mass $m$, define $c[m]=\Delta_{\mathcal M}\log m$, $G[m]=|\nabla\log m|^2$, and $\mathcal L[m]=\Delta_{\mathcal M}m/m=c[m]+G[m]$. All derivatives of $m_n$ hold the pole label $n$ fixed. With $g_n=\partial_x\log f_n$ and $h_n=\partial_xg_n$, the scalar charge in the flat metric is $\zeta^{(n)}\equiv-\nabla\log m_n=(-g_n,5/(2\sqrt7))$. Its squared norm and the two Laplace responses are
\begin{equation}
 c_n=h_n,\qquad G_n=\frac{25}{28}+g_n^2,\qquad
 \mathcal L_n=\frac{25}{28}+h_n+g_n^2 .
 \label{eq:response}
\end{equation}
We use $c_n=c[m_n]$, $G_n=G[m_n]$, and $\mathcal L_n=\mathcal L[m_n]$, with a subscript $\mathrm W$ for the same observables of the spacing. The charge norm $\sqrt{G_n}$ is the largest local absolute logarithmic slope of the mass per unit proper field displacement. The trace $c_n$ sums the covariant second derivatives of its logarithm over unit scalar directions, while $\mathcal L_n$ tests whether the mass itself is a Laplacian eigenfunction~\cite{EtheredgeHeidenreich2023,Aoufia}. A related question for target-space Laplacian eigenvalues, proportional to squared masses, was studied for tori in ref.~\cite{RuehleSung2024}. The logarithmic Hessian $\mathcal H^{(n)}_{ij}=\nabla_i\nabla_j\log m_n$ has only one entry, $\mathcal H^{(n)}_{xx}=h_n$. In particular $c_n-c_{\rm W}=\partial_x^2D_n$. These derivatives describe the variation of the exact TT poles of \eqref{eq:SL} across neighboring two-derivative backgrounds.

For $m_n$ to have a constant Laplace eigenvalue, the shape
dependence of $g_n^2$ and $h_n$ in~\eqref{eq:response} must cancel.
Analyticity makes it sufficient to test this cancellation near
the unwarped limit, where the Neumann frequencies are $n\pi$.
For each fixed $n\geq1$ we find
\begin{equation}
 \mathcal L_n(x)=\frac87+\left(\frac12+\frac{21}{2\pi^2n^2}\right)e^{-4x}
       +O_n(e^{-8x}),\qquad x\to\infty.
 \label{eq:fixedn}
\end{equation}
The term independent of $n$ comes from the common mass scale of the tower. The term proportional to $n^{-2}$ measures the distortion of the individual pole.

To isolate the shift in the interval spectrum, set $\tau=s-1/2$ and $\epsilon=(a+1/2)^{-1}$. After removing an overall constant, the weight is $(1+\epsilon \tau)^{1/3}$. Reflection of $\tau$ exchanges $\epsilon$ and $-\epsilon$ and preserves the Neumann problem, so the ordered simple roots are even analytic functions of $\epsilon$ near zero. For the coefficient at order $\epsilon^2$ write the temporary weight as $(1+\epsilon \tau)^p$ and put $k=n\pi$. Writing $E=\lambda_n^2=k^2+\epsilon^2E_{n,2}+O(\epsilon^4)$, the mode equation reads
\[
 \psi''+\frac{p\epsilon}{1+\epsilon \tau}\psi'+E\psi=0.
\]
Writing $\psi=\phi+\epsilon\chi+O(\epsilon^2)$ with $\phi=\cos(ks)$, the first-order shift of $E$ vanishes by reflection. A first-order solution is
\[
 \chi=-\frac p2 \tau\cos(ks)+\frac p{2k}\sin(ks),\qquad
 \chi'=\frac{pk}{2}\tau\sin(ks),
\]
which obeys both endpoint conditions. Projecting the second-order equation onto $\phi$ gives
\[
 E_{n,2}\int_0^1\phi^2\,\mathrm ds
 =-p\int_0^1\phi\chi'\,\mathrm ds+p\int_0^1\tau\phi\phi'\,\mathrm ds .
\]
The three integrals are $1/2$, $-p/8$, and $1/4$. Thus $E_{n,2}=p(p+2)/4$, and setting $p=1/3$ yields
\begin{equation}
 \lambda_n^2=k^2+\frac7{36}\epsilon^2+O_n(\epsilon^4),\qquad
 \lambda_n=k+\frac7{72k}\epsilon^2+O_n(\epsilon^4).
 \label{eq:midpoint}
\end{equation}

The pole mass also contains the common Einstein-frame factor in \eqref{eq:mass}. With $T=e^{-2x}$, \eqref{eq:defs} gives $\epsilon=2\tanh[\tfrac32\operatorname{arctanh}T]=3T+O(T^3)$ and $\tfrac34\log d=x/2+\mathrm{const}+T^2/24+O(T^4)$. Combining both factors gives
\begin{equation}
 \log f_n=\frac x2+\mathrm{const}_n+
 \left(\frac1{24}+\frac7{8\pi^2n^2}\right)e^{-4x}+O_n(e^{-8x}).
 \label{eq:logfixed}
\end{equation}
 
After subtraction of the linear and constant terms the expansion is analytic in $T^2$, so $\partial_x=-2T\partial_T$ preserves the error order through two derivatives. Equation \eqref{eq:response} now gives \eqref{eq:fixedn} and $c_n=[2/3+14/(\pi^2n^2)]e^{-4x}+O_n(e^{-8x})$. Their nonzero leading corrections exclude a constant response near $x=\infty$. Simplicity of the regular roots makes the two responses analytic on the connected region $x>0$, so a constant response on any open subinterval would be constant throughout that region.

This rules out a constant Laplace eigenvalue even for the lightest
massive spin-two pole. Along parallel running rays at different
fixed values of $x$, the tower becomes light at the same exponential
rate $5/(2\sqrt7)$ as $y\to\infty$. Since $\mathcal L_n$ depends
only on $x$, the transverse scalar response can distinguish the
warp profiles even as the interval grows arbitrarily large.
Thus the number of emerging dimensions and the decay exponent
alone do not determine $\Delta_{\mathcal M}m_n/m_n$.

The fixed-level coefficient separates the common scale from the shape dependence of each pole. For example, at fixed positive $n,m$,
\[
 \log\frac{m_n}{m_m}=\log\frac nm+
 \frac7{8\pi^2}\left(\frac1{n^2}-\frac1{m^2}\right)e^{-4x}
 +O_{n,m}(e^{-8x}) .
\]
To compare the pole response with the Weyl response at a fixed regular background, one needs a high-level expansion whose error can also be differentiated. In \eqref{eq:characteristic} the equal-sign Hankel products cancel exactly. The remaining phases involve the difference $\lambda(a+1)-\lambda a=\lambda$, which is independent of $x$ at fixed $\lambda$. The moduli derivatives therefore act on the dephased amplitudes. For $x$ in a compact $K\Subset(0,\infty)$, derivatives of these amplitudes at $z=\lambda a$ or $\lambda(a+1)$ obey symbol bounds. Each factor of $\lambda$ from the chain rule is compensated by an extra inverse power of $z$ \cite{dlmf}. Up to a nonvanishing factor, the root equation is
\begin{equation}
 \sin\lambda\,[1+O_{C^2(K)}(\lambda^{-2})]
 -\cos\lambda\,[b(x)/\lambda+O_{C^2(K)}(\lambda^{-3})]=0,\qquad
 b(x)=\frac7{72}\left(\frac1a-\frac1{a+1}\right).
 \label{eq:uniformchar}
\end{equation}
At the root near $n\pi$ the $\lambda$ derivative of the normalized determinant is $(-1)^n+O_K(n^{-2})$. Implicit differentiation at this simple root, through second order in $x$, gives
\begin{equation}
 \lambda_n=n\pi+\frac{b(x)}{n\pi}+O_{C^2(K)}(n^{-3}),\qquad
 D_n=\frac{b(x)}{(n\pi)^2}+O_{C^2(K)}(n^{-4}).
 \label{eq:C2}
\end{equation}
The coefficients in the undifferentiated root expansion are those of the classical Bessel cross product \cite[eqs.~10.21.48--51]{dlmfzeros}. The estimate above supplies the two shape derivatives that enter the physical response. Appendix~\ref{app:C2} gives the differentiated root expansion and numerical checks. With $Q=\sqrt{1-e^{-4x}}$, the Weyl mass gives
\begin{align}
 A_{\rm W}&=\partial_x\log m_{\rm W}=\frac{3Q}{2(2+Q)},
 \label{eq:A}\\
 \mathcal L_{\rm W}&=\frac{25}{28}+\frac{9Q^2}{4(2+Q)^2}
                     +\frac{6(1-Q^2)}{Q(2+Q)^2}.
 \label{eq:Linfty}
\end{align}
The first line is the negative of the shape component of the charge in eq.~(C.19) of ref.~\cite{Etheredge}. Differentiating that known component in the flat metric gives the first part of the second line. For regular $x$, $c_{\rm W}=\partial_x A_{\rm W}$ and $G_{\rm W}=25/28+A_{\rm W}^2$. The resulting $\mathcal L_{\rm W}(x)$ lies above its weak-warping limit $8/7$ and depends on the interval shape. Equation \eqref{eq:C2} identifies it as the limit of the response of the actual poles, with the correction
\begin{equation}
 \mathcal L_n-\mathcal L_{\rm W}
  =\frac{b''+2 A_{\rm W}b'}{(n\pi)^2}+O_K(n^{-4}),\qquad
 c_n-c_{\rm W}=\frac{b''}{(n\pi)^2}+O_K(n^{-4}),
 \label{eq:Lcorrection}
\end{equation}
where primes now denote $x$ derivatives. Although the warp factor
and dilaton vary along the AOB interval, there are no mobile
sources in its interior. At fixed trial frequency $\lambda$, varying
$x$ shifts the two rapid endpoint phases equally. Only their
difference enters the quantization condition, so $c_n$ and
$\mathcal L_n$ approach their Weyl values with $O(n^{-2})$ errors.

Equation~\eqref{eq:C2} also gives
$\zeta^{(n)}=-\nabla\log m_{\rm W}+O_K(n^{-2})$.
Combining~\eqref{eq:Linfty} and~\eqref{eq:Lcorrection}, we find
\[
\boxed{\displaystyle
	\lim_{n\to\infty}\frac{\Delta_{\mathcal M}m_n}{m_n}
	=\mathcal L_{\rm W}(x)>\frac87}
\qquad (0<x<\infty).
\]
Thus $n m_{\rm W}$ reproduces the scalar charge and both Laplace
responses of a highly excited pole to leading order. The
level-dependent corrections vanish, while the limiting coefficient
$\mathcal L_{\rm W}(x)$ retains its dependence on the warp profile.
A common description of the tower therefore coexists with a
shape-dependent asymptotic mass equation.

To probe this convergence within supergravity, take $y\to\infty$
at fixed regular $x$. Then $C\to\infty$ and the local string
coupling decreases throughout the interval. Let $m_{s,\min}$ be
the minimum redshifted local string scale on the interval in
nine-dimensional Einstein units. By~\eqref{eq:hierarchy},
$m_n/m_{s,\min}\asymp n C^{-5/6}$, so increasingly many levels
lie in the window $1\ll n\ll C^{5/6}$. We differentiate at fixed
$n$ before comparing higher levels in this window.

At fixed $n$, the infinite-distance limit is nonuniform in the
direction of the ray. Consider $x=x_0+vt$, $y=y_0+t$ with $x_0>0$
and $0\leq v<\sqrt7/3$, so that the pole lies below the local
string scale at large $t$ (appendix~\ref{app:endpoint}).
Any such $v>0$ eventually leads to weak warping, whereas $v=0$
preserves the initial profile. Hence
\[
\lim_{v\to0^+}\lim_{t\to\infty}\mathcal L_n(x_0+vt)=\frac87,
\qquad
\lim_{t\to\infty}\lim_{v\to0^+}\mathcal L_n(x_0+vt)
=\mathcal L_n(x_0).
\]
These limits differ for generic $x_0$. For $\mathcal L_{\rm W}$
they differ at every finite $x_0>0$ by~\eqref{eq:Linfty}.

As $x\downarrow0$, the first Bessel argument $\lambda_n a$ can remain
small as $n$ grows. Appendix~\ref{app:endpoint} derives the
endpoint spectrum and its crossover to the regular regime, and
compares the first two even frequencies with
ref.~\cite[table~1]{AndriotTsimpis2019}.

In section~\ref{sec:typei} we recover the AOB tensor spectrum
by placing all sixteen Type~I$'$ D8-branes at one endpoint.
Moving the branes into the interior introduces additional phases
that depend on their optical positions. As we show in
section~\ref{hr:largen}, two moduli derivatives of these phases
can offset the $n^{-2}$ suppression of the relative mass correction,
leaving finite oscillations in $c_n$ and $\mathcal L_n$ at high levels.
\section{Mobile D8-branes in Type I\texorpdfstring{$'$}{'}}
\label{sec:typei}\label{hr:section}

Consider Type I$'$ on an interval bounded by two $O8^-$ planes
and containing sixteen D8-branes. The neutral spin-two spectrum
of the AOB theory is recovered on a two-dimensional slice of
the eighteen-dimensional Type I$'$ moduli space. In the AOB
theory, the two scalar fields parametrizing this family exhaust
the continuous moduli space. In Type I$'$, the positions of the
D8-branes supply sixteen additional scalar fields. Agreement of
the spectra along the slice fixes all tangential derivatives of
the masses. How do the additional scalar directions affect the
asymptotic geometry probed by the KK tower?

To isolate the effect of the source distribution, we compare
vacua that differ only in the arrangement of the D8-branes,
keeping the dual heterotic radius and the nine-dimensional
dilaton fixed. Each arrangement defines a running
decompactification limit in which the tower becomes light at
the same exponential rate. Can a nine-dimensional observer
still distinguish these source distributions arbitrarily far
along the corresponding infinite-distance trajectories?
We address this question through the scalar response of both
the individual KK masses and the characteristic spacing
inferred from the spectral density. This requires the tensor
spectrum in each vacuum and the physical metric on the full
space of scalar deformations.

\subsection{The scalar metric and the tensor spectrum}
\label{hr:dictionary}

The dual $\mathrm{Spin}(32)/\mathbb Z_2$ heterotic string on a circle supplies coordinates with a known kinetic term. They are the radius $r=R_{\rm h}/\sqrt{\alpha'_{\rm h}}$, the nine-dimensional dilaton $Y=2\Phi_9/\sqrt7$, and the sixteen Cartan Wilson lines $A_i$, in a lattice convention in which a gauge root has squared length two~\cite{Narain,NarainSarmadiWitten,PW,BGL}. Put $x=\log r$. We work in the ordered chamber $0<A_1<\cdots<A_{16}<1/2$ with $r>1$. The ordering separates the D8-branes, while $r>1$ excludes a massless winding root, whose charge would have to satisfy $|w|r\leq1$ for a nonzero integer winding $w$. The endpoint charges and the number of branes are fixed throughout.

We specialize the scalar kinetic terms of the toroidally reduced
heterotic action~\cite[eq.~(3.34)]{HohmSenZwiebach2015} to a circle
with Cartan Wilson lines. In nine-dimensional Einstein frame,
with kinetic terms $R_9/2-G_{ab}\partial\phi^a\partial\phi^b/2$,
the scalar metric and its Laplacian are
\begin{align}
 ds_{\mathcal M}^2&=dY^2+dx^2+\frac{1}{2r^2}\sum_{i=1}^{16}dA_i^2 ,
 \label{hr:metric}\\
 \Delta_{\mathcal M}&=\partial_Y^2+\partial_x^2-16\partial_x
                         +2r^2\sum_{i=1}^{16}\partial_{A_i}^2 .
 \label{hr:lap}
\end{align}
The factor of two can be read off by representing the radius and Wilson lines by the unit timelike vector $(-r^2-A^2/2,\,1,\,-A)/(\sqrt{2}r)$, with lattice norm $2Nw+P^2$ for a vector of momentum number $N$, winding number $w$ and gauge charge $P$. The induced line element is $dx^2+dA^2/(2r^2)$. The volume element is proportional to $r^{-16}$, which gives the radial drift in~\eqref{hr:lap}. Thus even a mass depending on $x$ alone has a contribution to its Laplacian from the way the Wilson-line directions shrink with $r$. The string duality fixes this scalar geometry independently of the neutral tensor spectrum.

Let $s$ run from zero to one in the conformal interval coordinate used in section~\ref{sec:aob}, and let $s_i$ denote the D8 locations. In units of a single D8 charge the positive warp function $H$ and the two integrals used in matching the dual descriptions are
\begin{equation}
 H'(s)=8-\sum_{i=1}^{16}\Theta(s-s_i),\qquad
 I_\pm=\int_0^1H(s)^{\pm1/3}\,\mathrm ds .
 \label{hr:H}
\end{equation}
The left $O8^-$ fixes the initial slope to $+8$. Each D8-brane
lowers it by one, giving $-8$ at the right endpoint~\cite{walls,PW,CachazoVafa2000}.
Applying the bulk TT reduction of section~\ref{sec:aob} to this
profile gives the weight $H^{1/3}$~\cite{BachasEstes,planck}.
As shown in appendix~\ref{app:tt}, continuity of the induced metric
and the linearized pure-tension junction conditions imply that
$\psi$ and $H^{1/3}\partial_s\psi$ are continuous across each
D8-brane and that $\partial_s\psi=0$ at both endpoints. These conditions describe a tensor propagating on a specified vacuum. A change of the vacuum subsequently moves the matching surfaces.

To measure a D8 displacement with the metric~\eqref{hr:metric},
we need the relation between the conformal position $s_i$ and the
Wilson line $A_i$. BPS strings joining brane $i$ to brane $j$
or to its image probe $|A_i-A_j|$ and $|A_i+A_j|$, respectively.
Their energy per unit $s$ is proportional to $H^{-1/3}$.
Matching these masses to the heterotic spectrum and comparing
the gravitational and gauge kinetic terms on the two sides
of the duality~\cite{PW,CachazoVafa2000} gives
\begin{equation}
 t(s)=\frac{1}{I_-}\int_0^s H(s')^{-1/3}\,\mathrm ds',\qquad
 t_i\equiv t(s_i)=2A_i,\qquad
 r^2=\frac{3}{8}\frac{I_+}{I_-^2}.
 \label{hr:PW}
\end{equation}
Thus $t$ is the normalized integral of the string energy density.
The factor of two in $t_i$ comes from the round trip across the
interval made by the string dual to one unit of heterotic momentum
(appendix~\ref{app:typei-dictionary}).

Set $\eta=(4r^2)^{-1}$. Since $\partial_{A_i}=2\partial_{t_i}$,
the inverse metric in each position direction is $8r^2=2/\eta$.
The same parameter controls the slopes of the tensor weight
$W=(I_-/I_+)H^{2/3}$. Equation~\eqref{hr:PW} gives
\[
\frac{dt}{ds}=\frac{H^{-1/3}}{I_-},\qquad
\frac{dW}{dt}=\eta H'(s),\qquad
\int_0^1 W(t)\,\mathrm dt=1 .
\]
The unit mean fixes the integration constant, giving  
\begin{align}
 W(t)&=1+\eta F(t),\qquad J=\int_0^1\sqrt{W(t)}\,\mathrm dt,\nonumber\\
 F(t)&=8(t-\tfrac12)-\sum_{i=1}^{16}
 \left[(t-t_i)_+-\frac{(1-t_i)^2}{2}\right],\qquad (u)_+=\max(u,0).
 \label{hr:profile}
\end{align}
At fixed $r,Y$ and fixed $t_j$ for $j\ne i$, varying $t_i$ moves
one jump in $W'$ and shifts the constant term to preserve
$\int_0^1 F\,\mathrm dt=0$. In the Laplacian, the factor $2/\eta$
can thus turn an $O(\eta)$ dependence on the brane positions into
an $O(1)$ response. The slope jumps give
$W''=-\eta\sum_i\delta(t-t_i)$. The bound $|F|\leq4$ follows by integrating $|F(t)-F(u)|\leq8|t-u|$ over $u$. Hence $W\geq1-r^{-2}>0$ on the closed interval. Upon changing from $s$ to $t$, the flux $H^{1/3}\partial_s\psi$ becomes a constant multiple of $\partial_t\psi$. Choosing real eigenfunctions fixes the problem we will differentiate,
\begin{align}
 -\psi_n''&=\nu_n^2 W\psi_n,\qquad
 \psi_n'(0)=\psi_n'(1)=0,\nonumber\\
 [\psi_n]_i&=[\psi_n']_i=0,\qquad
 \int_0^1 W\psi_n^2\,\mathrm dt=1 .
 \label{hr:spectral}
\end{align}
Here primes denote $t$ derivatives and brackets denote the right limit minus the left limit. The zero mode is constant. The positive eigenvalues are simple, so a fixed integer $n\geq1$ identifies the same pole under a small change of vacuum. Since $J=(I_-I_+)^{-1/2}$, the inverse map satisfies
$ds/dt=\sqrt W/J$. Varying one Wilson line can thus shift the
conformal positions $s_j=s(t_j)$ of branes whose $t_j$ stay fixed.

The tensor equation fixes the frequency $J\nu_n$ on the unit
conformal interval. The corresponding mass in nine-dimensional
Planck units is proportional to $J\nu_n\mathcal I^{-1/7}$, where
$\mathcal I$ is the Einstein--Hilbert integral before the Weyl
rescaling. For the piecewise affine profile, $Z\propto C H(s)$
in the conventions of section~\ref{sec:aob}, so
$\Omega\propto C^{5/6}H^{-1/6}$ and $\mathcal I\propto C^{25/3}I_+$.

Matching the BPS winding state to its heterotic momentum dual
fixes the mass conversion~\cite{PW,Etheredge},
\[
C^{5/3}I_-\mathcal I^{-1/7}\propto \frac{e^{Y/\sqrt7}}{r}.
\]
At fixed $r,Y$, the ten-dimensional scale $C$ varies in proportion
to $J$ as the branes move (appendix~\ref{app:typei-dictionary}).
Eliminating $C$ using~\eqref{hr:PW} gives the neutral tensor masses
\begin{equation}
 m_n=\mathcal N_{\rm h}\,e^{-5Y/(2\sqrt7)}r^{1/2}\nu_n .
 \label{hr:mass}
\end{equation}
The constant $\mathcal N_{\rm h}$ fixes a single mass unit for all positions, radii and levels. The phase of a short-wavelength wave across the interval is $\nu J$. Counting its nodes gives $\nu_n/n\to\pi/J$ at fixed vacuum. The Weyl spacing and the logarithmic distortion are therefore
\begin{equation}
 m_{\rm W}=\mathcal N_{\rm h}\,e^{-5Y/(2\sqrt7)}r^{1/2}\frac{\pi}{J},
 \qquad D_n=\log\frac{J\nu_n}{n\pi}.
 \label{hr:Weyl}
\end{equation}
The Weyl spacing $m_{\rm W}\propto\mathcal I^{-1/7}$ reproduces
the moduli dependence of the highly excited KK modes in
ref.~\cite[eq.~(B.42)]{Etheredge}.

To determine whether a finite-level pole lies above or below
$n m_{\rm W}$, we return to the conformal coordinate $s$. There
we can compare $J\nu_n$ directly with the free Dirichlet frequency
$n\pi$ by factoring the tensor operator. With $p=1/3$, set
$v=H^{p/2}\psi$ and write $T=\partial_s-pH'/(2H)$. The Neumann condition becomes $Tv=0$ at the ends. Acting with $T$ on any positive eigenmode of $T^\dagger T$ gives a Dirichlet eigenmode of $TT^\dagger$ at the same frequency. The inverse on this eigenspace is $T^\dagger/(J\nu_n)^2$. Its potential is
\begin{equation}
 V_{\rm D}=\frac{p(p+2)}4\left(\frac{H'}{H}\right)^2-\frac p2\frac{H''}{H}.
 \label{hr:partner}
\end{equation}
Both the bulk potential and the D8 point interactions are nonnegative. The bulk term is positive on an open segment of every nonflat profile. Turning on $V_{\rm D}$ therefore increases each simple Dirichlet eigenvalue strictly above $(n\pi)^2$, since its eigenfunction cannot vanish throughout that segment. In mass units this gives $m_n>n\,m_{\rm W}$ for every positive pole at finite regular warping. 

At fixed regular shape $(r,t_i)$, the positive pole masses and
the Weyl spacing all scale as $e^{-5Y/(2\sqrt7)}$. The absolute
difference $m_n-nm_{\rm W}$ therefore vanishes along the running
ray, while the fractional shift at each fixed level is independent
of $Y$. In the two-derivative spectrum,
\[
\lim_{Y\to+\infty}\frac{m_n}{n m_{\rm W}}=e^{D_n}>1
\quad (n\ \text{fixed}),\qquad
\lim_{n\to\infty}\frac{m_n}{n m_{\rm W}}=1
\quad (Y\ \text{fixed}).
\]
In particular, the spin-two mass gap $m_1$ exceeds the spacing
inferred from the high-energy density of states by the same
factor $e^{D_1}$ all along the ray.

One configuration calibrates the result at every positive level. Bring all sixteen D8-branes to $s=1$ at fixed $r>1$. The net charge at that end is the charge of the $O8^+$ in section~\ref{sec:aob}, and $H=8(a+s)$ is the AOB profile of ref.~\cite[sec.~4]{Etheredge}. The two backgrounds now impose the same Neumann problem on the neutral tensor. In terms of its AOB eigenfrequency $\lambda_n$ and $d(a)=(1+a)^{4/3}-a^{4/3}$ one finds
\begin{align}
 r^2&=\frac{(a+1)^{2/3}+a^{2/3}}{(a+1)^{2/3}-a^{2/3}}=e^{2x_{\rm AOB}},
 &\lambda_n&=J\nu_n,\nonumber\\
 Jd(a)^{3/4}&=\frac{2\sqrt2}{3}\,r^{1/2},
 &Y&=y+\mathrm{const}.
 \label{hr:frozen}
\end{align}
The common Neumann problem fixes $\lambda_n=J\nu_n$, while
integration of the affine profile gives the relations for $r$
and $J$. Since $I_+\propto d(a)$, comparison of~\eqref{app:typei-Y}
with~\eqref{eq:flat} shows that $Y-y$ is constant. It follows
from~\eqref{hr:mass} that
\[
m_n^{\rm stack}\propto e^{-5y/(2\sqrt7)}
\frac{r^{1/2}}{J}\lambda_n
\propto e^{-5y/(2\sqrt7)}d(a)^{3/4}\lambda_n .
\]
With a single choice of mass normalization, this agrees
with~\eqref{eq:mass} at every positive level throughout the
$SO(32)$ slice. All tangential derivatives therefore agree as well.

The full Laplacian~\eqref{hr:lap} also includes the Wilson-line
second derivatives and the radial drift. For the Weyl mass,
taking this trace with the branes separated and then sending all
$t_i\to1$ leaves a finite shift relative to the induced
two-dimensional trace, as shown in~\eqref{app:frozen-full-trace}.

\subsection{Finite-warping responses of the Weyl mass and the poles}
\label{hr:fixed}

Aoufia et al.~\cite[sec.~6]{Aoufia} ask whether the Type I$'$
KK mass is an eigenfunction of the full moduli-space Laplacian
in a running limit outside their Assumption~1. We first test
this for the Weyl spacing. Is the squared charge $G_{\rm W}$
constant once all sixteen Wilson-line components are included?
If it varies, can the logarithmic Laplacian $c_{\rm W}$ offset
this variation so that $\mathcal L_{\rm W}=c_{\rm W}+G_{\rm W}$
remains constant?

From~\eqref{hr:Weyl}, $c_{\rm W}=-8-\Delta_{\mathcal M}\log J$,
where $-8$ comes from the radial drift $-16\partial_x$ acting
on $x/2$. We therefore need the gradient and Laplacian of $J$.

Let \(t_0=0\), \(t_{17}=1\), \(W_\alpha=W(t_\alpha)\), and set
\begin{equation}
 L_-=\int_0^1 W^{-1/2}\,\mathrm dt,
 \qquad
 \mathcal S=\sum_{\alpha=0}^{17}W_\alpha^{-1/2}.
 \label{hr:weyl-aux}
\end{equation}
At fixed $t$, moving a brane gives
$B_i(t)=\partial_{t_i}F=\Theta(t-t_i)-(1-t_i)$.
The constant term preserves the mean of $W$. A second position
derivative turns the moving step into a delta function at the
brane. The two identities needed for the trace are
\begin{equation}
 \partial_{t_i}^2F=1-\delta(t-t_i),
 \qquad
 \sum_i B_i^2=2F-(2t-1)F',
 \label{hr:shape-identities}
\end{equation}
where a prime refers to the interval coordinate \(t\). The second
identity follows by squaring \(B_i=t_i\) on the right of the \(i\)th
wall and \(B_i=-(1-t_i)\) on its left. In the scalar Laplacian, the
Wilson-line term is \((2/\eta)\sum_i\partial_{t_i}^2\). Together with
\(\partial_x W=-2(W-1)\), the identities give
\begin{align}
 \Delta_{\mathcal M} W
 &=36W-4-2\sum_i\delta(t-t_i),
 \nonumber\\
 |\nabla W|^2
 &=4W(W-1)-2(2t-1)W'.
 \label{hr:weight-response}
\end{align}
Applying the chain rule to \(\sqrt W\) gives
\[
 \Delta_{\mathcal M}\sqrt W
 =17\sqrt W-W^{-1/2}-\sum_i W_i^{-1/2}\delta(t-t_i)
   -(2t-1)(W^{-1/2})'.
\]
Integrating the last term by parts contributes
\(2L_--W_0^{-1/2}-W_{17}^{-1/2}\). Thus
\(\Delta_{\mathcal M}J=17J+L_--\mathcal S\). The endpoint terms and the
sixteen moving-wall terms enter the same sum. Positivity and
continuity of \(W\) make each wall contribution well defined.

The gradient term from taking the logarithm can also be reduced to
profile integrals. Introduce
\(P_{\rm W}(t)=tL_--\int_0^t W^{-1/2}\,\mathrm du\), with \(W\) in the
integrand evaluated at \(u\). Then \(\partial_x J=L_--J\) and
\(\partial_{A_i}J=\eta P_{\rm W}(t_i)\). Since \(P_{\rm W}\) vanishes
at both endpoints and \(W''=-\eta\sum_i\delta(t-t_i)\), the
Wilson-line contribution is
\begin{align}
 \frac{\eta}{2}\sum_i P_{\rm W}(t_i)^2
 &=\int_0^1 W'P_{\rm W}P_{\rm W}'\,\mathrm dt
 =\int_0^1 (L_-W-2\sqrt W)'P_{\rm W}\,\mathrm dt
 \nonumber\\
 &=-L_-^2+3L_-J-2.
 \label{hr:weyl-gradient-trace}
\end{align}
Adding \((\partial_xJ)^2\) gives \(|\nabla J|^2=J^2+L_-J-2\).
In particular $c_{\rm W}=-8-(\Delta_{\mathcal M}J)/J+|\nabla J|^2/J^2$ and $G_{\rm W}=8/7-(\partial_xJ)/J+|\nabla J|^2/J^2$. The integral $L_-$ cancels between these terms, leaving
\begin{equation}
 \boxed{\begin{aligned}
 c_{\rm W}
 &= -24+\frac{\mathcal S}{J}-\frac{2}{J^2},
 &G_{\rm W}
 &=\frac{22}{7}-\frac{2}{J^2},\\
 \mathcal L_{\rm W}
 &=-\frac{146}{7}+\frac{\mathcal S}{J}-\frac{4}{J^2}.
 \end{aligned}}
 \label{hr:weyl-exact}
\end{equation}
In the regular separated chamber, a nine-dimensional observer
can infer the optical length $J$ from $G_{\rm W}$ and then
extract the sum $\mathcal S$ of local brane and endpoint weights
from $c_{\rm W}$. This sum enters both Laplacians with a positive
sign. In particular, $c_{\rm W}>0$ when $\mathcal S/J>24+2/J^2$.

For a nonflat profile, strict concavity of the square root and
$\int_0^1W\,\mathrm dt=1$ imply $J<1$. Hence $G_{\rm W}$ lies
strictly below $8/7$, the squared KK charge for an unwarped
decompactification from nine to ten dimensions~\cite{Sharpening2022}.

At weak warping, $\int_0^1F\,\mathrm dt=0$ removes the linear
term in $J=1-\tfrac{\eta^2}{8}\int_0^1 F^2\,\mathrm dt+O(\eta^3)$.
Expanding $\mathcal S$ using $F(0)+F(1)=-\sum_i t_i(1-t_i)$ gives
\begin{align}
 c_{\rm W}
 &=-8+\frac{\eta}{2}\sum_i\big[t_i(1-t_i)-F(t_i)\big]+O(\eta^2),
 \label{hr:Weyl-result}\\
 G_{\rm W}
 &=\frac87-\frac{\eta^2}{2}\int_0^1 F^2\,\mathrm dt+O(\eta^3).
 \label{hr:weyl-weak-G}
\end{align}
At fixed $r,Y$, moving the branes to the right lowers the
weight at the opposite endpoint. By~\eqref{hr:profile},
\[
W(0)=1-r^{-2}+\frac{\eta}{2}\sum_i(1-t_i)^2 .
\]
For $r$ just above one, the small positive limiting value
$1-r^{-2}$ allows the left endpoint term $1/(J\sqrt{W(0)})$
to drive both Laplacians through zero while the branes are
still separated.

\begin{figure}[tbp]
 \centering
 \includegraphics[width=\textwidth]{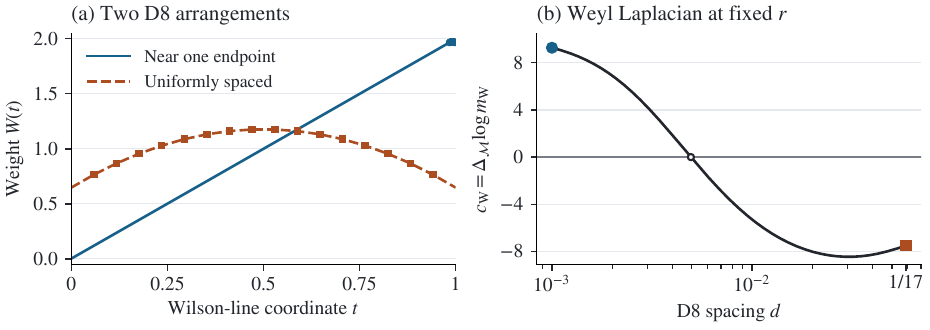}
 \caption{The Weyl Laplacian of Type I$'$ as the D8 arrangement varies at fixed $r=1.001$. The branes follow $t_i=1-(17-i)d$ for $i=1,\ldots,16$. (a) The weight $W$ and D8 positions for $d=10^{-3}$ (circles) and $d=1/17$ (squares). (b) The full eighteen-dimensional trace $c_{\rm W}$ evaluated along the family. It is approximately $9.277$ and $-7.520$ for the two displayed arrangements. All D8-branes remain separated in the open interval and $W$ stays positive.}
 \label{fig:weyl-shape}
\end{figure}

At $r=1.001$, integrating $\sqrt W$ piecewise gives
$(c_{\rm W},\mathcal L_{\rm W})\simeq(-7.51957,-6.39016)$
for the uniform arrangement $t_i=i/17$ and $(9.27730,10.17256)$
for the cluster $t_i=1-10^{-3}(17-i)$.
Figure~\ref{fig:weyl-shape} shows the full eighteen-dimensional
trace $c_{\rm W}$ along this family.

As $Y$ increases at fixed $(r,t_i)$ on each ray, the two
spacings decay at the same exponential rate. The opposite signs
of $\mathcal L_{\rm W}$ persist by~\eqref{hr:weyl-exact}, ruling
out a common asymptotic Laplace eigenvalue. Since
$\partial_Y^2\log m_{\rm W}=0$, the entire trace $c_{\rm W}$
is transverse to the ray. A nine-dimensional observer can thus
distinguish the source distributions arbitrarily far along the
rays by comparing the spacing in nearby vacua.

We suggest testing the universality of ESC-based constraints
on the asymptotic geometry of quantum-gravity moduli spaces
by identifying which features of the warp factor and dilaton
profile survive at infinite distance. In other running limits
one can then ask whether varying these features changes the
transverse trace at fixed mass decay rate and fixed number
of decompactifying dimensions.

An individual pole samples where the sources sit relative to its wavefunction. To exhibit this dependence, let \(k=n\pi\) and
hold \(n\geq 1\) fixed as \(\eta\to0\). The normalized unwarped
Neumann mode is \(\sqrt 2\cos(kt)\). Hellmann--Feynman
differentiation with respect to the spectral weight gives
\(\left.\partial_\eta\log\nu_n\right|_0
=-\int_0^1 F\cos^2(kt)\,\mathrm dt\). Using \(\int F=0\),
\(F'(0)=8\), \(F'(1)=-8\), and
\(F''=-\sum_i\delta(t-t_i)\), two integrations by parts reduce the
integral to the position sum \(S_n=\sum_i\cos(2kt_i)\). We obtain
\begin{equation}
 \int_0^1 F\cos(2kt)\,\mathrm dt=\frac{S_n-16}{4k^2},
 \qquad
 \log\frac{\nu_n}{k}
 =\frac{\eta(16-S_n)}{8k^2}+O_{n,C^2}(\eta^2).
 \label{hr:finite}
\end{equation}
The error admits two shape derivatives on compact sets of separated
positions. Each cell can be pulled back affinely to a fixed interval,
where the transfer maps are analytic. The spectral root is simple,
and \(\partial_x=-2\eta\partial_\eta\) preserves the error order.
The second derivative in \(t_i\) of the displayed pole correction is
\(\tfrac{\eta}{2}\cos(2kt_i)\). Its contraction with the inverse
Wilson-line metric therefore gives a finite term as \(\eta\to0\), with
\begin{equation}
 c_n=-8+S_n+O_n(\eta),\qquad
 \mathcal L_n=-\frac{48}{7}+S_n+O_n(\eta),\qquad
 \Delta_{\mathcal M}D_n=S_n+O_n(\eta).
 \label{hr:finite-result}
\end{equation}
At each shape we can take $Y$ large enough for weak Type I$'$
coupling. We evaluate the full traces before taking $\eta\to0$
at fixed $n,t_i$. For $\log J=O(\eta^2)$ the inverse metric
$2/\eta$ leaves only an $O(\eta)$ position contribution.
The standing wave instead samples $F$ with intensity
$2\cos^2(kt)$, retaining a Fourier component at order $\eta$.
The same inverse metric gives this term finite weight. Thus
$c_{\rm W}\to-8$ while $c_n\to-8+S_n$.

For $t_i=i/17$, $m_{17}/m_1$ approaches its flat value $17$,
while $\Delta_{\mathcal M}\log(m_{17}/m_1)\to S_{17}-S_1
=16-(-1)=17$. For every fixed $n\geq1$, $S_n$ varies with
the positions. Analyticity on the connected chamber then implies
that $c_n$ and $\mathcal L_n$ vary on every regular open set.

An observer can recover part of the source distribution from
the first sixteen moments $S_n=\lim_{\eta\to0}(c_n+8)$.
Since $\cos(2\pi n t_i)$ is the $n$th Chebyshev polynomial of
$\cos(2\pi t_i)$, these moments determine the first sixteen
power sums. Newton's identities recover the unordered values
of $\cos(2\pi t_i)$ with multiplicities, leaving the reflections
$t_i\leftrightarrow1-t_i$ unresolved.

The scalar-charge norm of each pole has an exact expression even
away from weak warping. Fix a real positive-level mode \(\psi_n\)
with \(\int_0^1 W\psi_n^2\,\mathrm dt=1\) and define, for this mode,
\begin{equation}
 \rho=\psi_n^2,\quad
 R=\int_0^1\rho\,\mathrm dt,\quad
 P(t)=tR-\int_0^t\rho(u)\,\mathrm du,\quad
 q=\frac{\psi_n'}{\nu_n},\quad
 \mathcal E=W\rho+q^2.
 \label{hr:mode-norm-aux}
\end{equation}
The weighted eigenvalue problem and the endpoint conditions give
\(q'=-\nu_n W\psi_n\), \(q(0)=q(1)=0\),
\(\mathcal E'=W'\rho\), and \(\int_0^1\mathcal E\,\mathrm dt=2\).
The last equality uses \(\int_0^1 q^2\,\mathrm dt
=\int_0^1 W\rho\,\mathrm dt=1\).
For any scalar coordinate \(b\), differentiation of the
eigenvalue problem gives
\(\partial_b\log\nu_n=-\tfrac12\int_0^1(\partial_bW)\rho\,\mathrm dt\),
so \(\partial_x\log\nu_n=1-R\) and
\(\partial_{A_i}\log\nu_n=-\eta P(t_i)\). Contracting these
components and the common mass prefactor gives
\[
 G_n-\frac87=(1-R)+(1-R)^2+\frac{\eta}{2}\sum_iP(t_i)^2 .
\]
As in \eqref{hr:weyl-gradient-trace}, integration by parts turns the
last term into \(\int_0^1 W'PP'\,\mathrm dt\). Using
\(P'=R-\rho\), \(\int_0^1 W P'\,\mathrm dt=R-1\), and
\(\mathcal E'=W'\rho\), this integral is
\(R(1-R)+2R-\int_0^1\mathcal E\rho\,\mathrm dt\).
Finally, integrating \((q\psi_n^3)'\) shows that
\(3\int_0^1q^2\rho\,\mathrm dt=\int_0^1 W\psi_n^4\,\mathrm dt\).
The norm is thus set by the fourth moment of the normalized mode,
\begin{equation}
 \boxed{G_n=\frac{22}{7}-\frac43\int_0^1 W\psi_n^4\,\mathrm dt .}
 \label{hr:pole-fourth-moment}
\end{equation}
Equivalently, for \(a_{nnj}=\int_0^1 W\psi_n^2\psi_j\,\mathrm dt\),
spectral completeness gives
\[
 \sum_j(\nu_j/\nu_n)^2 a_{nnj}^2
 =\frac43\int_0^1 W\psi_n^4\,\mathrm dt .
\]
This is the mass-weighted sum rule for spin-two KK scattering
in ref.~\cite[eq.~(29)]{Chivukula2019}.
Equation~\eqref{hr:pole-fourth-moment} relates the same spectral
moment to the mass gradient on the full scalar manifold.
Since $\psi_n^2$ has unit mean in the measure $W\,\mathrm dt$,
a larger variance of the mode intensity gives a smaller $G_n$.

To prove $G_n<8/7$, we must show that
$\int_0^1W\psi_n^4\,\mathrm dt$ exceeds its flat value $3/2$.
Completing a square with $\mathcal E=W\psi_n^2+q^2$ introduces
the integral of $q^4/W$. To relate the two fourth moments,
we integrate $(\psi_n q^3/W)'$ using $q(0)=q(1)=0$ and
$(q^4)'=-4\nu_n W\psi_n q^3$. This gives
\[
 \int_0^1\left(\frac{q^4}{W}-W\psi_n^4\right)\mathrm dt
 =\frac{1}{4\nu_n^2}\int_0^1 q^4\,\mathrm d\!\left(\frac{W'}{W^3}\right)
 =-Z_n .
\]
The derivative of \(W'/W^3\) contributes the interior slope jumps
and a regular term. Completing the square in
\eqref{hr:pole-fourth-moment} then gives
\begin{align}
 \frac87-G_n
 &=\frac12\left[\int_0^1\frac{(\mathcal E-2W)^2}{W}\,\mathrm dt+Z_n\right],
 \nonumber\\
 Z_n&=\frac{1}{4\nu_n^2}\left[
 \eta\sum_i\frac{q(t_i)^4}{W_i^3}
 +3\int_0^1\frac{q^4(W')^2}{W^4}\,\mathrm dt\right].
 \label{hr:pole-strict-deficit}
\end{align}
The D8 charges fix the sign of the wall term. On a nonflat
regular profile there is an open segment with \(W'\ne0\).
For a positive eigenvalue, \(q\) cannot vanish throughout such a
segment, since \(q'=0\) there would also force \(\psi_n=0\).
Thus \(Z_n>0\) and every positive pole has \(G_n<8/7\).
At fixed $n$, the square in~\eqref{hr:pole-strict-deficit}
and the bulk term in $Z_n$ are both $O_n(\eta^2)$. The linear
term samples the derivative of the unwarped mode at the D8
positions. Substituting $q_{\rm flat}(t)=-\sqrt2\sin(kt)$
in the brane contribution gives
\begin{equation}
 G_n=\frac87-\frac{\eta}{8k^2}\sum_i[1-\cos(2kt_i)]^2+O_n(\eta^2).
 \label{hr:pole-weak-G}
\end{equation}
The dilaton contributes a fixed $25/28$ to $G_n$, and the Wilson
lines only partially compensate the radial change. The local D8
term generically shifts $G_n$ at order $\eta$, whereas the
optical average first shifts $G_{\rm W}$ at order $\eta^2$
in~\eqref{hr:weyl-weak-G}.

For $n=17$ and $t_i=i/17$, every brane lies at an extremum of
the unwarped mode. All $q_{\rm flat}(t_i)$ vanish, so the
linear correction to $G_{17}$ vanishes. Taking the position
derivatives before evaluating at this configuration gives
$S_{17}=16$ in~\eqref{hr:finite-result}.
The bulk term enforces $G_n<8/7$ at finite warping. Together
with $G_n\to8/7$ as $\eta\to0$, this shows that the full
charge length varies across the chamber for every positive level.

One check of the Weyl norm comes from bringing all sixteen
branes to the same endpoint at fixed \(r>1\), as in the
frozen \(SO(32)\) comparison. In the limit \(t_i\to1\) each \(B_i\)
tends to zero in \(L^1\), and \(W\geq 1-r^{-2}>0\) along the
approach. Hence the Wilson-line components of
\(-\nabla\log m_{\rm W}\) tend to zero. Set
\(\delta=r^{-2}\) and \(Q=\sqrt{1-\delta^2}\). From
\[
 J=\frac{(1+\delta)^{3/2}-(1-\delta)^{3/2}}{3\delta},
\]
the remaining components and squared norm are
\begin{align}
 -\partial_x\log m_{\rm W}&\longrightarrow-\frac{3Q}{2(2+Q)},
 &-\partial_Y\log m_{\rm W}&=\frac{5}{2\sqrt7},
 \nonumber\\
 G_{\rm W}&\longrightarrow\frac{25}{28}+\frac{9Q^2}{4(2+Q)^2}.
 \label{hr:frozen-gradient-check}
\end{align}
The two components agree with Eq.~(C.19) of ref.~\cite{Etheredge} under
\(\varphi_B=x\) and \(\varphi_C=Y+\mathrm{const}\). The full
Laplacian also contains the Wilson-line Hessian and the
scalar-volume drift, which enter even when the Wilson-line first derivatives vanish in the stack limit. Equation~\eqref{app:frozen-full-trace} gives the resulting shift of the Weyl response relative to the induced trace.

\subsection{High levels and counting at fixed energy}
\label{hr:largen}

A nine-dimensional observer can infer the leading mass of a
highly excited KK graviton from the density of tensor poles.
Does replacing $m_n$ by $n m_{\rm W}$ also give the correct
scalar charge and normalized mass Laplacian? We follow each pole at fixed
$n$ through nearby vacua and evaluate its derivatives in all
eighteen scalar directions at a regular reference vacuum with
separated branes. We then compare successively higher levels
at that same vacuum.

It is convenient to use a coordinate in which a high-frequency tensor wave
accumulates phase at a constant rate. With \(W_i=W(t_i)\), define
\begin{equation}
 \begin{gathered}
  \sigma(t)=\frac{1}{J}\int_0^t\sqrt{W(u)}\,\mathrm du,
      \qquad \sigma_i=\sigma(t_i),\\
  v(\sigma)=W(t)^{1/4}\psi(t),\qquad \kappa=J\nu .
 \end{gathered}
 \label{hr:phases}
\end{equation}
Equation~\eqref{hr:PW} gives $\sigma(t)=s$. A high-frequency wave measures the conformal position $s_i$, while the position fixed by BPS string masses is $t_i=2A_i$. The optical interval is \([0,1]\) at every point of the moduli space. Its
internal points \(\sigma_i\) move when the D8 positions change. The tensor
equation becomes
\begin{equation}
 \begin{gathered}
  -\frac{\mathrm d^2v}{\mathrm d\sigma^2}+Vv=\kappa^2v,
  \qquad \frac{\mathrm dv}{\mathrm d\sigma}(j)=\beta_j v(j)
  \quad (j=0,1),\\
  V=V_{\rm reg}+\sum_i a_i\delta(\sigma-\sigma_i).
 \end{gathered}
 \label{hr:schr}
\end{equation}
Writing \(b=\tfrac14\partial_\sigma\log W\), we have
\(V=b^2+\partial_\sigma b\) and \(\beta_j=b(j)\) with one-sided endpoint
values. On each affine segment, and at each D8 respectively, this gives
\begin{equation}
 V_{\rm reg}=-\frac{5J^2(\partial_t W)^2}{16W^3},
 \qquad a_i=[b]_i=\frac{J[\partial_t W]_i}{4W_i^{3/2}}
                =-\frac{\eta J}{4W_i^{3/2}}.
 \label{hr:potential}
\end{equation}
Continuity of the original profile and flux gives $[v]_i=0$ and
$[\partial_\sigma v]_i=a_i v(\sigma_i)$. A unit D8 charge fixes
$[H']_i=-1$, hence $[\partial_t W]_i=-\eta$ at fixed $r$.
The point interaction in~\eqref{hr:schr} has $a_i<0$, with
magnitude set by $\eta$, the optical length $J$ and the local
weight $W_i$. Its sign reverses in the Dirichlet
partner~\eqref{hr:partner}.

Let \(\mathfrak H(\kappa)=\partial_\sigma v(1)-\beta_1v(1)\) for the solution started
with \(v(0)=1\), \(\partial_\sigma v(0)=\beta_0\). In the normalized state
\((v,\partial_\sigma v/\kappa)\), free propagation through optical length
\(d\) is a rotation with entries \(\cos(\kappa d)\) and \(\sin(\kappa d)\).
A point interaction inserts \(1+a_i E_{21}/\kappa\), where \(E_{21}\) is
zero except for its entry \((2,1)\), which is one. For the continuous
potential the corresponding insertion is
\(V_{\rm reg}E_{21}\,\mathrm d\sigma/\kappa\). Inserting the potential once
between the free waves yields
\(\int_0^1\cos[\kappa(1-\sigma)]\cos(\kappa\sigma)\,\mathrm d\mu_V\),
where $\mathrm d\mu_V=V_{\rm reg}\,\mathrm d\sigma+\sum_i a_i\delta_{\sigma_i}$.
The endpoint terms add \((\beta_0-\beta_1)\cos\kappa\). The resulting
characteristic function is
\begin{align}
 \mathfrak H(\kappa)&=-\kappa\sin\kappa+B\cos\kappa
      +\frac12\sum_i a_i\cos[\kappa(1-2\sigma_i)]+R(\kappa),
 \label{hr:characteristic}\\
 B&=\beta_0-\beta_1+\frac12\int_0^1V_{\rm reg}\,\mathrm d\sigma
                      +\frac12\sum_i a_i
   =\frac12\left(\beta_0-\beta_1+\int_0^1 b^2\,\mathrm d\sigma\right).
 \nonumber
\end{align}
At fixed background, Corollary~1.3 of ref.~\cite{HrynivMykytyuk} gives the same
constant and oscillatory frequency corrections through the Dirichlet
partner of \eqref{hr:schr}, which has the same positive spectrum. The coefficient match is given in appendix~\ref{app:hm}. The position-dependent phase already occurs for a single semitransparent wall in a cavity~\cite{MoralesKirsten2010}. For the full scalar trace we need to know how rapidly the
optical positions $\sigma_i$ change per unit distance in
the metric~\eqref{hr:metric}. Since differentiating a phase
can bring down a factor of $\kappa$, we must also control the
first two shape derivatives of the remainder $R$.

Let \(K\) be a compact subset of the regular separated shape chamber, with
shape coordinates \(z=(x,t_1,\ldots,t_{16})\). Pull each segment back to a
fixed affine interval before differentiating the transfer matrix. Segment
lengths, potential coefficients and the derivatives used below are bounded
on \(K\). A \(z\)-derivative of a free phase costs at most one power of
\(\kappa\), whereas a \(\kappa\)-derivative brings a bounded length. Terms
with at least two insertions have size \(O_K(\kappa^{-2})\) in the normalized
state. The ordered integrals over smooth segments give factorial bounds
for their sum, and there are only finitely many jump matrices. For the
single continuous insertion, integration by parts once on each segment
bounds its oscillatory part by \(O_K(\kappa^{-1})\) in \(\mathfrak H\). These estimates
also apply to endpoint terms with an insertion. Restoring the factor of
\(\kappa\) in the boundary derivative gives
\begin{equation}
 \bigl|\partial_\kappa^j\partial_z^\gamma R(\kappa)\bigr|
 \le C_K\kappa^{|\gamma|-1},\qquad 0\le j\le2,\quad |\gamma|\le2 .
 \label{hr:R}
\end{equation}

For \(k=n\pi\), the characteristic function changes sign across a
sufficiently wide \(O_K(k^{-1})\) neighborhood of \(k\), where
\(\partial_\kappa\mathfrak H=-(-1)^n k+O_K(1)\). Its unique root in that neighborhood
has label \(n\). Indeed, one can deform \(W\) to one through positive weights
\(1+\lambda\eta F\), \(0\le\lambda\le1\), with the same uniform root estimate.
The positive eigenvalues of the Neumann problem are simple throughout the
deformation and the constant zero mode stays at zero. Implicit
differentiation gives \(\partial_z(\kappa_n-k)=O_K(1)\) and
\(\partial_z^2(\kappa_n-k)=O_K(k)\). Expanding \eqref{hr:characteristic} about
\(k\) now yields
\begin{equation}
 \begin{gathered}
  D_n=\log\frac{\kappa_n}{k}
     =\frac{1}{k^2}\left[B+\frac12\sum_i a_i\cos(2k\sigma_i)\right]+E_n,\\
  |\partial_z^\gamma E_n|\le C_K k^{|\gamma|-3},\qquad |\gamma|\le2 .
 \end{gathered}
 \label{hr:Rn}
\end{equation}
For instance, replacing \(\cos[\kappa_n(1-2\sigma_i)]\) by its value at
\(k\) changes the numerator by \(O_K(k^{-1})\). Its first and second shape
derivatives are \(O_K(1)\) and \(O_K(k)\) by the root bounds just obtained.
The logarithm and the expansion of the free term obey the same remainder
estimates. Equation~\eqref{hr:Rn} gives \(D_n=O_K(n^{-2})\) and
\(\nabla D_n=O_K(n^{-1})\). Two moduli derivatives of the phase cancel the
factor \(k^{-2}\), giving
\begin{equation}
 c_n-c_{\rm W}=\Delta_{\mathcal M}D_n
   =-2\sum_i a_i |\nabla\sigma_i|^2\cos(2\pi n\sigma_i)+O_K(n^{-1}) .
 \label{hr:osc}
\end{equation}
With the full metric~\eqref{hr:metric}, $\nabla D_n=O_K(n^{-1})$
implies that the pole charge approaches the Weyl charge and
$G_n-G_{\rm W}=O_K(n^{-1})$. Thus $\mathcal L_n-\mathcal L_{\rm W}$
has the same leading oscillation as $c_n-c_{\rm W}$.
In AOB the rapid endpoint phases enter only through their
difference, and both Laplacians approach their Weyl values
by~\eqref{eq:C2} and~\eqref{eq:Lcorrection}. In Type~I$'$ a
scalar displacement shifts each internal phase by
$2\pi n\,\mathrm d\sigma_i$. The resulting sensitivity to the
motion of the branes survives in the second derivatives.

To compare the oscillatory term with~\eqref{hr:finite-result},
expand at weak warping. We have $\sigma_i=t_i+O(\eta)$ and
$a_i=-\eta/4+O(\eta^2)$. Since $\partial_{t_j}\sigma_i=\delta_{ij}+O(\eta)$,
the inverse Wilson-line metric gives $|\nabla\sigma_i|^2=2/\eta+O(1)$.
Thus each amplitude
$-2a_i|\nabla\sigma_i|^2$ approaches one. For $n\eta\ll1$ the
oscillatory sum in~\eqref{hr:osc} agrees with $S_n$ up to
$O(n\eta)$. At fixed warping even a small difference between
$\sigma_i$ and $t_i$ can shift the phase by order one at high $n$.

Each source contributes with nonzero amplitude in the separated chamber.
To see this, vary \(a=t_i\) at fixed \(x\) and fixed other positions.
Differentiating the integral that defines \(\sigma_i\) gives
\begin{equation}
 J\partial_a\sigma_i=\sqrt{W_i}-\frac{\eta}{2}\left[
 (1-\sigma_i)(1-a)\int_0^a\frac{\mathrm dt}{\sqrt W}
      +\sigma_i a\int_a^1\frac{\mathrm dt}{\sqrt W}\right].
 \label{hr:phase-motion}
\end{equation}
Compare \(W\) to the chords from \((a,W_i)\) to zero at either end.
Concavity and positive endpoint weights give
\[
 \int_0^a W^{-1/2}\,\mathrm dt<\frac{2a}{\sqrt{W_i}},
 \qquad
 \int_a^1 W^{-1/2}\,\mathrm dt<\frac{2(1-a)}{\sqrt{W_i}} .
\]
Since \(F\) has zero mean and
\(|\partial_t F|\le8\), integrating \(F(t)\le F(a)+8|t-a|\) gives
\[
 W_i\ge 1-4\eta+8\eta a(1-a)>8\eta a(1-a) .
\]
The last inequality uses \(r>1\), so \(\eta<1/4\). Therefore
\(J\partial_a\sigma_i>7\sqrt{W_i}/8\). The moduli metric is positive and
\(a_i<0\), so all coefficients \(-2a_i|\nabla\sigma_i|^2\) in
\eqref{hr:osc} are strictly positive.

\begin{figure}[tbp]
 \centering
 \includegraphics[width=\textwidth]{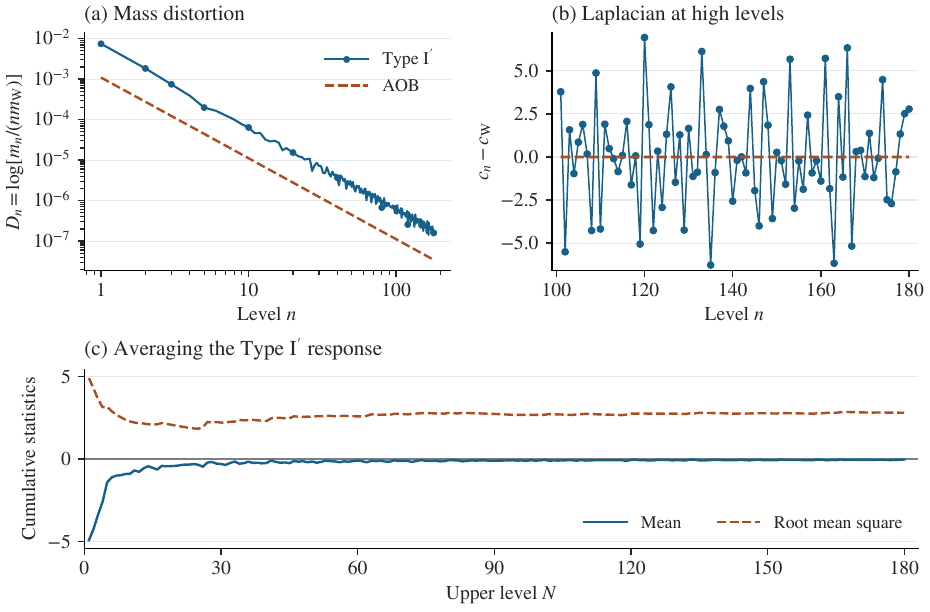}
 \caption{Positive spin-two levels of AOB at $x=\log 3$ and Type I$'$ at $r=3$. The sixteen D8-branes have Wilson-line positions $t_i=0.13+i/22+0.017\sin(\sqrt{2}\,i)$, $i=1,\ldots,16$. The optical positions are $\sigma_i=J^{-1}\int_0^{t_i}\sqrt{W}\,\mathrm{d}t$. We find the poles with Airy transfer on sloped cells and trigonometric transfer on flat cells, and differentiate the Neumann secular equation implicitly with respect to the moduli. (a) Both spectra approach their Weyl spacing. (b) The Type I$'$ response remains oscillatory at $101\le n\le 180$, while the AOB trace difference has magnitude below $2\times 10^{-6}$ there. We use the two-dimensional AOB and eighteen-dimensional Type I$'$ scalar metrics, respectively. (c) The cumulative mean and root mean square of the Type I$'$ trace difference, over $1\le n\le N$, exhibit cancellation in the mean.}
 \label{fig:spectral-response}
\end{figure}

The oscillatory sum has zero Ces\`aro mean since each \(\sigma_i\) lies
strictly between zero and one. Its mean square is positive. Frequencies
paired by \(\sigma\leftrightarrow1-\sigma\) contribute with the sum of
their positive coefficients, and the geometric sum gives vanishing cross
averages for the remaining distinct frequencies. Thus the sequence of
individual second-order responses fails to converge at every regular
separated shape, while
\begin{equation}
 \lim_{N\to\infty}\frac1N\sum_{n=1}^N c_n=c_{\rm W},
 \qquad
 \lim_{N\to\infty}\frac1N\sum_{n=1}^N\mathcal L_n=\mathcal L_{\rm W}.
 \label{hr:cesaro}
\end{equation}
The averaged remainder is \(O_K(\log N/N)\). Equivalently, the logarithmic
response of \((\prod_{n=1}^N m_n/n)^{1/N}\), with the labels held fixed,
converges to \(c_{\rm W}\). Figure~\ref{fig:spectral-response} shows the decay of $D_n$ in
both theories and the persistent oscillations in Type~I$'$.
Panel~(c) compares the vanishing mean of $c_n-c_{\rm W}$ over
fixed labels with its nonzero limiting root mean square
(appendix~\ref{app:typei-numerics}).

The frequencies of these oscillations determine the optical
positions of the branes up to reflection. At a frequency unique
to one brane, the ratio of the Fourier coefficient of
$c_n-c_{\rm W}$ to that of $(n\pi)^2D_n$ is
$-4|\nabla\sigma_i|^2$ (appendix~\ref{app:phase}).
The scattering strength cancels. An observer who measures
the spectrum and its scalar response can thus infer the
maximum rate of change of $\sigma_i$ per unit distance in
moduli space. For a reflected pair, the squared norm in the
ratio is replaced by its $|a_i|$-weighted mean.

How much of this information survives when individual levels
are unresolved? In~\eqref{hr:cesaro} we followed the same set
of poles in every vacuum. We now fix a smooth energy window
in nine-dimensional Einstein--Planck units. As the masses
change, so do the weights of poles near the edge of the window.
Given \(0\le\chi\le1\) smooth, equal to one near zero and vanishing for
\(u\ge1\), set
\begin{equation}
 N_\chi(E,\phi)=\sum_{n\ge1}\chi\!\left(\frac{m_n(\phi)}{E}\right),\qquad
 h_E=\frac{m_{\rm W}}{E},\qquad I_\chi=\int_0^\infty\chi(u)\,\mathrm du .
 \label{mov:count}
\end{equation}
At $\phi=(Y,z)$ the argument is $u_n=m_n/E=nh_E\exp(D_n)$.
We hold $E$ and $\chi$ fixed under differentiation. Poles well
below the transition region contribute to $N_\chi$ with unit
weight and drop out of its derivatives. With $\ell=\log m_{\rm W}$,
$g(u)=u\chi'(u)$ and $j(u)=ug'(u)$, the chain rule gives
\begin{align*}
 \nabla N_\chi&=\sum_{n\ge1}g(u_n)(\nabla\ell+\nabla D_n),\\
 \Delta_{\mathcal M} N_\chi&=\sum_{n\ge1}\bigl[
  g(u_n)(c_{\rm W}+\Delta_{\mathcal M}D_n)
       +j(u_n)|\nabla\ell+\nabla D_n|^2\bigr].
\end{align*}
The differentiated weights sample \(n\asymp h_E^{-1}\). In that band
\(u_n-nh_E=O_K(n^{-2})\) and \(\nabla D_n=O_K(n^{-1})\), so replacing the
weight arguments by \(nh_E\) and dropping \(\nabla D_n\) incurs at most
\(O_K(1)\) in the sums. The contribution of \(\Delta_{\mathcal M}D_n\) is
also \(O_K(1)\). Summation by parts bounds the oscillatory terms in
\eqref{hr:osc} because their partial sums are bounded uniformly on \(K\)
and the weights have bounded total variation. The \(O_K(n^{-1})\) part
sums to \(O_K(1)\) in the sampled band. Since \(\int g=-I_\chi\) and
\(\int j=I_\chi\), the Riemann sums give
\begin{align}
 N_\chi&=\frac{I_\chi}{h_E}+O_K(1),\nonumber\\
 \nabla N_\chi&=-\frac{I_\chi}{h_E}\nabla\ell+O_K(1),\nonumber\\
 \Delta_{\mathcal M}N_\chi&=\frac{I_\chi}{h_E}
       \bigl(|\nabla\ell|^2-c_{\rm W}\bigr)+O_K(1).
 \label{mov:count-bounds}
\end{align}
Dividing by $N_\chi\sim I_\chi/h_E$ reduces the $O_K(1)$
oscillatory contribution to $\Delta_{\mathcal M}N_\chi$
to $O_K(h_E)$. The two leading scalar-charge terms cancel
in the logarithmic Laplacian,
\[
\Delta_{\mathcal M}\log N_\chi
=\frac{\Delta_{\mathcal M}N_\chi}{N_\chi}
-|\nabla\log N_\chi|^2
=(G_{\rm W}-c_{\rm W})-G_{\rm W}+O_K(h_E).
\]
We thus obtain
\begin{equation}
 \boxed{\displaystyle
 \Delta_{\mathcal M}\log N_\chi(E,\phi)=-c_{\rm W}+O_K(h_E).}
 \label{mov:countlim}
\end{equation}
The minus sign reflects the inverse spacing in the leading
count, $N_\chi\sim I_\chi E/m_{\rm W}$. The fixed-background
Weyl law~\cite{planck} gives the leading density.
Equation~\eqref{mov:count-bounds} controls its response as
the poles move through the window. Smooth spectral sums also
enter species-scale calculations~\cite{SpeciesCFT}. Here we
count only positive neutral tensor poles, each with unit
multiplicity.

An observer can test the mass equation directly with the
spacing $m_\chi=I_\chi E/N_\chi$ inferred from the count.
At fixed $E$, eqs.~\eqref{mov:count-bounds}
and~\eqref{mov:countlim} give
\[
\frac{\Delta_{\mathcal M}m_\chi}{m_\chi}
=|\nabla\log N_\chi|^2-\Delta_{\mathcal M}\log N_\chi
=\mathcal L_{\rm W}+O_K(h_E).
\]
For the two D8 arrangements in figure~\ref{fig:weyl-shape},
a constant relative shift in $Y$ matches the leading densities
along the two running rays. By~\eqref{hr:weyl-exact},
$\Delta_{\mathcal M}m_\chi/m_\chi$ has opposite signs on
these rays for sufficiently small $h_E$. The dependence of
the mass equation on the source distribution thus survives
coarse graining.

The value of the count at the next order also distinguishes some shapes with the same spacing. Expanding the window to first order in $D_n$ in \eqref{hr:Rn} and applying Euler--Maclaurin summation to the positive lattice gives
\begin{equation}
 N_\chi=\frac{I_\chi}{h_E}-\frac12
       +\frac{B}{\pi^2}\,h_E\int_0^\infty\frac{\chi'(u)}{u}\,\mathrm du+O_K(h_E^2).
 \label{mov:subleading}
\end{equation}
The constant $-1/2$ is the endpoint term for $n\geq1$. The smooth window suppresses the oscillatory summands at this order, leaving the constant frequency shift $B$ of \eqref{hr:characteristic}. Since $\int_0^\infty\chi'(u)\,\mathrm du/u=\int_0^\infty(\chi(u)-1)\,\mathrm du/u^2<0$, two shapes with equal Weyl spacing but different $B$ have different counts at order $h_E$. Appendix~\ref{app:smooth} gives a pair of such backgrounds. Equation~\eqref{mov:count-bounds} controls the differentiated count.

To realize the spectral window physically, the spacing and the local string threshold must be separated. At fixed regular shape, the nine-dimensional heterotic dilaton
is \(\Phi_9=\sqrt7 Y/2\), and the physical running limit is
\(\Phi_9\to+\infty\). The Type~I$'$ scale parameter grows as
\(C\propto e^{3\Phi_9/5}\)~\cite{Etheredge,BedroyaRamanTarazi2023}. The maximal local Type~I$'$ string coupling scales as \(C^{-5/6}\)
and the smooth bulk string-frame curvature in string units as
\(O_K(C^{-5/3})\). The local redshifted string scale in Planck units has
the factor \(C^{5/6}(C^{25/3})^{-1/7}=C^{-5/14}\). Thus the lightest such
scale \(m_{s,\min}\) and the Weyl spacing obey
\begin{equation}
 m_{s,\min}\asymp_K e^{-3\Phi_9/14},\qquad
 m_{\rm W}\asymp_K e^{-5\Phi_9/7},\qquad
 \frac{m_n}{m_{s,\min}}\asymp_K n e^{-\Phi_9/2} .
 \label{hr:hierarchy}
\end{equation}
The window $1\ll n\ll e^{\Phi_9/2}$ grows along the running
ray, while $D_n$ and its shape derivatives are independent
of $Y$. For example, at each reference vacuum $\phi_0$ choose
$E_0=\sqrt{m_{\rm W}(\phi_0)m_{s,\min}(\phi_0)}$. Then
\[
\frac{m_{\rm W}(\phi_0)}{E_0}
=\frac{E_0}{m_{s,\min}(\phi_0)}
\asymp_K e^{-\Phi_9(\phi_0)/4}.
\]
The observer can thus probe increasingly many KK levels at
decreasing energy, parametrically below the local string
threshold. In taking local scalar derivatives at $\phi_0$
we hold $E=E_0$ fixed.

When a Swampland argument replaces a light tower by a single
mass scale, one must check that the approximation survives the
scalar derivatives entering the proposed constraint. Here the
Weyl spacing captures the scalar charge of a highly excited
particle and the normalized mass Laplacian inferred from a
smooth count. The Laplacian of an individual mass also probes
how localized sources move in the emerging dimension.
Appendix~\ref{app:hw-m5} exhibits the same mechanism for a
wrapped M5-brane in Ho\v{r}ava--Witten theory.

To test whether the geometric constraints derived from the
ESC in ref.~\cite{Aoufia} extend to other running limits,
we suggest comparing towers with matching leading spectral
densities along their respective rays. Varying the scalars
transverse to each ray would reveal which features of the
emerging geometry a lower-dimensional observer can distinguish
from the density alone. The response of individual levels
could then identify additional local data.
\clearpage
\section{Discussion}
\label{sec:discussion}

Rearranging the D8-branes in nine-dimensional Type~I$'$ can reverse
the sign of $\Delta_{\mathcal M}m_{\rm W}/m_{\rm W}$ while preserving
the Weyl spacing, its exponential decay rate and the norm of its
scalar charge. For the neutral spin-two tower in two-derivative
supergravity, neither $m_{\rm W}$ nor any fixed positive pole mass
is an asymptotic Laplace eigenfunction over this family. Indeed,
$\mathcal L_n$ varies on every open set of regular separated shapes
for each $n\geq1$, independently of $Y$. This answers the question
raised in section~6 of ref.~\cite{Aoufia}.

For decompactification to a vacuum, the ESC argument of
ref.~\cite{Aoufia} relates $c[m]$ to the contraction
of the transverse volume element in coordinates adapted to the
mass gradient. In Type~I$'$, the scalar charge generally has
components transverse to the running ray~\cite{Etheredge}.
The metric~\eqref{hr:metric} is a product, so the volume element
transverse to $\partial_Y$ is independent of $Y$. Writing
$m=e^{-\alpha Y}f(z)$ with $\alpha=5/(2\sqrt7)$ and
$z=(x,t_1,\ldots,t_{16})$, we obtain
\[
c[m]=\Delta_\perp\log f,\qquad
\mathcal L[m]=\alpha^2+\frac{\Delta_\perp f}{f},
\]
where $\Delta_\perp$ is the Laplacian on a surface of constant $Y$.
The entire logarithmic trace thus measures how the mass varies
between neighboring rays. A constant asymptotic eigenvalue requires
$f$ itself to be an eigenfunction of $\Delta_\perp$.

For the arrangements in figure~\ref{fig:weyl-shape}, a constant
relative shift in $Y$ matches the leading spectral densities while
preserving the opposite signs of both $c_{\rm W}$ and
$\mathcal L_{\rm W}$. A second pair illustrates how to match the
charge norm as well. At common $r$ and $Y$, fixing $J$ fixes both
$m_{\rm W}$ and $G_{\rm W}$ by~\eqref{hr:Weyl}
and~\eqref{hr:weyl-exact}. At $r=1.001$, take
\[
t_i^{(1)}=1-0.0054(17-i)\quad(1\leq i\leq16),\qquad
t_1^{(2)}=u,\quad t_i^{(2)}=1-0.001(17-i)\quad(2\leq i\leq16).
\]
The condition $J_2(u)=J_1$ has a solution at
$u\simeq0.7921776032$.\footnote{The segment integral in
	appendix~\ref{app:typei-numerics} gives $J_2(u)-J_1\simeq
	1.14\times10^{-7}$ at $u=0.79217$ and $-3.60\times10^{-8}$ at
	$u=0.79218$. Continuity gives a root. Evaluating the segment
	integrals and~\eqref{hr:weyl-exact} by interval arithmetic gives
	$-0.117<\mathcal L_{\rm W}^{(2)}<-0.114$ throughout this interval.}
Both rays have $J\simeq0.944951$ and $G_{\rm W}\simeq0.903046$.
The sum $\mathcal S$ of local warp weights at the branes and
endpoints differs, giving $\mathcal L_{\rm W}^{(1)}\simeq+0.15088$
and $\mathcal L_{\rm W}^{(2)}\simeq-0.11535$. A nine-dimensional
observer can therefore distinguish the two source distributions
through the second derivatives of the spacing.
Appendix~\ref{app:typei-numerics} shows analytically that
$\mathcal L_{\rm W}$ can change sign along a continuous curve
at fixed $r$, $Y$ and $J$.

The AOB comparison holds the tensor spectrum fixed and changes
the available scalar deformations. Stacking all D8-branes at the
right endpoint reproduces the AOB masses level by level and
the Weyl charge throughout the two-modulus slice, as in
\eqref{hr:frozen} and~\eqref{hr:frozen-gradient-check}. Taking
the full Type~I$'$ trace before stacking retains the Wilson-line
second derivatives and the radial drift. Their net contribution
in~\eqref{app:frozen-full-trace} tends to $-8$ in the subsequent
weak-warping limit. Hence, by~\eqref{eq:Linfty},
\[
\lim_{r\to\infty}\mathcal L_{\rm W}^{\rm AOB}=\frac87,\qquad
\lim_{r\to\infty}\lim_{t_i\to1}
\mathcal L_{\rm W}^{\rm Type\,I'}=-\frac{48}{7}.
\]
The two traces distinguish which deformations of the common
background are available to the lower-dimensional observer.

How much of the internal geometry can an observer infer without
resolving individual particles? For a smooth count at fixed
Einstein-frame energy, $\Delta_{\mathcal M}\log N_\chi$ measures
$-c_{\rm W}$ to leading order. Combining~\eqref{hr:weyl-exact}
and~\eqref{mov:count-bounds} gives
\[
|\nabla\log N_\chi|^2=\frac{22}{7}-\frac{2}{J^2}+O_K(h_E),
\qquad
\frac{\Delta_{\mathcal M}N_\chi}{N_\chi}
=\frac{190}{7}-\frac{\mathcal S}{J}+O_K(h_E).
\]
To leading order the gradient determines $J$ and the Laplacian
then determines $\mathcal S$. The two rays with matched $J$
therefore give the same leading count but different responses to
scalar displacements. At equal spacing, the count itself can
first distinguish shapes at order $h_E=m_{\rm W}/E$ through
the frequency shift $B$ in~\eqref{mov:subleading}.

Resolving the poles reveals how the sources move. For a frequency
unique to one brane up to reflection, the ratio of the Fourier
coefficient of $c_n-c_{\rm W}$ to that of $(n\pi)^2D_n$ is
$-4|\nabla\sigma_i|^2$ (appendix~\ref{app:phase}). The scattering
strength cancels, giving access to the maximum rate of change of
$\sigma_i$ per unit scalar distance. For a reflected pair the
squared rate is replaced by its $|a_i|$-weighted mean.

The use of a single tower scale in Swampland arguments thus depends
on the observable. At high levels $n m_{\rm W}$ reproduces the
leading masses and scalar charges in both theories. It also captures
the normalized mass Laplacians of individual poles in AOB.
In Type~I$'$ these retain finite oscillations from the moving
branes.

Both measurements fit within the hierarchy~\eqref{hr:hierarchy}.
At each reference vacuum we choose $m_{\rm W}\ll E\ll m_{s,\min}$
and hold $E$ fixed under scalar variations. Formally inserting the
neutral tensor count $N(\Lambda)\sim\Lambda/m_{\rm W}$ into the
nine-dimensional species relation $\Lambda^7N(\Lambda)\sim1$
in Planck units~\cite{SpeciesCFT} gives
$\Lambda_{\rm KK}\sim m_{\rm W}^{1/8}\sim e^{-5\Phi_9/56}$.
Since $\Lambda_{\rm KK}/m_{s,\min}\sim e^{\Phi_9/8}$, string
excitations enter before this estimate is reached. Extending the
calculation to string masses requires control of the first two
scalar derivatives of bulk and source corrections uniformly over
a growing range of levels.

In the Ho\v{r}ava--Witten universal sector, a wrapped M5-brane
exhibits the same sensitivity to source motion with a different
scalar metric. At the symmetric vacuum, opposite variations of the
boundary volumes displace the brane from the optical midpoint and
produce the even--odd splitting in~\eqref{hw:parity}. In the
separable torus channels of appendix~\ref{app:torus}, comparable
longitudinal and transverse momenta retain a finite fraction of the
oscillation in the original eighteen-dimensional trace. Extending
this analysis to coupled internal directions would require following
the response of high-frequency modes to moving sources without
an interval mode label.

In the M5 example, $\mathcal L_n$ can approach limits of opposite sign
for even and odd modes with the same limiting scalar-charge vector. An observer
who groups the poles by parity at the symmetric vacuum and tracks each
group in nearby vacua finds a leading difference of $2A_5$ between the
logarithmic Laplacians of the two smooth counts. Summing over parities
removes this signal. The scalar charges obey a common bound in both
compactifications. For the Weyl spacing and every positive tensor pole,
$|\nabla_\perp\log m|^2$ lies below $1/4$ in the regular separated
Type I$'$ chamber and below $3/8$ in the universal sectors of the two
regular nonflat Ho\v{r}ava--Witten models of appendix~C. Restoring
the contribution along the ray gives $G[m]<(d-1)/(d-2)$ in each case,
where the right-hand side is the squared scalar charge of a flat KK
tower in $d$ dimensions~\cite[eq.~(2.7)]{Sharpening2022}. This suggests
a question for extensions of the ESC to running limits. Under what
conditions on the sources and their allowed deformations does this
bound survive when the normalized mass Laplacian varies between rays?

\acknowledgments

This work was motivated by the question raised by Aoufia et al.\
in section~6 of ref.~\cite{Aoufia} and by the analysis of running
decompactification in ref.~\cite{Etheredge}. I thank Alessandro
Tomasiello for suggesting the comparison with all sixteen D8-branes
at one endpoint and for pointing me to the spectral asymptotics of
Hryniv and Mykytyuk~\cite{HrynivMykytyuk}. I am grateful to Muldrow
Etheredge for asking whether the scalar-charge norm remains constant
when all sixteen Wilson-line directions are included.

I used ChatGPT (OpenAI) to explore possible derivations and discuss the
physical interpretation of the results. I used GPT-6 Astra (OpenAI)
to assist with mathematical and numerical checks, literature searches,
reference verification, and the drafting and editing of parts of the
manuscript. I have personally reviewed the entire manuscript and take
full responsibility for its contents.

I also thank my friends for their support, which, unlike the
scalar-charge norm, has remained constant throughout this work.
\appendix
\clearpage
\section{Tensor reduction and the AOB spectrum}
\label{app:aob-spectral}

\subsection{Tensor kinetic term and source matching}
\label{app:tt}

For the backgrounds of sections~\ref{sec:aob} and~\ref{sec:typei},
we impose the sourced Bianchi identity for the Romans mass $F_0$
and hold the source charges fixed. The bulk term proportional to
$F_0\,\mathrm d C_9$ and the localized Wess--Zumino couplings to
the nine-form $C_9$ are independent of the metric and dilaton
in this formulation~\cite[eq.~(5.1)]{walls}. The part of the
ten-dimensional Einstein-frame action relevant to their variations is
\begin{align}
 S_{g,\Phi}&=\frac{1}{2\kappa_{10}^2}\int \mathrm d^{10}X\sqrt{-g}
      \left[R-\frac12(\partial\Phi)^2-V(\Phi)\right]\nonumber\\
   &\quad-\sum_i T_i\int_i\mathrm d^9X\sqrt{-\gamma}\,e^{5\Phi/4}
   +S_{\rm grav,bdry},\nonumber\\
 V&=\frac12 F_0^2e^{5\Phi/2}.
 \label{eq:action}
\end{align}
Here $S_{\rm grav,bdry}$ denotes the gravitational boundary terms,
$\gamma$ the induced metric and $T_i$ the signed source tensions.
The charges fix the jumps of $F_0$, which is constant on each
source-free segment~\cite{walls,PW}.

Write $\mathrm ds_{10,E}^2=e^{2A(u)}(\eta_{\mu\nu}\,\mathrm dX^\mu\mathrm dX^\nu+\mathrm du^2)$, with $\mu,\nu=0,\ldots,8$. For the relative external TT perturbation $\delta g_{\mu\nu}=e^{2A}h_{\mu\nu}$ we can set $\delta\Phi=\delta g_{uM}=0$, since the scalar and mixed linearized equations vanish by transversality and tracelessness. The trace-reversed bulk equation is $R_{MN}=\tfrac12\partial_M\Phi\partial_N\Phi+Vg_{MN}/8$. Its external background component gives $-(A''+8A'^2)=e^{2A}V/8$. On the single affine AOB segment, $A'=Z'/(24Z)$ and $Z''=0$ in~\eqref{eq:bg}, so this equation gives $Z'^2=9C^2F_0^2/4$. The external linearized Ricci tensor is
\begin{equation}
 \delta R_{\mu\nu}
 =-\frac12(\Box_9 h_{\mu\nu}+h_{\mu\nu}''+8A'h_{\mu\nu}')
  -(A''+8A'^2)h_{\mu\nu}.
\end{equation}
The variation $V\delta g_{\mu\nu}/8$ cancels the term without derivatives of $h_{\mu\nu}$. This yields the weighted tensor operator of section~\ref{sec:background}, with $\mathcal W=e^{8A}$~\cite{BachasEstes,planck}.

At an endpoint let the outward unit normal have component $n^u=\varepsilon_i e^{-A}$, where $\varepsilon_i=\pm 1$. In mixed external indices the curvature combination in the junction condition is
\begin{equation}
 K^\mu{}_{\nu}-K\delta^\mu{}_{\nu}
 =\varepsilon_i e^{-A}\left(-8A'\delta^\mu{}_{\nu}
                            +\tfrac12\partial_u h^\mu{}_{\nu}\right)+O(h^2).
\end{equation}
The tension source is proportional to $\delta^\mu{}_{\nu}$ in the same indices. Its variation vanishes in the TT sector. The perturbation therefore obeys $h'=0$ at both orientifolds. At an interior D8 the jump condition in a consistently oriented normal gives $[e^{-A}h']_i=0$, and continuity of the induced metric gives $[h]_i=0$. In a regular background $A$ is continuous, so the derivative condition is equivalent to continuity of the flux $\mathcal W h'$ in the conformal coordinate. Brane bending transforms as a scalar under the external Lorentz group. Its scalar and longitudinal contributions decouple from the linearized TT channel.

Up to polarization normalization, the quadratic action has the form
\begin{equation}
 S^{(2)}_{\rm TT}=-\frac1{8\kappa_{10}^2}
 \int\mathrm d^9X\,\mathrm du\,\mathcal W
  \left(\partial_\alpha h_{\mu\nu}\partial^\alpha h^{\mu\nu}
           +\partial_u h_{\mu\nu}\partial_u h^{\mu\nu}\right).
 \label{eq:aob-tt-action}
\end{equation}
The associated kinetic norm is $\int \mathcal W\psi^2\,\mathrm du$. The common energy domain is $H^1$ on the interval. Integrating its bilinear form by parts gives the same endpoint and flux conditions. In particular, these conditions follow from the specified bulk and source actions on each fixed vacuum. Differentiating with respect to a position modulus moves the interface between those vacua.

The Hessian discussed in the text is the Hessian of the pole location as a function of a constant scalar background. If $\zeta_i^{(n)}=-\nabla_i\log m_n$ and $\mathcal H^{(n)}_{ij}=\nabla_i\nabla_j\log m_n$, the corresponding variation of the squared mass in a local mass basis is
\begin{equation}
 \partial_i m_n^2=-2m_n^2\zeta_i^{(n)},\qquad
 \frac{\nabla_i\nabla_j m_n^2}{m_n^2}
   =2\mathcal H^{(n)}_{ij}+4\zeta_i^{(n)}\zeta_j^{(n)}.
\end{equation}
An on-shell two-scalar scattering calculation uses these mass variations together with kinetic vertices, basis connections and exchange terms.

\subsection{Regular spectral estimates and numerical checks}
\label{app:C2}

For the Neumann problem~\eqref{eq:SL}, put $w=q^{1/3}$, $v=w^{1/2}\psi$, and $Q=\partial_s-1/(6q)$. In $L^2(0,1)$ the tensor operator is $Q^\dagger Q$, with $Qv=0$ at the boundaries. Its fixed-domain quadratic form is
\begin{equation}
 \int_0^1\left(|v'|^2-\frac{5}{36q^2}|v|^2\right)\mathrm ds
 +\frac{|v(0)|^2}{6a}-\frac{|v(1)|^2}{6(a+1)},\qquad v\in H^1(0,1).
 \label{eq:form}
\end{equation}
The boundary terms enter when the form is differentiated. For example, using the original weighted variables and $\int_0^1w\psi_n^2\,\mathrm ds=1$, the first derivative of the eigenvalue is
\begin{equation}
 \partial_x\lambda_n^2
 =\int_0^1(\partial_x w)\left[(\psi_n')^2-\lambda_n^2\psi_n^2\right]\mathrm ds .
\end{equation}
The second term accounts for the varying kinetic norm, and subsequent differentiation also varies the eigenfunction.

The positive spectrum agrees with that of $QQ^\dagger$ on the Dirichlet domain, since $Q/\lambda_n$ and $Q^\dagger/\lambda_n$ map between the positive eigenspaces. Its form consists of the Dirichlet kinetic form and the positive potential $7/(36q^2)$. Thus, with $k=n\pi$, min--max gives
\begin{equation}
 k^2\leq\,\lambda_n^2\,\leq\,k^2+\frac{7}{36a^2}.
 \label{eq:aob-root-index}
\end{equation}
On a regular compact set this bound identifies the root near $k$ with the $n$th positive level in~\eqref{eq:C2}.

For a more explicit version of the uniform determinant estimate, write the order $-2/3$ Bessel functions as
\begin{align*}
 J_{-2/3}(z)&=\sqrt{2/(\pi z)}\,[P(z)\cos\theta-B_{\mathrm H}(z)\sin\theta],\\
 Y_{-2/3}(z)&=\sqrt{2/(\pi z)}\,[P(z)\sin\theta+B_{\mathrm H}(z)\cos\theta].
\end{align*}
Here $\theta=z+\pi/12$, $P=1+O(z^{-2})$ has an even inverse-power expansion and $B_{\mathrm H}=7/(72z)+O(z^{-3})$ has an odd one. With subscripts $0$ and $1$ denoting evaluation at $\lambda a$ and $\lambda(a+1)$, the determinant divided by its overall positive amplitude is
\begin{align}
 \frac{\pi\lambda\sqrt{a(a+1)}}{2}\,\mathfrak F
 &=\sin\lambda\,(P_0P_1+B_{\mathrm H,0}B_{\mathrm H,1})\nonumber\\
 &\quad+\cos\lambda\,(P_0B_{\mathrm H,1}-B_{\mathrm H,0}P_1).
\end{align}
The dephased Hankel amplitudes are analytic in a sector containing the positive ray. Error estimates for their finite expansions~\cite{dlmf} and Cauchy bounds on disks of radius proportional to $|z|$ give the symbol bound $O(|z|^{-N-j})$ after $j$ argument derivatives of a remainder $O(|z|^{-N})$. At $z=\lambda a(x)$ or $\lambda(a(x)+1)$, the factor $\lambda$ in each shape derivative is compensated by an extra power of $|z|^{-1}$. The only remaining phases are $\sin\lambda$ and $\cos\lambda$. On $K\Subset(0,\infty)$, substitution of $\lambda=k+b(x)/k$ therefore leaves a residual of size $O_{C^2(K)}(k^{-3})$ in the normalized determinant. Its $\lambda$ derivative is $(-1)^n[1+O_K(k^{-2})]$ in an $O_K(k^{-1})$ neighborhood of $k$. The symbol bounds also control the mixed derivatives entering the implicit-function formula, giving the twice differentiable error of~\eqref{eq:C2}.

\begin{figure}[tbp]
 \centering
 \includegraphics[width=\linewidth]{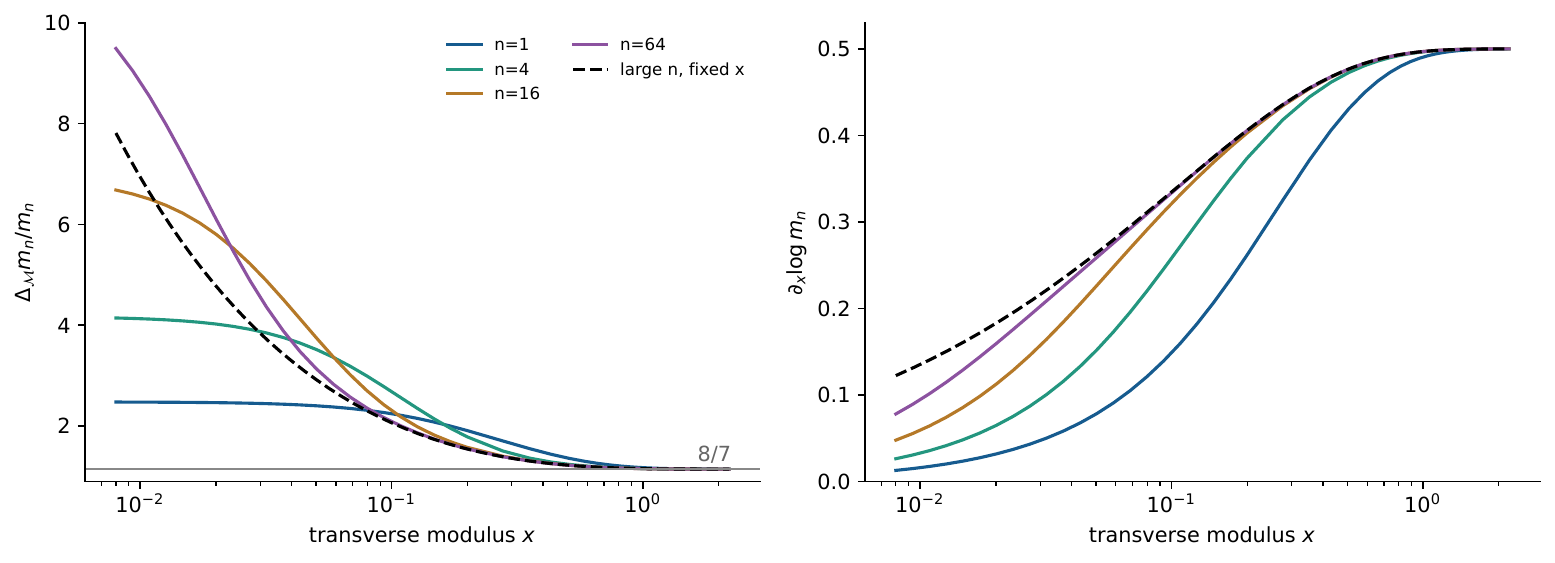}
 \caption{AOB responses from the exact characteristic roots and their derivatives. The left panel shows $\mathcal L_n$ and the right shows $g_n=\partial_x\log f_n$. The dashed curves give their respective Weyl values from~\eqref{eq:Linfty} and~\eqref{eq:A}. The curves depend on shape through $x$.}
 \label{fig:aob-fixed-responses}
\end{figure}

For the finite-level curves in figure~\ref{fig:aob-fixed-responses}, the positive mode is proportional to
\begin{equation}
 q^{1/3}
 \left[Y_{-2/3}(\lambda_n a)J_{1/3}(\lambda_n q)
      -J_{-2/3}(\lambda_n a)Y_{1/3}(\lambda_n q)\right].
\end{equation}
The normalized zero mode is $[3d(a)/4]^{-1/2}$. With $\widetilde F(\lambda,x)=\mathfrak F(\lambda,a(x))$, implicit differentiation gives
\begin{equation}
 \lambda_n'=-\frac{\widetilde F_x}{\widetilde F_\lambda},\qquad
 \lambda_n''=-\frac{\widetilde F_{xx}
              +2\widetilde F_{x\lambda}\lambda_n'
              +\widetilde F_{\lambda\lambda}(\lambda_n')^2}
                   {\widetilde F_\lambda}.
 \label{eq:implicit}
\end{equation}
Using~\eqref{eq:implicit} in~\eqref{eq:response}, we obtain the same
$\mathcal L_n$ as a direct Laplace--Beltrami evaluation in
$(a,\log C)$ for $x\in\{0.1,0.3,1\}$ and $n\in\{1,16\}$.
For $x\in\{0.02,0.3,1\}$ and $n\in\{1,4,12\}$, shooting the
Neumann equation and solving~\eqref{eq:characteristic} give
frequencies with a maximum relative difference of $1.7\times10^{-12}$.
In a separate check, expand the stiffness and mass matrices in
the orthonormal Neumann cosine basis, including the constant mode,
as $A_0+\epsilon A_1+\epsilon^2 A_2+\cdots$ and
$\mathbf 1+\epsilon B_1+\epsilon^2 B_2+\cdots$, respectively,
using the weight $(1+\epsilon(s-1/2))^{1/3}$ of
section~\ref{sec:finite}. Put $E_m=(m\pi)^2$. Since the first-order
shift vanishes, the coefficient of $\epsilon^2$ in $\lambda_n^2$ is
\begin{equation}
 (A_2-E_nB_2)_{nn}
   +\sum_{m\ne n}\frac{|(A_1-E_nB_1)_{mn}|^2}{E_n-E_m}.
\end{equation}
A basis of cutoff 192 reproduces $7/36$ within $2.9\times10^{-10}$ at $n=1,4,8$. These checks use the original weighted forms or the original ODE independently of the asymptotic Bessel expansion.

\subsection{The singular profile and the scale hierarchy}
\label{app:endpoint}

We obtain the singular spectrum by taking $a\downarrow0$ in the regular family. In the Dirichlet partner the forms increase monotonically to the form of $-\partial_s^2+7/(36s^2)$. Hardy's inequality bounds the potential by $7/9$ times the kinetic form, keeping the limit closed on $H^1_0(0,1)$. Monotone convergence of these forms and compactness of the interval embedding give convergence of each ordered eigenvalue. At $s=0$ the partner behaves as $s^{7/6}$ or $s^{-1/6}$. The form domain selects $s^{7/6}$, corresponding to $\sqrt s\,J_{2/3}(\lambda s)$. The right Dirichlet condition then gives $\lambda_n\to j_{2/3,n}$, the $n$th positive zero of $J_{2/3}$.

To compare with the even modes of Andriot and
Tsimpis~\cite[eqs.~(3.19), (4.18), appendix~B and table~1]{AndriotTsimpis2019},
restrict their circle coordinate to $0\leq\sigma_{\rm AT}\leq1/2$.
The weight is $2-4|\sigma_{\rm AT}|$, and evenness imposes
Neumann conditions at both ends. With $t=1-2\sigma_{\rm AT}$,
the equation becomes $-\partial_t^2\psi=2\pi^2\mu_n^2 t\psi$.
Setting $s=t^{3/2}$ gives
\[
 -\partial_s(s^{1/3}\partial_s\psi)
   =\frac{8\pi^2\mu_n^2}{9}\,s^{1/3}\psi,\qquad
 \partial_t\psi=\frac32s^{1/3}\partial_s\psi .
\]
Thus the endpoint conditions impose zero flux. At $s=0$ the
flux is $s^{1/6}Qv$, with $v=s^{1/6}\psi$ and
$Q=\partial_s-1/(6s)$. Its vanishing excludes the $s^{-1/6}$
branch of the partner mode $Qv$, selecting the same $s^{7/6}$
branch as the regular limit. Hence
$\mu_n=3j_{2/3,n}/(2\sqrt2\,\pi)$, giving $1.1397$ and $2.2047$
for the first two positive even modes.

Put $\nu=2/3$, $z_n=(1+a)\lambda_n$ and retain $\rho=(\tanh x)^{3/2}$. Equivalently to~\eqref{eq:characteristic},
\begin{equation}
 J_\nu(z_n) J_{-\nu}(\rho z_n)-J_{-\nu}(z_n) J_\nu(\rho z_n)=0,
 \qquad f_n=z_n(\cosh x)^{-3/2}.
 \label{eq:endchar}
\end{equation}
Near a fixed positive zero $j=j_{\nu,n}$, the small-argument ratio is
$J_\nu(\rho z)/J_{-\nu}(\rho z)=K_\nu z^{4/3}\tanh^2 x[1+O(z^2\tanh^3x)]$, where $K_\nu=\Gamma(1/3)/(2^{4/3}\Gamma(5/3))$. The ratio and the root are analytic in $x$ near zero. The connection formula and Wronskian give $J_{-\nu}(j)=\sqrt3/[\pi jJ_\nu'(j)]$. The logarithmic mass and its Laplacian therefore have the fixed-level endpoint limit
\begin{equation}
 \begin{aligned}
  \log f_n&=\log j_{\nu,n}+(r_n-3/4)x^2+O_n(x^4),\\
  \mathcal L_n(0^+)&=2r_n-\frac{17}{28},\qquad
  r_n=\frac{\sqrt3 K_\nu}{\pi j_{\nu,n}^{2/3}[J_\nu'(j_{\nu,n})]^2}.
 \end{aligned}
 \label{eq:aob-endpoint-response}
\end{equation}
The remainder can be differentiated twice at fixed level. In the opposite order, the Weyl response from~\eqref{eq:Linfty} grows as $3/(4\sqrt{x})$ near zero. The frequency offset $\lambda_n-n\pi$ tends to $\pi/12$ when $x\downarrow0$ is taken first and to zero when $n\to\infty$ is taken first.

To resolve this crossover, hold $\xi=n^{2/3}x>0$ fixed as $n$ increases and set $\tau=\pi\xi^{3/2}$. The left Bessel argument then remains finite. Define $M_\nu^2(z)=J_\nu(z)^2+Y_\nu(z)^2$ and the continuous phase $\beta(z)=\arg H_\nu^{(1)}(z)+\pi\nu$, with $\beta(0^+)=\pi/6$. The Wronskian gives $\beta'=2/(\pi zM_\nu^2)>0$. The Dirichlet mode is proportional to $\sqrt q\,M_\nu(\lambda q)\sin[\beta(\lambda q)-\beta(\lambda a)]$. Counting its zeros fixes the phase difference at the endpoints to be $\beta(z_n)-\beta(\rho z_n)=n\pi$. The large-$z$ expansion gives $\beta(z)=z+\pi/12+E(z)$ with $E^{(j)}=O(z^{-1-j})$ for $j\leq2$. The phase branch follows continuously from order $1/2$, for which $\arg H^{(1)}_{1/2}(z)=z-\pi/2$.

\begin{figure}[tbp]
 \centering
 \includegraphics[width=.86\linewidth]{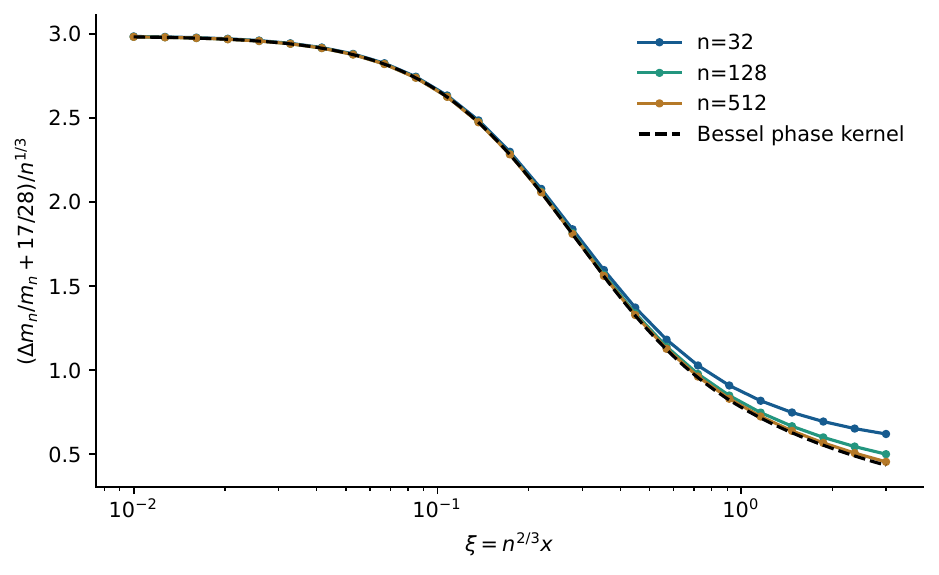}
 \caption{AOB response in the simultaneous endpoint and high-level limit. The rescaled finite-level responses $(\mathcal L_n+17/28)/n^{1/3}$ are plotted against $\xi=n^{2/3}x$ together with the kernel in~\eqref{eq:kernel}. Each curve takes the moduli derivatives at fixed $n$, and only then samples $x=\xi n^{-2/3}$.}
 \label{fig:aob-crossover}
\end{figure}

On a compact $K$ in $\xi>0$, $\rho=\xi^{3/2}/n+O_{C^2(K)}(n^{-7/3})$, and boundedness of $\beta(z)-z$ gives $z_n-k=O_K(1)$ for $k=n\pi$. Writing $u=z_n-k$ in the phase equation, the terms $\beta(\rho(k+u))-\beta(\tau)$ and $E(k+u)$ are $O_{C^2(u,\xi)}(n^{-1})$ for bounded $u$. Implicit differentiation gives
\[
 \log z_n=\log(n\pi)+\frac{\beta(\tau)-\pi/12}{n\pi}
                                 +O_{C^2(K)}(n^{-2}).
\]
Each $x$ derivative at fixed $n$ multiplies the corresponding $\xi$ derivative by $n^{2/3}$. In~\eqref{eq:response} the resulting $g_n^2$ is $O_K(n^{-2/3})$, while the $-(3/2)\log\cosh x$ term in $\log f_n$ contributes the constant $-3/2$ to $h_n$. Hence
\begin{equation}
 \mathcal L_n(\xi n^{-2/3})=n^{1/3}\mathcal K(\xi)-\frac{17}{28}
                              +O_K(n^{-2/3}),\qquad
 \mathcal K(\xi)=\frac{1}{\pi}\frac{\mathrm d^2\beta(\pi\xi^{3/2})}
                                     {\mathrm d\xi^2}.
 \label{eq:kernel}
\end{equation}
The small-argument expansion $\beta(z)=\pi/6+(\sqrt3/2)K_\nu z^{4/3}+O(z^{8/3})$ yields $\mathcal K(0^+)=\sqrt3 K_\nu\pi^{1/3}$ and agrees with~\eqref{eq:aob-endpoint-response} at large $n$. The large-$\xi$ behavior $\mathcal K\sim3/(4\sqrt\xi)$ matches the Weyl response near the endpoint. Figure~\ref{fig:aob-crossover} shows this limit of the classical spectrum.

\paragraph{The perturbative window.}
\label{app:aob-hierarchy}
For $x$ in a regular compact set,~\eqref{eq:bg} gives a maximal string coupling of order $C^{-5/6}$ and bulk string-frame curvature $\alpha'|R_s|=O_K(C^{-5/3})$ away from the sources. In nine-dimensional Einstein units $m_{s,\mathrm{loc}}\propto\Omega\mathcal I^{-1/7}/\sqrt{\alpha'}$. Using $\lambda_n\asymp_K n$ and~\eqref{eq:I} gives
\begin{equation}
 m_n\asymp_K nC^{-25/21},\qquad
 m_{s,\min}\asymp_K C^{-5/14},\qquad
 \frac{m_n}{m_{s,\min}}\asymp_K nC^{-5/6}.
 \label{eq:hierarchy}
\end{equation}
This is the origin of the window $1\ll n\ll C^{5/6}$ in section~\ref{sec:finite}. The derivatives of each mass are defined at fixed $n$ before any growing sequence of level labels is selected. For a ray with $x,y\to\infty$, $\log\Omega_{\min}=(\sqrt7\,y-3x)/4+O(1)$, so a sufficient fixed-level hierarchy is $\mathrm dy/\mathrm dx>3/\sqrt7$ along a straight ray. To resolve the smaller $e^{-4x}$ correction in~\eqref{eq:fixedn}, one can first suppress string corrections at a fixed regular shape and then take the shape limit. Along $C=e^{\gamma x}$ with $\gamma>14/5$, both $e^{\Phi_{\max}}\asymp C^{-5/6}e^{-5x/3}$ and $n^2/\Omega_{\min}^2\asymp n^2C^{-5/3}e^{2x/3}$ are $o(e^{-4x})$ at fixed $n$. This hierarchy concerns the expansion parameters of smooth local perturbation theory. Comparing differentiated exact string masses would require bounds on the derivatives of the omitted bulk and source corrections, particularly in the singular limit.

\section{Type I\texorpdfstring{$'$}{'} normalization and spectral checks}
\label{app:typei}

\subsection{Mass units and the frozen stack}
\label{app:typei-dictionary}

The factor of two in the Wilson coordinate and the radius coefficient in \eqref{hr:PW} can be fixed before solving the tensor equation. Use the interval coordinate $u=2\pi s$ in the conventions of ref.~\cite{PW}. With $H$ in D8-charge units, the function $w$ used in eqs.~(12)--(16) of that reference obeys
\begin{equation}
 w(u)^3=\frac{3\mu_8}{\sqrt{2}}(2\pi)H(s).
 \label{app:typei-PW-w}
\end{equation}
Here $\mu_8$ is the D8 charge in these conventions. Taking the
left endpoint as the origin, define
$L_i=\int_0^{2\pi s_i}w^{-1}\,\mathrm du$ and
$L_{\rm int}=\int_0^{2\pi}w^{-1}\,\mathrm du$.
For $i\ne j$, the string from brane $i$ to brane $j$ has energy
proportional to $|L_i-L_j|$, while the string to the image of
brane $j$ across the left endpoint has energy proportional to
$L_i+L_j$. Dividing by the energy of the unit winding string
cancels the tension and the conversion of time units. The dual heterotic states
have root charges $P=e_i\pm e_j$ and vanishing integer momentum
and winding numbers. Their mass ratios give~\cite{PW}
\[
|A_i\pm A_j|=\frac{|L_i\pm L_j|}{2L_{\rm int}} .
\]
In the ordered chamber these relations fix
\begin{equation}
 A_i=\frac{\displaystyle\int_0^{2\pi s_i}w^{-1}\,\mathrm du}
           {\displaystyle 2\int_0^{2\pi}w^{-1}\,\mathrm du}
     =\frac{t_i}{2}.
 \label{app:typei-Ai}
\end{equation}
This also follows directly from eq.~(2.11) of ref.~\cite{CachazoVafa2000}. The matching of the Einstein and gauge terms together with the winding mass gives the heterotic string-frame circle radius $R_{\rm h}$,
\begin{equation}
 R_{\rm h}^2=
 2^{-3/2}\mu_8^{-1}
 \frac{\displaystyle\int_0^{2\pi}w\,\mathrm du}
      {\displaystyle\left(\int_0^{2\pi}w^{-1}\,\mathrm du\right)^2}
 =\frac34\frac{I_+}{I_-^2}.
 \label{app:typei-Rh}
\end{equation}
The radius on the left is in the units $\alpha'_{\rm h}=2$ of that calculation. Dividing $R_{\rm h}^2$ by $\alpha'_{\rm h}$ gives the dimensionless $r^2$ in \eqref{hr:PW}.

For the neutral tensor the conformal-interval frequency $J\nu_n$ has to be multiplied by $\mathcal I^{-1/7}$ to give a nine-dimensional Planck-unit mass, up to the fixed coordinate length. The BPS comparison in those same units gives
\begin{equation}
 \frac{e^{Y/\sqrt7}}{r}\ \propto\ C^{5/3}I_-\mathcal I^{-1/7}
 \ \propto\ \mathcal I^{2/35} I_- I_+^{-1/5}.
 \label{app:typei-winding-match}
\end{equation}
The second form uses $C^{5/3}\propto(\mathcal I/I_+)^{1/5}$. Eliminating $\mathcal I$ and using $J=(I_-I_+)^{-1/2}$ gives $J\mathcal I^{-1/7}\propto e^{-5Y/(2\sqrt7)}r^{1/2}$, as in \eqref{hr:mass}. Equivalently,
\begin{equation}
 Y=\frac{10}{3\sqrt7}\log C+\frac{5}{2\sqrt7}\log I_+
     +\mathrm{const}.
 \label{app:typei-Y}
\end{equation}
Thus a variation at fixed $Y$ keeps $C I_+^{3/4}$ fixed.
Using~\eqref{hr:PW} and $J=(I_-I_+)^{-1/2}$ gives
\[
I_+=\left(\frac{8r^2}{3}\right)^{1/3}J^{-4/3},
\qquad C\propto e^{3\sqrt7Y/10}\,r^{-1/2}J .
\]
All proportionality factors here are independent of the moduli.

For the stack at the right endpoint, $H=8(a+s)$. Defining
$d_j=(1+a)^{j/3}-a^{j/3}$, we obtain
$I_-=3d_2/4$ and $I_+=3d_4/2$. Substitution gives
$r^2=d_4/d_2^2$ and $Jd_4^{3/4}=(2\sqrt2/3)r^{1/2}$,
with $d_4=d(a)$ in~\eqref{hr:frozen}.

The Weyl response gives an explicit check of the difference between two derivatives tangent to this slice and the full trace taken before freezing. Let $W_{\rm fr}(t)=1+r^{-2}(2t-1)$, $J_{\rm fr}=\int\sqrt{W_{\rm fr}}\,\mathrm dt$, and $L_{-,\rm fr}=\int W_{\rm fr}^{-1/2}\,\mathrm dt$, with integrals over the unit interval. Write $c_{\rm W}^{\rm ind}$ for the trace with the induced $x,Y$ metric. At each $r>1$ the lower bound on $W$ is uniform on the approach to the stack. The first position derivative of $J$ vanishes there. The second one has the limit
\begin{equation}
 \lim_{t_j\to1}\partial_{t_i}^2 J
  =\frac{\eta}{2}\left(L_{-,\rm fr}-W_{\rm fr}(1)^{-1/2}\right).
 \label{app:frozen-j-hess}
\end{equation}
Indeed, $\partial_{t_i}^2W=\eta(1-\delta(t-t_i))$ has a constant and an atomic contribution, while the integral of $(\partial_{t_i} W)^2/W^{3/2}$ tends to zero. The delta function is integrated at a strictly interior wall before taking the limit, so its value is the limit from the separated chamber. Combining \eqref{app:frozen-j-hess} with the drift term $-16\partial_x$ and $\partial_xJ=L_--J$ gives
\begin{equation}
 \lim_{t_j\to1}c_{\rm W}-c_{\rm W}^{\rm ind}
   =-24+\frac{16}{J_{\rm fr}\sqrt{W_{\rm fr}(1)}}.
 \label{app:frozen-full-trace}
\end{equation}
The charge vectors and their squared norms agree in the limit as in \eqref{hr:frozen-gradient-check}. Consequently \eqref{app:frozen-full-trace} also gives the difference for $\mathcal L_{\rm W}$. This is an interior limit of the high-rank trace. The AOB trace uses the induced two-dimensional metric throughout.
\subsection{Frequency shifts and optical phases}
\label{app:hm}

The tensor equation \eqref{hr:schr} includes a graviton zero mode and has
Robin endpoint conditions inherited from the original Neumann problem.
To compare its positive frequencies with the Dirichlet theorem of
Hryniv and Mykytyuk~\cite{HrynivMykytyuk}, write
$T=\partial_\sigma-b$ on $H^1(0,1)$ so that
$T^*=-\partial_\sigma-b$ on $H_0^1(0,1)$. The physical operator is $T^*T$,
with kernel spanned by $W^{1/4}$. Its partner $TT^*$ has Dirichlet endpoints
and trivial kernel. On an eigenspace of positive frequency $\kappa$, the
maps $T/\kappa$ and $T^*/\kappa$ are inverse, so the positive labels agree.

Put $p(\sigma)=\int_0^\sigma b(u)^2\,\mathrm du-b(\sigma)$. The partner
potential is the measure
\begin{equation}
 \mathrm dp=(b^2-b'_{\mathrm{reg}})\,\mathrm d\sigma
             -\sum_i a_i\delta_{\sigma_i}.
 \label{app:hm-partner}
\end{equation}
The sign of a wall atom has reversed under the factorization. The
primitive $p$ has bounded variation and lies in $H^\alpha(0,1)$ for
$\alpha<1/2$. Choose $1/3<\alpha<1/2$, and denote by $s_{2n}[f]$ the integral
of $f(\sigma)\sin(2k\sigma)$ over the unit interval, with $k=n\pi$.
Writing $C_{2n}[f]=\int_0^1 f(\sigma)\cos(2k\sigma)\,\mathrm d\sigma$,
Corollary~1.3 of ref.~\cite{HrynivMykytyuk} gives
\[
 \kappa_n-k=s_{2n}[-p+g]
   -s_{2n}[p]\,C_{2n}[(1-2\sigma)p]+O(k^{-3\alpha}),
\]
where
\[
 g(\sigma)=\int_0^\sigma p(u)^2\,\mathrm du
        +\int_0^{1-\sigma}p(\sigma+u)p(u)\,\mathrm du .
\]
Both factors in the Fourier product are $O(k^{-1})$ by bounded
variation, and $3\alpha>1$. The first term in $g$ is Lipschitz
since $p$ is bounded. The second is the autocorrelation of the
zero extension $\widetilde p$ of $p$. It is Lipschitz by the bound
$\|\widetilde p(\cdot+h)-\widetilde p\|_1
 \leq |h|\,\mathrm{Var}(\widetilde p)$.
Since $g(0)=g(1)$, integration by parts and the Riemann--Lebesgue lemma
give $s_{2n}[g]=o(k^{-1})$. Stieltjes integration by parts then yields
\begin{align}
 \kappa_n-k
   &=\frac{1}{2k}\int_0^1[1-\cos(2k\sigma)]\,\mathrm dp+o(k^{-1})
      \nonumber\\
   &=\frac{1}{k}\left[B+\frac12\sum_i a_i\cos(2k\sigma_i)\right]
      +o(k^{-1}),
 \qquad B=\frac12\int_0^1\mathrm dp .
 \label{app:hm-shift}
\end{align}
The regular part of \eqref{app:hm-partner} contributes to $B$, while
each atomic term contributes to both $B$ and the oscillating part.
The total measure gives
$2B=\beta_0-\beta_1+\int_0^1 b^2\,\mathrm d\sigma$, in agreement with
\eqref{hr:characteristic}. This comparison reproduces the frequency
shift at a fixed profile. The bounds \eqref{hr:R} and \eqref{hr:Rn}
control the moduli derivatives of the moving-wall spectrum.

\paragraph{Recovering the optical phases.}
\phantomsection\label{app:phase}

At a fixed regular shape define
$\mathcal A_i=-2a_i|\nabla\sigma_i|^2$ using the physical scalar metric.
The high-level response \eqref{hr:osc} gives the Fourier averages
\begin{equation}
 \lim_{N\to\infty}\frac1N\sum_{n=1}^{N}(c_n-c_{\rm W})
                 e^{-2\pi \mathrm i n\theta}
 =\frac12\sum_i\mathcal A_i
   \left[\mathbf{1}_{\theta=\sigma_i}
         +\mathbf{1}_{\theta=-\sigma_i}\right],
 \qquad \theta\in\mathbb R/\mathbb Z .
 \label{app:phase-fourier}
\end{equation}
The indicators refer to equality modulo one. Each term follows from a
finite geometric sum, and the remainder in \eqref{hr:osc} contributes
$O_K(\log N/N)$ to the average. The full sequence thus determines the
symmetrized weighted distribution of optical positions. The coefficients
of coincident or reflected phases add. For a wall at $\sigma_i=1/2$,
the two indicators coincide. The positivity established using
\eqref{hr:phase-motion} ensures that every wall contributes to an observed
phase.

There is a corresponding fixed-profile measurement from the values of
$m_n$. Applying the same average to $(n\pi)^2D_n$ in \eqref{hr:Rn} gives
$B$ at $\theta=0$ and weights $a_i/4$ for each of the two signed phases
of the $i$th wall at nonzero frequency. At a frequency belonging
to a single wall modulo reflection, the coefficient of
$c_n-c_{\rm W}$ divided by that of $(n\pi)^2D_n$ is
$-4|\nabla\sigma_i|^2$. The factor of two at $\sigma_i=1/2$
cancels in this ratio. Multiplication by $-1/4$ therefore gives
the square of the maximum rate of change of $\sigma_i$ per unit
proper scalar distance. For a shared frequency this gives the
$|a_i|$-weighted mean of the squared rates.

\subsection{The first correction to the smooth count}
\label{app:smooth}

Use the positive-level window in \eqref{mov:count} with $0\le\chi\le1$.
For small $h=h_E$, the difference
$\chi(nh\exp D_n)-\chi(nh)$ is supported at $n\asymp h^{-1}$:
both arguments are in the same constant part of the window outside
this band. Expanding there yields
\[
 \chi(nh\exp D_n)-\chi(nh)=nh\,\chi'(nh)D_n+O_K(n^{-4}).
\]
With $w(u)=\chi'(u)/u$, the expansion \eqref{hr:Rn} consequently gives
\begin{equation}
 N_\chi-\sum_{n\ge1}\chi(nh)
   =\frac{h^2}{\pi^2}\sum_{n\ge1} w(nh)
       \left[B+\frac12\sum_i a_i\cos(2\pi n\sigma_i)\right]
       +O_K(h^2).
 \label{app:smooth-expansion}
\end{equation}
Here the sum of the $O_K(n^{-3})$ spectral remainders is $O_K(h^2)$.
The weights $w(nh)$ have bounded total variation, so summation by parts
keeps each oscillating sum $O_K(1)$ on compact regular separated sets.
The constant term gives $hB\int w/\pi^2$ by Riemann summation.
Euler--Maclaurin adds the term $-1/2$ from the endpoint of the
positive lattice, giving \eqref{mov:subleading}. The strict inequality
\[
 \int_0^\infty w(u)\,\mathrm du
  =\int_0^\infty\frac{\chi(u)-1}{u^2}\,\mathrm du <0
\]
uses the window bound and its constant value near zero.
The differentiated estimate \eqref{mov:count-bounds} controls the
separate observable $\Delta_{\mathcal M}\log N_\chi$.

To compare counts with the same leading spacing, it is useful to
express $B$ in the Wilson-line coordinate $t$ of \eqref{hr:PW}.
Here $W' = \partial_t W$, and the endpoint slopes are $8\eta$ and
$-8\eta$. Substitution into \eqref{hr:characteristic} gives
\begin{align}
 B&=\eta J\big[W(0)^{-3/2}+W(1)^{-3/2}\big]
    +\frac{J}{32}\int_0^1 (W')^2 W^{-5/2}\,\mathrm dt
    \nonumber\\
  &=2\eta+\eta^2\left[\frac32\sum_i t_i(1-t_i)
                  +\frac1{32}\int_0^1(F')^2\,\mathrm dt\right]
     +O(\eta^3).
 \label{app:smooth-B}
\end{align}
Here we take $\eta\to0$ at fixed positions. The expansion uses
$F(0)+F(1)=-\sum_i t_i(1-t_i)$ and $J=1+O(\eta^2)$.
The bounds $|F|\leq4$ and $|F'|\leq8$ on the affine segments
make the Taylor remainder uniform in the positions.
For $t_i=i/17$ and $t_i=i/34$ the coefficients in square brackets are
$339/68$ and $739/136$, respectively. For two such shapes at the same
$\eta$, the dilaton $Y$ in \eqref{hr:Weyl} can be adjusted to make their
$m_{\rm W}$ equal. Since $B$ is independent of $Y$, for each
sufficiently small fixed $\eta>0$ the two values of $B$
differ by $61\eta^2/136+O(\eta^3)$ (second minus first).
With these shapes fixed, take $h_E\to0$ using the same window
function $\chi$. By~\eqref{mov:subleading} the leading count and the
endpoint constant agree, while the counts differ at order $h_E$.

\subsection{Checks of the pole and Weyl responses}
\label{app:typei-numerics}

Figure~\ref{fig:spectral-response} compares AOB at $x=\log 3$ with
Type I$'$ at $r=3$. The AOB value corresponds to the radius of the frozen
configuration in \eqref{hr:frozen}. For the separated Type I$'$ vacuum,
choose the Wilson-line fractions
\begin{equation}
 t_i=0.13+\frac{i}{22}+0.017\sin(\sqrt 2\,i),\qquad i=1,\ldots,16 .
 \label{app:figure-positions}
\end{equation}
The phases in \eqref{hr:osc} use the optical positions $\sigma_i$ in
\eqref{hr:phases}. At this vacuum $\max_i|\sigma_i-t_i|\simeq 0.002785$,
giving a maximum change of about $3.15$ radians in the phase at $n=180$.

To solve \eqref{hr:spectral}, write $W=w_L+\mu(t-t_L)$ on a segment
with endpoints $t_L,t_R$. For $\mu\ne0$ put
$z=-|\nu/\mu|^{2/3}W$ and $\gamma=(\partial_t z)/\nu$.
The two Airy solutions have the state matrix
\begin{equation}
 U(z)=
 \begin{pmatrix}
  \operatorname{Ai}(z)&\operatorname{Bi}(z)\\
  \gamma\operatorname{Ai}'(z)&\gamma\operatorname{Bi}'(z)
 \end{pmatrix}.
\end{equation}
Thus the state $(\psi,\partial_t\psi/\nu)$ advances by
$U(z_R)U(z_L)^{-1}$. On the zero-slope segment it advances by
\begin{equation}
 \begin{pmatrix}
 \cos\varphi&\sin\varphi/\sqrt{w_L}\\
 -\sqrt{w_L}\sin\varphi&\cos\varphi
 \end{pmatrix},\qquad
 \varphi=\nu\sqrt{w_L}(t_R-t_L).
\end{equation}
The state is continuous across every D8. Starting from $(1,0)$, the pole
condition is that the second entry at $t=1$ vanish. We label its positive
roots by the continuous Pr\"ufer angle
$\theta=\arg(\psi-\mathrm i\,\partial_t\psi/(\nu\sqrt W))$ with
$\theta(0)=0$. On every segment
$\partial_t\theta=\nu\sqrt W-(W'/4W)\sin(2\theta)$.
At the $n$th root $\theta(1)=n\pi$, giving the bracket
\begin{equation}
 |\nu_n J-n\pi|\leq \frac14\sum_{j=0}^{16}
 \left|\log\frac{W(t_{j+1})}{W(t_j)}\right| ,
 \qquad t_0=0,\quad t_{17}=1 .
\end{equation}
For the two profiles in figure~\ref{fig:spectral-response}, the
right-hand side is less than $0.056$ in AOB and $0.036$ in
Type~I$'$, so adjacent brackets are disjoint.

In the derivative calculation the transfer matrices are composed as
functions of $\kappa=J\nu$ and the parameters $\xi=(x,t_1,\ldots,t_{16})$.
Let $\mathfrak F(\kappa,\xi)$ be their final second entry. At a simple
zero, differentiation in any one coordinate $u$ of $\xi$ gives
\begin{align}
 \kappa_{n,u}&=-\frac{\mathfrak F_u}{\mathfrak F_\kappa},&
 \kappa_{n,uu}
 &=-\frac{\mathfrak F_{uu}+2\mathfrak F_{\kappa u}\kappa_{n,u}
       +\mathfrak F_{\kappa\kappa}\kappa_{n,u}^2}{\mathfrak F_\kappa}.
 \label{app:airy-implicit}
\end{align}
The derivatives act on the segment lengths and endpoint weights as
well as on the Airy functions. Since $D_n=\log(\kappa_n/(n\pi))$ is
independent of $Y$, the plotted trace is
\begin{equation}
 \Delta_{\mathcal M}D_n
 =\partial_x^2D_n-16\partial_xD_n+8r^2\sum_i\partial_{t_i}^2D_n
 =c_n-c_{\rm W}.
\end{equation}
A separate root solve at displaced configurations followed by
fourth-order centered differences with step $2.6\times10^{-4}$ gives
a maximum absolute discrepancy below $9.7\times10^{-4}$ over $1\leq n\leq180$.
The leading optical expression in \eqref{hr:osc} differs from the computed
trace by at most $1.4\times10^{-3}$ for $91\leq n\leq180$.
The cumulative mean and root mean square at $N=180$ are $-0.02105$
and $2.81093$, respectively. On the AOB side, differentiation of
the Bessel determinant \eqref{eq:characteristic} at $n=1,3,17,31$
agrees with the transfer result for $\partial_x^2D_n$ to
$1.9\times10^{-12}$.

The same Type I$'$ traces can be checked with the original Neumann
form in the orthonormal cosine basis on $[0,1]$. Its stiffness matrix
is diagonal and its mass matrix $\mathsf B$ is multiplication by $W$
projected into this basis. All matrix entries follow from
$\widehat F_0=0$ and
\begin{equation}
 \widehat F_j=\int_0^1 F(t)\cos(j\pi t)\,\mathrm dt
 =\frac{\sum_i\cos(j\pi t_i)-8[1+(-1)^j]}{(j\pi)^2}
 \quad (j>0).
\end{equation}
Let $E_n=\nu_n^2$ and $u_n$ be the generalized eigenvalues and
$\mathsf B$-orthonormal eigenvectors of the truncated problem. Projecting
the differentiated equation onto $u_m$ gives
$u_m^\top\mathsf B\partial_u u_n
=E_n u_m^\top(\partial_u\mathsf B)u_n/(E_m-E_n)$ for $m\ne n$.
For $m=n$ the derivative of the normalization gives
$-u_n^\top(\partial_u\mathsf B)u_n/2$.
Differentiating $\partial_u\log\nu_n=-u_n^\top(\partial_u\mathsf B)u_n/2$
and taking the scalar trace gives
\begin{equation}
 c_n=-8-\tfrac12 u_n^\top(\Delta_{\mathcal M}\mathsf B)u_n
     +\tfrac12|\mathcal B_{nn}|^2
     -E_n\sum_{m\ne n}\frac{|\mathcal B_{mn}|^2}{E_m-E_n},
 \qquad
 \mathcal B_{mn}=u_m^\top(\nabla\mathsf B)u_n .
 \label{app:galerkin-trace}
\end{equation}
The norms in \eqref{app:galerkin-trace} use \eqref{hr:metric},
and the intermediate-mode sum includes the zero mode. Subtracting
the Weyl trace \eqref{hr:weyl-exact} gives the quantity in the
figure. With largest cosine index 1536, the maximum absolute
discrepancies across the 180 levels are below $5.8\times10^{-12}$
for $D_n$ and $7.7\times10^{-9}$ for its trace.

For the Weyl check in figure~\ref{fig:weyl-shape} one can evaluate
$J$ directly by summing the affine-segment integrals. The contribution
from a segment with endpoint weights $w_L,w_R$ is
$2(t_R-t_L)(w_L+\sqrt{w_Lw_R}+w_R)/(3(\sqrt{w_L}+\sqrt{w_R}))$,
which also covers $w_L=w_R$. Independently one can differentiate under
the integral on each open segment. In $J_{t_it_i}$ the term
$\partial_{t_i}^2W=\eta[1-\delta(t-t_i)]$ contributes
$-\eta/(2\sqrt{W(t_i)})$ in addition to the regular integral.
Quadrature gives the derivatives of $J$. Including the radial
drift $\Delta_{\mathcal M}(x/2)=-8$ in the trace of
$x/2-\log J$ gives $c_{\rm W}=-8-\Delta_{\mathcal M}\log J$.
This agrees with~\eqref{hr:weyl-exact} to within $9\times10^{-12}$
at the sampled points in figure~\ref{fig:weyl-shape}.

For the equal-$J$ comparison in section~\ref{sec:discussion}, we
evaluate the segment integrals with $W_j=W(t_j)$ obtained from
\[
 W_0=1-r^{-2}+\frac{\eta}{2}\sum_i(1-t_i)^2,\qquad
 W_{j+1}=W_j+\eta(8-j)(t_{j+1}-t_j),\qquad 0\leq j\leq16.
\]
Evaluating $J_2(u)-J_1$ separately at $u=0.79217$ and $0.79218$
gives the opposite signs quoted there. Evaluating the same
recursion and~\eqref{hr:weyl-exact} by interval arithmetic with
$u\in[0.79217,0.79218]$ gives
$-0.11653<\mathcal L_{\rm W}^{(2)}<-0.11438$ throughout the bracket.

\paragraph{Sign reversal at fixed optical length.}
At fixed $r$ and $Y$, keeping $J$ constant preserves both the Weyl
spacing and the norm of its scalar charge. By~\eqref{hr:weyl-exact},
the only term in $\mathcal L_{\rm W}$ that varies at fixed $J$ is
$\mathcal S/J$. We show that varying $\mathcal S$ can take
$\mathcal L_{\rm W}$ through zero with all sixteen branes separated.

Consider the family $t_i=1-(17-i)d$ of figure~\ref{fig:weyl-shape}.
As $d\downarrow0$, the weight tends to $1+\delta(2t-1)$ with
$\delta=r^{-2}=4\eta$. Taking the limit from the separated chamber gives
\[
 J\longrightarrow
 \frac{(1+\delta)^{3/2}-(1-\delta)^{3/2}}{3\delta},
 \qquad
 \mathcal S\longrightarrow
 \frac{1}{\sqrt{1-\delta}}+\frac{17}{\sqrt{1+\delta}} .
\]
The limiting $\mathcal L_{\rm W}$ tends to $+\infty$ as $r\downarrow1$
and to $-48/7$ as $r\to\infty$. Choose a compact interval
$[r_-,r_+]\subset(1,\infty)$ on which this limiting response has
opposite signs at the two ends. For all sufficiently small $d>0$
the signs persist, so $\mathcal L_{\rm W}$ vanishes at some
$r_*\in(r_-,r_+)$.

To vary $\mathcal S$ independently of $J$ at this zero, differentiate
with respect to each $t_i$ at fixed $r$ and fixed other positions
before taking the limit. Writing $\partial_i=\partial_{t_i}$,
we obtain from~\eqref{hr:profile} and~\eqref{hr:weyl-aux}
\[
 \partial_i J=\frac{\eta}{2}\int_{t_i}^1
 \bigl(W(t)^{-1/2}-L_-\bigr)\,\mathrm dt<0
\]
for sufficiently small $d>0$. Indeed, on $[t_1,1]$ we have
$t\geq1-16d$ and $\sum_i(t-t_i)_+\leq\sum_i(1-t_i)=136d$.
Equation~\eqref{hr:profile} then gives $F(t)\geq4-264d$, so $W>1$
on this interval for small $d$. Convexity of $w^{-1/2}$ and the unit
mean of $W$ give $L_-\geq1$. At the nodes, differentiating $W_j=W(t_j)$ also moves
the evaluation point when $j=i$. The recursion above gives
\[
 \partial_i W_j=\eta\bigl[t_i-1+\mathbf 1_{j\geq i}
                       +(8-i)\delta_{ij}\bigr],\qquad 0\leq j\leq17 .
\]
As $d\downarrow0$, the $18-i$ nodes with $j\geq i$ approach the
right endpoint, where the limiting weight is $1+4\eta$. The indicator
and the diagonal term thus contribute a combined factor
$(18-i)+(8-i)=2(13-i)$, giving
\[
 \partial_i\mathcal S
 =-\frac12\sum_{j=0}^{17} W_j^{-3/2}\partial_i W_j
 \longrightarrow -\frac{\eta(13-i)}{(1+4\eta)^{3/2}} .
\]
The limits are uniform on the chosen radius interval since
$W\geq1-r_-^{-2}>0$. Hence for sufficiently small positive $d$,
$\partial_1\mathcal S<0<\partial_{16}\mathcal S$ whereas
$\partial_1 J$ and $\partial_{16}J$ are both negative. The Jacobian
of $(J,\mathcal S)$ with respect to $(t_1,t_{16})$ is therefore nonzero.

At fixed $r_*,Y$ and fixed $t_2,\ldots,t_{15}$, the inverse function
theorem makes $J,\mathcal S$ local coordinates near the zero. Holding
$J$ fixed and varying $\mathcal S$ in either direction gives the two
signs of $\mathcal L_{\rm W}$. The common $Y$ dependence
in~\eqref{hr:Weyl} preserves the matching along the two running rays.

More generally, for each fixed $r>1$ the same Jacobian is nonzero
for sufficiently small $d>0$ on the family above. The segment
integrals make $J$ and $\mathcal S$ real analytic in the connected
ordered chamber. The Jacobian is therefore nonzero on an open dense
set, where $\mathcal L_{\rm W}$ can vary locally at fixed spacing
and scalar-charge norm.

\subsection{Fixed torus momenta on a product geometry}
\label{app:torus}

Wrap the D8-branes on a rectangular torus obtained by compactifying
$1\leq q\leq6$ flat worldvolume directions of the nine-dimensional
solution. The background and the matching conditions are independent
of the torus coordinates. An external tensor with both indices in
the $d=9-q$ uncompactified dimensions separates into an interval
profile and a torus Fourier mode. In nine-dimensional Einstein units
the squared mass is $m_n^2+p_{\boldsymbol\ell}^2$, with
$p_{\boldsymbol\ell}^2=\sum_{a=1}^q\ell_a^2/R_a^2$,
$\boldsymbol\ell\in\mathbb Z^q$ and torus radii $R_a$.
The corresponding $d$-dimensional Einstein mass is
$M_{n,\boldsymbol\ell}=C_T\sqrt{m_n^2+p_{\boldsymbol\ell}^2}$, where
$C_T\propto (\prod_a R_a)^{-1/(d-2)}$. The same product separation of
longitudinal and transverse eigenvalues occurs for the scalar
semitransparent piston of ref.~\cite{MoralesKirsten2010}.

Define $M^{(0)}_{n,\boldsymbol\ell}$ by using the Weyl value $n m_{\rm W}$
for the interval mass in the same channel. To measure a response in the
original scalar variables, hold $R_a$ and the labels $(n,\boldsymbol\ell)$
fixed and use the metric \eqref{hr:metric}. The common conversion $C_T$
cancels, giving
\begin{equation}
 \log\frac{M_{n,\boldsymbol\ell}}{M^{(0)}_{n,\boldsymbol\ell}}
 =\frac12\log\bigl[1+w(e^{2D_n}-1)\bigr],
 \qquad
 w=\frac{n^2m_{\rm W}^2}{n^2m_{\rm W}^2+p_{\boldsymbol\ell}^2}.
 \label{app:torus-distortion}
\end{equation}
On compact sets of regular shapes, $\nabla w=2w(1-w)\nabla\log m_{\rm W}$
and the Hessian of $w$ is $O_K(w)$, uniformly in $\boldsymbol\ell$.
Equation~\eqref{hr:Rn} gives $D_n=O_K(n^{-2})$,
$\nabla D_n=O_K(n^{-1})$ and $\nabla^2D_n=O_K(1)$.
Taylor expansion of \eqref{app:torus-distortion} starts with $wD_n$.
Two derivatives of the quadratic remainder cost at most
$O_K(w/n^2)$, through $D_n\nabla^2D_n$ or $|\nabla D_n|^2$.
Tracing the leading product, the derivative terms involving $w$
give $O_K(w/n)$, so \eqref{hr:osc} implies
\begin{equation}
 \Delta_{\mathcal M}\log\frac{M_{n,\boldsymbol\ell}}
                              {M^{(0)}_{n,\boldsymbol\ell}}
 =-2w\sum_i a_i|\nabla\sigma_i|^2\cos(2\pi n\sigma_i)+O_K(w/n).
 \label{eq:esc-torus-phase}
\end{equation}
If the ratio $p_{\boldsymbol\ell}/(n m_{\rm W})$ tends to a finite
$z$, the coefficient tends to $1/(1+z^2)$. A tensor wave with comparable
longitudinal and transverse momenta thus retains a finite fraction of
the interval response. For momenta increasingly parallel to the D8
worldvolume, $z\to\infty$ and the response is suppressed.
This calculation concerns the original eighteen-dimensional scalar trace
within a single separated channel. A physical high-frequency window
requires the combined momentum to remain below the local microscopic
thresholds.

\section{The universal Ho\v{r}ava--Witten tensor tower}
\label{app:hw}

Consider a four-dimensional observer measuring the spin-two tower of a
Ho\v{r}ava--Witten interval. An M5-brane wrapped on a holomorphic curve
in the Calabi--Yau threefold fills the four external dimensions and
acts as an interior source for the interval graviton~\cite{HoravaWitten1996,Lukas,BrandleLukas}.
Place it at the midpoint of a reflection-symmetric background.
Moving the two boundary volumes in opposite directions leaves every
mass stationary to first order. We will see that the second derivative
along this same displacement separates the even and odd modes.
At suitable regular shapes the two sequences have opposite signs of
$\Delta_{\rm U}m_n/m_n$ at high level.

We work in the two-derivative universal sector with $h^{1,1}=1$,
at fixed source charges in each model. Masses are in four-dimensional
Einstein--Planck units. The trace $\Delta_{\rm U}$ includes the axions
of the retained chiral multiplets, giving four real scalars with
boundary sources alone and six with a mobile M5. We hold the complex
structure, boundary bundle fields and internal deformations of the
wrapped curve fixed~\cite{BrandleLukas,PaccettiBundle}. We use
$c[m]$, $G[m]$ and $\mathcal L[m]$ of section~\ref{sec:intro}
with this scalar metric.

\subsection{Boundary sources and the universal scalar trace}
\label{app:hw-no-m5}

First consider the interval with sources only at the two boundaries.
The five-dimensional Einstein metric and Calabi--Yau volume
$\mathcal V$ are~\cite[eq.~(4.2)]{Lukas}
\begin{equation}
 \mathrm ds_5^2=\mathfrak a(y)^2\eta_{\mu\nu}\,\mathrm dX^\mu\mathrm dX^\nu+
            \mathfrak b(y)^2\,\mathrm dy^2,\qquad
 \mathfrak a=a_0H^{1/2},\quad \mathfrak b=b_0H^2,\quad
 \mathcal V=b_0H^3 .
 \label{hw:background}
\end{equation}
Here $a_0,b_0>0$. Orient $y$ from the smaller boundary volume $V$
to the larger one $U$. The positive affine function $H$ has a
constant slope fixed by the flux.

The relative transverse-traceless (TT) perturbation obeys Neumann
conditions by the tension cancellation of appendix~\ref{app:tt}.
In the conformal coordinate $\mathrm du=(\mathfrak b/\mathfrak a)\,\mathrm dy$
the Sturm--Liouville coefficient and weight are both $\mathfrak a^3$.
The conformal length $L_u$ and the Einstein--Hilbert coefficient
$I_4=\int\mathfrak a^3\,\mathrm du$ involve the integrals of
$H^{3/2}$ and $H^3$ over $y$, respectively. Up to constants independent
of the moduli,
\begin{equation}
 L_u\propto\frac{b_0^{1/6}}{a_0}(U^{5/6}-V^{5/6}),\qquad
 I_4\propto a_0^2 b_0^{-1/3}(U^{4/3}-V^{4/3}).
 \label{hw:planck}
\end{equation}
Let $\kappa_n$ be the positive frequency in $s=u/L_u\in[0,1]$.
Converting the coordinate mass $\kappa_n/L_u$ to Planck units
multiplies it by $I_4^{-1/2}$. Thus
\begin{equation}
 m_n\propto\frac{\kappa_n}
 {(U^{5/6}-V^{5/6})(U^{4/3}-V^{4/3})^{1/2}},\qquad
 D_n=\log\frac{m_n}{n m_{\rm W}}=\log\frac{\kappa_n}{n\pi}.
 \label{hw:mass-no-m5}
\end{equation}
The Weyl spacing $m_{\rm W}$ has the same prefactor multiplying
$\pi$. For the Bessel description of these tensor modes see
ref.~\cite[eqs.~(2.21)--(2.23)]{GregoryLeksonoMistry2009}, and for the
KK scales see ref.~\cite[section~4]{Im}.

Let $\bar v=(U+V)/2$, $d=(U-V)/2$ and $q=d/\bar v$. Since $u$ is
affine in $H^{5/2}$, the weight in $s$ is proportional to
$[1+\epsilon(s-1/2)]^{3/5}$ with
\begin{equation}
 \epsilon=2\frac{U^{5/6}-V^{5/6}}{U^{5/6}+V^{5/6}}
          =\frac53q+O(q^3).
\end{equation}
By~\eqref{hr:partner} the Dirichlet partner has potential
$39\epsilon^2/\{100[1+\epsilon(s-1/2)]^2\}$. At fixed $n$ its
eigenvalue is analytic near $\epsilon=0$ by simplicity, and even
by reflection. The potential is constant through second order,
giving $\kappa_n^2=k^2+39\epsilon^2/100+O_n(\epsilon^4)$ for $k=n\pi$.
Hence
\begin{equation}
 D_n=\frac{13}{24k^2}q^2+O_n(q^4).
 \label{hw:distortion-no-m5}
\end{equation}
At fixed regular shape the large-$n$ estimate of
appendix~\ref{app:C2} applies with Bessel order $4/5$ in the
Dirichlet problem. The endpoint phase difference is $\kappa_n$,
so $D_n$ and its first two shape derivatives are $O(n^{-2})$
on compact subsets of $0<q<1$.

To take the trace, use $U,V$ as the real parts of two chiral fields.
Their K\"ahler potential is $K=-3\log(U^{4/3}-V^{4/3})$ up to a
constant~\cite[eq.~(5.17)]{Paccetti}. For $N$ chiral fields write
$\mathsf H_{ij}=\partial_i\partial_jK$ in affine real coordinates,
with the same linear transformation on the axions. Since
$K_{i\bar j}=\mathsf H_{ij}/4$, the real metric is
$g_{\rm U}=\tfrac12\operatorname{diag}(\mathsf H,\mathsf H)$.
Both blocks contribute to $\sqrt{\det g_{\rm U}}=2^{-N}\det\mathsf H$.
The symmetry of the third derivatives of $K$ gives
$\partial_i[(\det\mathsf H)(\mathsf H^{-1})^{ij}]=0$.
The full operators on an axion-independent function $f$ therefore read
\begin{equation}
 \Delta_{\rm U} f=2(\mathsf H^{-1})^{ij}\partial_i\partial_j f,\qquad
 |\nabla_{\rm U}f|^2=2(\mathsf H^{-1})^{ij}\partial_i f\,\partial_j f.
 \label{hw:trace}
\end{equation}
Freezing the axions before forming the Laplacian would instead give
a volume density proportional to $\sqrt{\det\mathsf H}$.

At weak warping, the common mass prefactor in~\eqref{hw:mass-no-m5}
and the level shift in~\eqref{hw:distortion-no-m5} give
\begin{align}
 K&=K_0-\log\bar v-3\log d+\frac{q^2}{9}+O(q^4),\\
 \log m_n&=f_{n,0}-\frac32\log d+g_nq^2+O_n(q^4),\qquad
 g_n=-\frac1{72}+\frac{13}{24k^2}.
\end{align}
In the trace, $(\mathsf H^{-1})^{dd}=\bar v^2(q^2/3-2q^4/81+O(q^6))$
multiplies the $d^{-2}$ Hessian of $-\tfrac32\log d$.
Keeping both terms gives $c_n=1+[(40/3)g_n-2/27]q^2+O_n(q^4)$ and
$G_n=3/2+[-4g_n-1/9]q^2+O_n(q^4)$. Thus
\begin{align}
 c_n &=1+\left(-\frac7{27}+\frac{65}{9k^2}\right)q^2+O_n(q^4),\\
 \mathcal L_n &=\frac52+\left(-\frac{17}{54}+\frac{91}{18k^2}\right)q^2
                       +O_n(q^4).
 \label{hw:lap-no-m5}
\end{align}
At the same background the Weyl responses omit the $k^{-2}$ terms.
Each pole lies above $n m_{\rm W}$ and both of its responses exceed
their Weyl values to this order. Relative to the flat limits $1$ and
$5/2$, the common negative correction dominates for $n\geq2$.
Only the first pole has a positive net correction to both responses.

\subsection{A mobile bulk M5-brane}
\label{app:hw-m5}

Now place a wrapped M5 at $z\in(0,1)$ in the orbifold coordinate
$\xi=y/L_y$, where $0\leq y\leq L_y$. The metric retains the
form~\eqref{hw:background} with $H$ positive, continuous and affine
on each side. In the charge convention of
ref.~\cite[eqs.~(3.8)--(3.10) and (5.3)--(5.4)]{BrandleLukas},
the jump from left to right is
\begin{equation}
 [\partial_\xi H]_z=-\frac23q_5,\qquad q_5=L_y\alpha_5>0 .
 \label{hw:jump}
\end{equation}
The TT derivative coefficient $\mathfrak a^4/\mathfrak b=a_0^4/b_0$
is constant, while $\mathfrak a^2\mathfrak b\propto H^3$ weights
the mass term. The induced metric and tensor flux are continuous
at the brane by the matching argument of appendix~\ref{app:tt}.
Absorbing constants into the frequency gives
\begin{equation}
 -\partial_\xi^2\psi_n=\nu_n^2 H^3\psi_n,\qquad
 \partial_\xi\psi_n(0)=\partial_\xi\psi_n(1)=0,\qquad
 [\psi_n]_z=[\partial_\xi\psi_n]_z=0 .
 \label{hw:m5-wave}
\end{equation}
The zero mode is constant. We follow each positive pole at fixed
$n\geq1$ as the brane and the profile vary.

The phase accumulated up to the brane depends on its optical position
$\sigma_5=s_5(z)$, where
\[
 J_5=\int_0^1 H^{3/2}\,\mathrm d\xi,\qquad
 s_5(\xi)=J_5^{-1}\int_0^\xi H^{3/2}\,\mathrm d\xi' .
\]
The field $H^{3/4}\psi_n$ obeys~\eqref{hr:schr} with
$\kappa_n=J_5\nu_n$, $b=\partial_{s_5}\log H^{3/4}$ and a single
point interaction of strength
\begin{equation}
 a_5=[b]_{s_5=\sigma_5}
        =\frac34J_5[\partial_\xi H]_z H(z)^{-5/2}<0 .
 \label{hw:optical-atom}
\end{equation}
On a compact regular set $\mathcal K$ with the M5 separated from
both ends, the smooth potential on each segment and its derivatives
are bounded after mapping the segment to a fixed interval. The
transfer estimate~\eqref{hr:R}--\eqref{hr:Rn} thus gives
\begin{equation}
 D_n=\frac{B_5+(a_5/2)\cos(2k\sigma_5)}{k^2}+R_n,\qquad
 \partial_\phi^\beta R_n=O_{\mathcal K}(k^{|\beta|-3}),\quad |\beta|\leq2 .
 \label{hw:m5-root}
\end{equation}
Here $\phi$ denotes regular universal coordinates and
$2B_5=b(0)-b(1)+\int_0^1 b^2\,\mathrm ds_5$ as
in~\eqref{hr:characteristic}. For general single-brane profiles,
two derivatives of the phase give
\begin{equation}
 c_n-c_{\rm W}=\Delta_{\rm U}D_n
   =-2a_5 |\nabla_{\rm U}\sigma_5|^2\cos(2k\sigma_5)
     +O_{\mathcal K}(n^{-1}).
 \label{hw:m5-osc}
\end{equation}
Since $\nabla_{\rm U}D_n=O_{\mathcal K}(n^{-1})$,
$\mathcal L_n-\mathcal L_{\rm W}$ has the same leading term.

\paragraph{Equal boundary charges.}
To compute the amplitude at finite warping, take each boundary
charge to be $-\alpha_5/2$ in the convention of~\eqref{hw:jump}.
The two slopes in $\xi$ are then $q_5/3$ and $-q_5/3$.
The volumes $(v_0,v_5,v_\pi)$ at the left boundary, M5 and right
boundary remain independent, with $0<v_0,v_\pi<v_5$.
In the chiral coordinates of ref.~\cite[eqs.~(2.27)--(2.32)]{PaccettiBundle},
the segment fluxes obey $\alpha_0<0$ and $\alpha_1=-\alpha_0$,
and
\[
 S_5=S_0-\alpha_0 Z,\qquad S_\pi=S_5-\alpha_1(T-Z),\qquad
 v_i=\operatorname{Re}S_i .
\]
Here $\operatorname{Re}Z$ and $\operatorname{Re}T$ measure the
five-dimensional proper length of the first segment and of the
whole interval. Their ratio is $(v_5-v_0)/(2v_5-v_0-v_\pi)$.
The optical fraction uses a different power of the volumes.

With $p=5/6$ and $\gamma=(-1,2,-1)$ in the order $(0,5,\pi)$,
the K\"ahler potential of ref.~\cite[eq.~(5.29)]{Paccetti} takes the form
\begin{equation}
 F=\sum_i \gamma_i v_i^{4/3},\qquad Q=\sum_i \gamma_i v_i^p,\qquad
 K=-3\log F+\mathrm{const}.
 \label{hw:m5-kahler}
\end{equation}
Adding the two segment integrals in~\eqref{hw:planck} gives
$L_u\propto b_0^{1/6}Q/a_0$ and $I_4\propto a_0^2b_0^{-1/3}F$.
The same integrals and~\eqref{hw:optical-atom} give
\begin{equation}
 m_{\rm W}\propto (Q\sqrt F)^{-1},\qquad
 \sigma_5=\frac{v_5^p-v_0^p}{Q},\qquad
 a_5=-\frac{3Q}{5v_5^p}.
 \label{hw:m5-match}
\end{equation}

Write $\theta_i=\gamma_i v_i^{4/3}/F$ and
$\varphi_i=\gamma_i v_i^p/Q$. In the affine coordinates $v_i$,
\begin{equation}
 \mathsf H_{ij}=\frac{16\theta_i\theta_j-4\theta_i\delta_{ij}}{3v_i v_j},
 \qquad
 (\mathsf H^{-1})^{ij}=v_i v_j\left(1-\frac{3}{4\theta_i}\delta_{ij}\right).
 \label{hw:m5-inverse}
\end{equation}
The diagonal part of $\mathsf H$ has one negative eigenvalue.
The positive rank-one update multiplies its determinant by
$1-4\sum_i\theta_i=-3$, so $\mathsf H$ is positive definite.
For $f_{\rm W}=\log m_{\rm W}$ we have
$v_i\partial_i f_{\rm W}=-p\varphi_i-2\theta_i/3$ (no sum) and
$\sum_{ij}v_i v_j\partial_i\partial_j f_{\rm W}=3/2$ by homogeneity.
Contracting with~\eqref{hw:trace} gives
\begin{align}
 c_{\rm W}
   &=\frac83-\frac5{24}\sum_i\frac{\varphi_i}{\theta_i}
             -\frac{25}{24}\sum_i\frac{\varphi_i^2}{\theta_i},
 \label{hw:weyl-trace}\\
 G_{\rm W}
   &=\frac{13}{6}-\frac{25}{24}\sum_i\frac{\varphi_i^2}{\theta_i}.
 \label{hw:weyl-charge}
\end{align}
Only now set $v_0=v_\pi=v$ and write $v_5=(1+\delta)v$. For small
positive $\delta$,
\begin{equation}
 c_{\rm W}=1-\frac{\delta}{12}-\frac{7\delta^2}{144}+O(\delta^3),
 \qquad
 \mathcal L_{\rm W}=\frac52-\frac{\delta}{12}-\frac{\delta^2}{16}+O(\delta^3).
 \label{hw:m5-weyl-weak}
\end{equation}
The trace changes linearly, while the charge deficit starts at
$3/2-G_{\rm W}=\delta^2/72+O(\delta^3)$.
We derive the finite-warping bound in appendix~\ref{app:hw-bounds}.

\paragraph{Response at a reflection-symmetric vacuum.}
For any $v_0=v_\pi=v$ we have $z=\sigma_5=1/2$. Under
$(v_0,v_\pi)=(v+\rho,v-\rho)$ at fixed $v_5$, reflection sends
$\rho$ to $-\rho$. Simplicity of each pole implies
$\partial_\rho m_n|_{\rho=0}=0$ at every level. The optical position
transforms as $\sigma_5\mapsto1-\sigma_5$, and~\eqref{hw:m5-match}
gives
\[
 (\partial_{v_0},\partial_{v_5},\partial_{v_\pi})\sigma_5
 =\frac{pv^{p-1}}{2Q}(-1,0,1).
\]
The common scaling direction drops out of~\eqref{hw:m5-inverse}
because $\sigma_5$ has degree zero. The two boundary terms give
$|\nabla_{\rm U}\sigma_5|^2=3p^2Fv^{1/3}/(4Q^2)$. Hence
\begin{equation}
 \boxed{\displaystyle
 \Delta_{\rm U}D_n=A_5(-1)^n+O_{\mathcal K}(n^{-1}),\qquad
 A_5=\frac{5Fv^{1/3}}{8Qv_5^{5/6}}>0
 \quad (v_0=v_\pi=v).}
 \label{hw:parity}
\end{equation}
The coefficient $A_5$ is exact at finite warping. The leading
oscillation comes entirely from the antisymmetric volume displacement.
Restricting the family to equal boundary volumes before differentiating
would remove this direction. In fact $\sin(2k\sigma_5)=0$ here,
so~\eqref{hw:m5-root} improves the charge convergence to
$\nabla_{\rm U}D_n=O_{\mathcal K}(n^{-2})$.

The splitting can reverse the sign of the normalized mass Laplacian
within a single tower. For example, setting $v_5/v=(19/10)^6$ in
\eqref{hw:weyl-trace}--\eqref{hw:weyl-charge} and~\eqref{hw:parity}
gives $\mathcal L_{\rm W}\simeq0.03080$ and $A_5\simeq0.17935$.
Consequently
\[
 \lim_{j\to\infty}\mathcal L_{2j}\simeq+0.21015,\qquad
 \lim_{j\to\infty}\mathcal L_{2j-1}\simeq-0.14855 .
\]
Along both sequences $m_n/n\to m_{\rm W}$ and the scalar charges
converge to the same vector. The full mass Laplacian distinguishes
the two reflection parities through the motion of the brane.

\subsection{Finite levels and the weak-warping limit}
\label{app:hw-checks}

\paragraph{Matching at finite level.}
We check~\eqref{hw:parity} by differentiating the exact spectral
condition in all three volumes before imposing $v_0=v_\pi$.
For a trial frequency $\kappa$ set $T_i=\kappa v_i^p/Q$.
On either segment the local argument
$\tau=\kappa\mathcal V(\xi)^p/Q$ is proportional to $H^{5/2}$.
Equation~\eqref{hw:m5-wave} becomes
$y''+3y'/(5\tau)+y=0$, with primes denoting $\tau$ derivatives.
A solution obeying the Neumann condition at endpoint $i\in\{0,\pi\}$ is
\begin{equation}
 y_i(\tau)=\tau^{1/5}
   \left[J_{1/5}(\tau)J_{4/5}(T_i)+J_{-1/5}(\tau)J_{-4/5}(T_i)\right].
\end{equation}
At the M5 the two values of $\mathrm d\tau/\mathrm d\xi$ have equal
magnitudes and opposite signs. Continuity of the mode and its flux gives
\begin{equation}
 P(\kappa,v)=y_0(T_5)y_\pi'(T_5)+y_0'(T_5)y_\pi(T_5)=0 .
 \label{hw:bessel-matching}
\end{equation}
The determinant also covers a node at the wall. At equal boundary
volumes it factors as $2y_0(T_5)y_0'(T_5)$.
The even modes obey Neumann conditions at the midpoint, so their
restriction to either half reproduces the problem of
appendix~\ref{app:hw-no-m5} with $(U,V)=(v_5,v)$.
In particular $D_{2j}$ on the symmetric family equals $D_j$ of the
boundary-only problem. The odd modes vanish at the midpoint.

To retain displacements away from this family, use the unfactored
$P$ in~\eqref{hw:bessel-matching}. For each simple positive root,
subscripts $i$ denoting derivatives with respect to $v_i$ give
\begin{equation}
 \kappa_i=-\frac{P_i}{P_\kappa},\qquad
 \kappa_{ii}=-\frac{P_{ii}+2P_{\kappa i}\kappa_i+P_{\kappa\kappa}\kappa_i^2}{P_\kappa},
 \qquad
 (D_n)_{ii}=\frac{\kappa_{ii}}{\kappa_n}-\frac{\kappa_i^2}{\kappa_n^2}.
 \label{hw:implicit}
\end{equation}
Homogeneity gives $\sum_{ij}v_iv_j(D_n)_{ij}=0$, so the full trace
reduces to $-\tfrac32\sum_i v_i^2(D_n)_{ii}/\theta_i$. At
$(v_0,v_5,v_\pi)=(1,1.2,1)$ we find
\begin{equation}
 \begin{array}{@{}c@{\qquad}r@{\qquad}r@{}}
 n & \kappa_n & \Delta_{\rm U}D_n\\ \hline
 63 & 197.921282939727 & -0.900424687929\\
 64 & 201.062019554441 & \phantom{-}0.900461296379
 \end{array}
 \label{hw:numeric}
\end{equation}
At this shape $A_5=0.900455259757$ to the precision shown.
Solving the matching problem in the $J,Y$ basis and contracting
the full three-volume Hessian reproduces~\eqref{hw:numeric}.
For the stronger warping $v_5/v=(19/10)^6$, the same implicit
derivatives of the masses give $\mathcal L_{1023}\simeq-0.14714$
and $\mathcal L_{1024}\simeq+0.21153$, confirming the sign
difference at finite level.

\paragraph{Weak warping at fixed level.}
We next ask how the response behaves as the distortion itself
vanishes. Use the orbifold averages $\bar{\mathcal V}=\int_0^1
\mathcal V\,\mathrm d\xi$ and $R=\int_0^1\mathfrak b\,\mathrm d\xi$
of ref.~\cite{BrandleLukas}. At fixed charges and fixed $n$, expand
in $R/\bar{\mathcal V}$ at an interior position $z$. Write
$H=H_0+\delta H$ with $H_0=\bar{\mathcal V}/R$.
Varying the weight $H^3$ in~\eqref{hw:m5-wave} against the flat
Neumann mode and subtracting the variation of the spacing removes
the mean of $\delta H$. This gives
\[
 D_n=-\frac{3}{2H_0}\int_0^1\delta H\cos(2k\xi)\,\mathrm d\xi
       +O_n((R/\bar{\mathcal V})^2).
\]
Two integrations by parts give
$4k^2\int_0^1\delta H\cos(2k\xi)\,\mathrm d\xi
=[\partial_\xi H]_z[1-\cos(2kz)]$.
Using~\eqref{hw:jump} we obtain
\begin{equation}
 D_n=\frac{\epsilon_5}{4k^2}\,[1-\cos(2kz)]
          +O_n(\epsilon_5^2),\qquad
 \epsilon_5=\frac{q_5R}{\bar{\mathcal V}} .
 \label{hw:m5-weak-fixed}
\end{equation}
After factoring out $H_0^3$ from the weight, the two segment
transfer matrices on fixed domains are analytic in $\epsilon_5$
and $z$ near the flat profile. Simplicity of the root preserves
the remainder order under up to two derivatives in
$z,\log R,\log\bar{\mathcal V}$ on compact interior sets of $z$.

In the weak-warping convention of
ref.~\cite[eqs.~(5.6)--(5.8)]{BrandleLukas}, the real parts of
the chiral fields are $(\bar{\mathcal V}+q_5Rz^2,R,Rz)$.
The leading real block and the six-scalar volume density, using
the chiral imaginary parts as axions, are
\[
 \mathrm ds_{\rm real}^2=
 \tfrac12\big[(\mathrm d\log\bar{\mathcal V})^2+
                 3(\mathrm d\log R)^2\big]+\epsilon_5\,\mathrm dz^2,
 \qquad
 \sqrt{\det g_{\rm U}}\ \propto\
 \frac{q_5}{\bar{\mathcal V}^{\,3}R^2}.
\]
The leading density is independent of $z$. The inverse metric
$g_{\rm U}^{zz}\sim1/\epsilon_5$ compensates the small coefficient
in~\eqref{hw:m5-weak-fixed}, giving
\[
 \Delta_{\rm U}D_n=\cos(2kz)+O_n(\epsilon_5).
\]
As the warping decreases, a fixed change in $z$ spans a shorter
proper scalar distance. The curvature of $\log(m_n/(n m_{\rm W}))$
per unit proper distance squared therefore remains finite. At fixed warping the high-level phase uses
$\sigma_5=z+O(\epsilon_5)$, so the phase error from replacing it by
$z$ can grow with $n$. At reflection symmetry both positions equal
$1/2$ exactly, and $A_5\to1$ as $\delta\to0$ in~\eqref{hw:parity},
in agreement with the fixed-level coefficient of $(-1)^n$.

\subsection{Scalar charges at finite warping}
\label{app:hw-bounds}

The charge deficit in~\eqref{hw:m5-weyl-weak} has a counterpart
for every positive pole. In both the boundary-only model and the
single-M5 model with equal boundary charges we find, at every
regular nonflat shape,
\begin{equation}
 \boxed{\displaystyle
 \frac98<G[m]<\frac32,\qquad m=m_{\rm W}\ \text{or}\ m_n,\quad n\geq1 .}
 \label{hw:charge-bound}
\end{equation}
The upper endpoint is the flat interval value. The lower endpoint
is the squared charge projected onto a common rescaling of the
volumes. The proof uses the universal metric in each model, with
independent boundary volumes.

For the single interval take $(v_i)=(V,U)$ and $\gamma=(-1,1)$
in the definitions of $F,Q,\theta_i,\varphi_i$.
The inverse Hessian~\eqref{hw:m5-inverse} and the gradient
formula~\eqref{hw:weyl-charge} then hold in both models.
Let $X=\sum_i v_i\partial_{v_i}$ at fixed axions. Since
$K(\lambda v)=K(v)-4\log\lambda$, we have
$X^\flat=-\mathrm dK/2$ and $|X|^2=2$. Rescaling all volumes leaves the normalized tensor spectrum
unchanged. By~\eqref{hw:mass-no-m5} and~\eqref{hw:m5-match} each
mass has degree $-3/2$, giving $|(X/\sqrt2)\log m|^2=9/8$.
Equality in the lower bound would require $\mathrm d\log m$
to be parallel to $\mathrm dK$.

Use $x=\mathcal V^{1/3}$ as a coordinate on each segment,
oriented towards increasing volume. Write $x_i=v_i^{1/3}$
and let $\int_*$ denote the sum of integrals in $x$ over
$[x_0,x_5]$ and $[x_\pi,x_5]$, or the single integral from
$V^{1/3}$ to $U^{1/3}$. Then $F=4\int_*x^3$ and
$Q=\tfrac52\int_*x^{3/2}$. For the spacing, $\mathrm dQ$ and
$\mathrm dF$ are independent since the ratios of their components
are proportional to $x_i^{-3/2}$. This proves the strict lower
bound. For the upper bound, Cauchy--Schwarz gives
\[
 \sum_i\frac{\varphi_i^2}{\theta_i}
 =\frac{F\sum_i\gamma_i x_i}{Q^2}
 =\frac{16}{25}\frac{(\int_*x^3)(\int_*1)}{(\int_*x^{3/2})^2}
 >\frac{16}{25}.
\]
Substitution in~\eqref{hw:weyl-charge} yields $G_{\rm W}<3/2$.

For a positive pole the change of coordinate makes the volume
moduli enter through the segment endpoints. The absolute slope of $x$ in $\xi$ is
constant, with $|\partial_\xi x|=b_0^{1/3}q_5/3$ on both M5
branches. Denote the frequency in $x$ by $\omega$. The optical
length in this coordinate is $\int_*x^{3/2}=2Q/5$, giving
\begin{equation}
 -\psi''=\omega^2 x^3\psi,\qquad
 \int_*x^3\psi^2=1,\qquad
 \kappa_n=\frac25\omega Q,\qquad m_n\propto\frac{\omega}{\sqrt F}.
 \label{hw:volume-problem}
\end{equation}
Primes now denote $x$ derivatives. The outer derivatives vanish.
At the M5 the two branches have a common value $\Psi_5$ and
their derivatives sum to zero. Put $w=\psi'/\omega$ and
$\mathcal E=x^3\psi^2+w^2$. In particular $\mathcal E_5$ is
single valued.

Differentiate $\int_*[(\psi')^2-\omega^2x^3\psi^2]=0$.
At a moving junction, the variation at fixed $x$ on branch $j$ is
$\dot\psi_j(x_5)=\dot\Psi_5-\psi_j'(x_5)\dot x_5$.
After integration by parts the $\dot\Psi_5$ terms cancel, and
the remaining boundary term $-2\dot x_5\sum_j\psi_j'(x_5)^2$
combines with the variation of the integration limits. Including
the outer ends gives
\[
 \partial_{x_i}\log\omega=-\frac{\gamma_i}{2}\mathcal E_i,\qquad
 v_i\partial_{v_i}\log m_n
 =-\frac{\gamma_i x_i\mathcal E_i}{6}-\frac23\theta_i
 \quad\text{(no sum)} .
\]
Since $(\mathcal E/x^3)'=-3w^2/x^4$, the endpoint ratios
$\mathcal E_i/x_i^3$ differ on each nondegenerate segment.
Since $x_i\mathcal E_i\gamma_i/\theta_i=F\mathcal E_i/x_i^3$,
$\mathrm d\log m_n$ has a nonzero component transverse to $X$.
Using $\int_*\mathcal E=2$, $\mathcal E'=3x^2\psi^2$ and
$\sum_i\gamma_i x_i\mathcal E_i=\int_*(x\mathcal E)'=5$,
the contraction with~\eqref{hw:m5-inverse} gives
\begin{equation}
 G_n=\frac{13}{6}-\frac{F}{24}\sum_i\gamma_i\frac{\mathcal E_i^2}{x_i^2}.
 \label{hw:pole-gradient}
\end{equation}

To determine the sign, integrate $(\mathcal E^2/x^2)'$.
The boundary terms of $\psi^3w$ and $\psi w^3/x^3$ vanish at the
outer ends and cancel between branches at the M5. Integrating
$(\psi^3w)'$ gives $3\int_*\psi^2w^2=\int_*x^3\psi^4$.
Using $w'=-\omega x^3\psi$ then gives
\begin{align*}
 \sum_i\gamma_i\frac{\mathcal E_i^2}{x_i^2}
 &=\int_*\frac{\mathcal E^2}{x^3}
   +3\int_*\left(x^3\psi^4-\frac{w^4}{x^3}\right),\\
 \int_*\left(x^3\psi^4-\frac{w^4}{x^3}\right)
 &=-\frac{3}{\omega}\int_*\frac{\psi w^3}{x^4}
   =\frac{3}{4\omega^2}\int_*\frac{(w^4)'}{x^7}.
\end{align*}
Completing the square in~\eqref{hw:pole-gradient} yields
\begin{equation}
 \frac32-G_n=\frac{F}{24}
 \left[\int_*\frac{(\mathcal E-8x^3/F)^2}{x^3}
  +\frac{9}{4\omega^2}
     \left(\mathcal B_5+7\int_*\frac{w^4}{x^8}\right)\right],
 \label{hw:pole-deficit}
\end{equation}
where $\mathcal B_5=2w(x_5)^4/x_5^7$ with an M5 and
$\mathcal B_5=0$ on the single interval. The last integral is
strictly positive for every positive pole, including modes with
a node at the brane. This proves~\eqref{hw:charge-bound}.

\subsection{Counting interval modes at infinite distance}
\label{app:hw-count}

Scale all source volumes by $\lambda$ at fixed charges, volume
ratios and axions. The vector $X$ of appendix~\ref{app:hw-bounds}
is a gradient of constant norm, so its flow is geodesic. The
change of $-K/(2\sqrt2)$ gives a lower bound on path length
saturated by this ray. In the universal metric, for $\lambda\geq1$,
\begin{equation}
 \ell=\sqrt2\log\lambda,\qquad
 \frac{m(\lambda v)}{m(v)}=e^{-3\ell/(2\sqrt2)},\qquad
 0<|\nabla_\perp\log m|^2=G[m]-\frac98<\frac38 ,
 \label{hw:ray}
\end{equation}
where $\perp$ denotes projection orthogonal to $X$ and $m$ is any
mass in~\eqref{hw:charge-bound}. The decay rate is common to all
shapes. The transverse charge norm, the Weyl trace and, at symmetric
shapes, the parity amplitude are homogeneous of degree zero.
In particular, the opposite signs following~\eqref{hw:parity}
persist at arbitrarily large distance. For extensions of the
ESC analysis of ref.~\cite{Aoufia} to running limits, this example
suggests testing bounds on the transverse charge even when a
common asymptotic mass eigenvalue fails within a single tower.

To identify the accessible levels, use the eleven-dimensional
metric~\cite[eq.~(3.1)]{Lukas}
\[
 \mathrm ds_{11}^2=\mathcal V^{-2/3}\mathrm ds_5^2
                 +\mathcal V^{1/3}\mathrm ds_{\rm CY,0}^2 .
\]
At fixed shape $b_0$ scales as $\lambda$ and $H$ stays fixed.
The proper interval length grows as $\lambda^{2/3}$ and the
Calabi--Yau radius as $\lambda^{1/6}$. Relative redshifts are
bounded. In four-dimensional Planck units the Calabi--Yau KK
threshold $m_{\rm CY}$ thus falls as $\lambda^{-1}$, while
$m_{\rm W}$ falls as $\lambda^{-3/2}$. The separation opens a
window $1\ll n\ll\lambda^{1/2}$ for the interval tower.
The weak-warping expansion~\eqref{hw:m5-weak-fixed} has a different
scale requirement. There $m_n/m_{\rm CY}\asymp
n\sqrt{\bar{\mathcal V}}/R$ at fixed $n$, so a subthreshold
realization takes $n\sqrt{\bar{\mathcal V}}\ll R\ll
\bar{\mathcal V}/q_5$ at fixed charges.

At each reference vacuum choose $m_{\rm W}\ll E\ll m_{\rm CY}$
and hold $E$ fixed in Einstein--Planck units under local scalar
variations. The normalized spectrum and its invariant responses
are independent of $\lambda$, so the estimates at fixed shape
apply throughout this hierarchy. The smooth count of positive tensor poles
in~\eqref{mov:count} has $h_E=m_{\rm W}/E$. For an interior M5,
$0<\sigma_5<1$ makes the partial sums of its oscillatory phase
bounded. Applying~\eqref{mov:count-bounds}--\eqref{mov:countlim}
gives
\begin{equation}
 \Delta_{\rm U}\log N_\chi=-c_{\rm W}+O_{\mathcal K}(h_E),
 \label{hw:count}
\end{equation}
with $c_{\rm W}$ given by~\eqref{hw:weyl-trace} for equal
boundary charges. The sign follows from counting the inverse spacing.

At a reflection-symmetric vacuum an observer can also group the
poles by reflection parity. By the Neumann node count the $n$th
mode has parity $(-1)^n$. Continue each group to nearby vacua
by following the same level labels, including under variations
that break reflection symmetry. For $\varepsilon=\pm1$ set
\[
 N_{\chi,\varepsilon}
 =\sum_{\substack{n\geq1\\(-1)^n=\varepsilon}}
      \chi(m_n/E).
\]
At the symmetric vacuum each group gives
$I_\chi/(2h_E)+O(1)$ and has logarithmic gradient
$-\nabla_{\rm U}\log m_{\rm W}+O(h_E)$.
In the differentiated window the factor $\Delta_{\rm U}D_n$
now equals $\varepsilon A_5+O(n^{-1})$ throughout each group.
Since $\int_0^\infty u\chi'(u)\,\mathrm du=-I_\chi$,
its contribution to $\Delta_{\rm U}N_{\chi,\varepsilon}$ is
$-\varepsilon A_5 I_\chi/(2h_E)+O(1)$. The common charge terms
cancel in the logarithmic trace as in section~\ref{hr:largen},
leaving
\begin{equation}
 \boxed{\displaystyle
 \Delta_{\rm U}\log N_{\chi,\varepsilon}
 =-c_{\rm W}-\varepsilon A_5+O(h_E)
 \qquad (v_0=v_\pi).}
 \label{hw:parity-count}
\end{equation}
The two counts have the same leading density and first scalar
response. Their logarithmic Laplacians differ by $2A_5$ at
leading order, with the larger value in the odd group.
Thus a smooth measurement can retain the response to brane
motion if it distinguishes the two parities. Summing the groups
before taking the logarithm removes this information
as in~\eqref{hw:count}.

\bibliographystyle{JHEP}
\bibliography{references}

@article{Aoufia,
 author={Aoufia, Christian and Etheredge, Muldrow and Fraiman, Bernardo and Raman, Sanjay and Stewart, Alexander},
 title={Moduli-Space {Laplacians}, Asymptotic Geometry, and the {Emergent String Conjecture}},
 year={2026}, eprint={2607.20603}, archivePrefix={arXiv}
}

@article{Etheredge,
 author={Etheredge, Muldrow and Heidenreich, Ben and McNamara, Jacob and Rudelius, Tom and Ruiz, Ignacio and Valenzuela, Irene},
 title={Running Decompactification, Sliding Towers, and the Distance Conjecture},
 journal={JHEP}, volume={12}, year={2023}, pages={182}, eprint={2306.16440}, archivePrefix={arXiv}, doi={10.1007/JHEP12(2023)182}
}

@article{BachasEstes,
 author={Bachas, Constantin and Estes, John},
 title={Spin-2 Spectrum of Defect Theories},
 journal={JHEP}, volume={06}, year={2011}, pages={005}, eprint={1103.2800}, archivePrefix={arXiv}, doi={10.1007/JHEP06(2011)005}
}

@article{planck,
 author={De Luca, G. Bruno and De Ponti, Nicol\`o and Mondino, Andrea and Tomasiello, Alessandro},
 title={Can You Hear the {Planck} Mass?},
 journal={JHEP}, volume={08}, year={2024}, pages={123}, eprint={2406.00095}, archivePrefix={arXiv}, doi={10.1007/JHEP08(2024)123}
}

@article{ranktwo,
 author={Aharony, Ofer and Komargodski, Zohar and Patir, Assaf},
 title={The Moduli Space and {M(atrix)} Theory of {9d $\mathcal N=1$} Backgrounds of {M}/{String} Theory},
 journal={JHEP}, volume={05}, year={2007}, pages={073}, eprint={hep-th/0702195}, archivePrefix={arXiv}, doi={10.1088/1126-6708/2007/05/073}
}

@article{walls,
 author={Bergshoeff, Eric and Kallosh, Renata and Ort{\'i}n, Tom{\'a}s and Roest, Diederik and Van Proeyen, Antoine},
 title={New Formulations of {$D=10$} Supersymmetry and {D8-O8} Domain Walls},
 journal={Class. Quant. Grav.}, volume={18}, year={2001}, pages={3359--3382}, doi={10.1088/0264-9381/18/17/303}, eprint={hep-th/0103233}, archivePrefix={arXiv}
}

@misc{dlmf,
 author={{NIST Digital Library of Mathematical Functions}},
 title={Asymptotic Expansions for Large Argument},
 howpublished={Section 10.17, \url{https://dlmf.nist.gov/10.17}}
}

@misc{dlmfzeros,
 author={{NIST Digital Library of Mathematical Functions}},
 title={Cross-Products of {Bessel} Functions},
 howpublished={Section 10.21(x), equations 10.21.48--51, \url{https://dlmf.nist.gov/10.21#x}}
}

@article{PW,
 author={Polchinski, Joseph and Witten, Edward},
 title={Evidence for Heterotic--Type {I} String Duality},
 journal={Nucl. Phys. B}, volume={460}, year={1996}, pages={525--540}, eprint={hep-th/9510169}, archivePrefix={arXiv}, doi={10.1016/0550-3213(95)00614-1}
}

@article{BGL,
 author={Bergman, Oren and Gaberdiel, Matthias R. and Lifschytz, Gilad},
 title={String Creation and Heterotic--Type {I$'$} Duality},
 journal={Nucl. Phys. B}, volume={524}, year={1998}, pages={524--544}, eprint={hep-th/9711098}, archivePrefix={arXiv}, doi={10.1016/S0550-3213(98)00316-2}
}

@article{SpeciesCFT,
 author={Aoufia, Christian and Basile, Ivano and Leone, Giorgio},
 title={Species Scale, Worldsheet {CFT}s and Emergent Geometry},
 journal={JHEP}, volume={12}, year={2024}, pages={111},
 eprint={2405.03683}, archivePrefix={arXiv}, doi={10.1007/JHEP12(2024)111}
}

@article{HrynivMykytyuk,
 author = {Hryniv, Rostyslav O. and Mykytyuk, Yaroslav V.},
 title = {Eigenvalue asymptotics for {Sturm--Liouville} operators with singular potentials},
 journal = {J. Funct. Anal.},
 volume = {238},
 number = {1},
 pages = {27--57},
 year = {2006},
 eprint = {math/0407252},
 archivePrefix = {arXiv},
 doi = {10.1016/j.jfa.2006.04.015}
}

@article{Narain,
  author = {Narain, K. S.},
  title = {New heterotic string theories in uncompactified dimensions {$<10$}},
  journal = {Phys. Lett. B},
  volume = {169}, pages = {41--46}, year = {1986},
  doi = {10.1016/0370-2693(86)90682-9}
}

@article{NarainSarmadiWitten,
  author = {Narain, K. S. and Sarmadi, M. H. and Witten, Edward},
  title = {A note on toroidal compactification of heterotic string theory},
  journal = {Nucl. Phys. B},
  volume = {279}, pages = {369--379}, year = {1987},
  doi = {10.1016/0550-3213(87)90001-0}
}

@article{HohmSenZwiebach2015,
	author = {Hohm, Olaf and Sen, Ashoke and Zwiebach, Barton},
	title = {Heterotic Effective Action and Duality Symmetries Revisited},
	journal = {JHEP},
	volume = {02},
	pages = {079},
	year = {2015},
	doi = {10.1007/JHEP02(2015)079},
	eprint = {1411.5696},
	archivePrefix = {arXiv},
	primaryClass = {hep-th}
}

@article{CachazoVafa2000,
  author = {Cachazo, Freddy Alexander and Vafa, Cumrun},
  title = {{Type I$'$} and real algebraic geometry},
  year = {2000}, eprint = {hep-th/0001029}, archivePrefix = {arXiv}
}

@article{BedroyaRamanTarazi2023,
  author = {Bedroya, Alek and Raman, Sanjay and Tarazi, Houri-Christina},
  title = {Non-{BPS} path to the string lamppost},
  year = {2023}, eprint = {2303.13585}, archivePrefix = {arXiv}, primaryClass = {hep-th}
}

@article{AndriotTsimpis2019,
  author = {Andriot, David and Tsimpis, Dimitrios},
  title = {Gravitational waves in warped compactifications},
  journal = {JHEP},
  volume = {06}, pages = {100}, year = {2020},
  doi = {10.1007/JHEP06(2020)100},
  eprint = {1911.01444}, archivePrefix = {arXiv}, primaryClass = {hep-th}
}

@article{Chivukula2019,
  author = {Chivukula, R. Sekhar and Foren, Dennis and Mohan, Kirtimaan A. and Sengupta, Dipan and Simmons, Elizabeth H.},
  title = {Sum rules for massive spin-2 {Kaluza--Klein} elastic scattering amplitudes},
  journal = {Phys. Rev. D},
  volume = {100}, pages = {115033}, year = {2019},
  doi = {10.1103/PhysRevD.100.115033},
  eprint = {1910.06159}, archivePrefix = {arXiv}, primaryClass = {hep-ph}
}

@article{EtheredgeHeidenreich2023,
  author = {Etheredge, Muldrow and Heidenreich, Ben},
  title = {Geodesic gradient flows in moduli space},
  journal = {JHEP},
  volume = {03}, pages = {035}, year = {2025},
  doi = {10.1007/JHEP03(2025)035},
  eprint = {2311.18693}, archivePrefix = {arXiv}, primaryClass = {hep-th}
}

@article{RuehleSung2024,
  author = {Ruehle, Fabian and Sung, Benjamin},
  title = {Attractors, geodesics, and the geometry of moduli spaces},
  year = {2024}, eprint = {2408.00830}, archivePrefix = {arXiv}, primaryClass = {hep-th}
}

@article{Sharpening2022,
  author = {Etheredge, Muldrow and Heidenreich, Ben and Kaya, Sami and Qiu, Yue and Rudelius, Tom},
  title = {Sharpening the {Distance Conjecture} in diverse dimensions},
  journal = {JHEP},
  volume = {12}, pages = {114}, year = {2022},
  doi = {10.1007/JHEP12(2022)114},
  eprint = {2206.04063}, archivePrefix = {arXiv}, primaryClass = {hep-th}
}

@article{MoralesKirsten2010,
  author = {Morales, P. and Kirsten, K.},
  title = {Semitransparent pistons},
  journal = {Int. J. Mod. Phys. A},
  volume = {25}, pages = {2196--2200}, year = {2010},
  doi = {10.1142/S0217751X10049463},
  eprint = {1005.2172}, archivePrefix = {arXiv}, primaryClass = {hep-th}
}

@article{warpland,
 author={Raucci, Salvatore and Ruiz, Ignacio and Valenzuela, Irene},
 title={Alice in {Warpland}: {KK} Modes, Warped Compactifications and the Swampland},
 journal={JHEP}, volume={12}, year={2026}, pages={113}, eprint={2603.11163}, archivePrefix={arXiv}, doi={10.1007/JHEP12(2026)113}
}

@article{Lukas,
 author={Lukas, Andr{\'e} and Ovrut, Burt A. and Stelle, K. S. and Waldram, Daniel},
 title={The Universe as a Domain Wall},
 journal={Phys. Rev. D}, volume={59}, year={1999}, pages={086001}, eprint={hep-th/9803235}, archivePrefix={arXiv}, doi={10.1103/PhysRevD.59.086001}
}

@article{Paccetti,
 author={Paccetti Correia, Filipe and Schmidt, Michael G. and Tavartkiladze, Zurab},
 title={{4D} Superfield Reduction of {5D} Orbifold {SUGRA} and Heterotic {M}-theory},
 journal={Nucl. Phys. B}, volume={751}, year={2006}, pages={222--259}, eprint={hep-th/0602173}, archivePrefix={arXiv}, doi={10.1016/j.nuclphysb.2006.06.007}
}

@article{Im,
 author={Im, Sang Hui and Nilles, Hans Peter and Olechowski, Marek},
 title={Heterotic {M}-theory from the Clockwork Perspective},
 journal={JHEP}, volume={01}, year={2019}, pages={151}, eprint={1811.11838}, archivePrefix={arXiv}, doi={10.1007/JHEP01(2019)151}
}

@article{PaccettiBundle,
 author={Paccetti Correia, Filipe and Schmidt, Michael G.},
 title={Moduli Stabilization in Heterotic {M}-theory},
 journal={Nucl. Phys. B}, volume={797}, pages={243--267}, year={2008},
 doi={10.1016/j.nuclphysb.2008.01.005}, eprint={0708.3805}, archivePrefix={arXiv}
}

@article{BrandleLukas,
 author={Br{\"a}ndle, Matthias and Lukas, Andr{\'e}},
 title={Five-branes in Heterotic Brane-world Theories},
 journal={Phys. Rev. D}, volume={65}, year={2002}, pages={064024},
 eprint={hep-th/0109173}, archivePrefix={arXiv}, doi={10.1103/PhysRevD.65.064024}
}

@article{HoravaWitten1996,
 author={Ho{\v r}ava, Petr and Witten, Edward},
 title={Heterotic and {Type I} string dynamics from eleven dimensions},
 journal={Nucl. Phys. B}, volume={460}, pages={506--524}, year={1996},
 doi={10.1016/0550-3213(95)00621-4}, eprint={hep-th/9510209}, archivePrefix={arXiv}
}

@article{GregoryLeksonoMistry2009,
 author={Gregory, Ruth and Leksono, Armalivia and Mistry, Bina},
 title={On black holes in heterotic braneworlds},
 journal={Phys. Rev. D}, volume={79}, pages={083524}, year={2009},
 doi={10.1103/PhysRevD.79.083524}, eprint={0901.1067}, archivePrefix={arXiv}
}

@article{ESC,
 author={Lee, Seung-Joo and Lerche, Wolfgang and Weigand, Timo},
 title={Emergent Strings from Infinite Distance Limits},
 journal={JHEP}, volume={02}, year={2022}, pages={190}, eprint={1910.01135}, archivePrefix={arXiv}, doi={10.1007/JHEP02(2022)190}
}
\end{document}